\documentclass[11pt,letterpaper]{article}
\usepackage[margin=1in]{geometry}
\usepackage[T1]{fontenc}
\usepackage{times}
\usepackage{amsmath,amssymb,amsthm,mathtools}
\usepackage{bm}
\usepackage{etoolbox}
\usepackage{tikz}
\usetikzlibrary{arrows.meta,positioning,calc}
\usepackage{array,booktabs}
\usepackage[colorlinks=true,citecolor=blue,linkcolor=blue,urlcolor=blue]{hyperref}
\hypersetup{
  pdftitle={Public Key Encryption from Subexponential Worst-Case Hardness of n\string^(1/2-\unichar{949})-GapSVP, which is NP-Complete},
  pdfauthor={Isaac M Hair and Amit Sahai}
}
\allowdisplaybreaks[1]
\numberwithin{equation}{section}
\theoremstyle{plain}
\newtheorem{theorem}{Theorem}[section]
\newtheorem{lemma}[theorem]{Lemma}
\newtheorem{proposition}[theorem]{Proposition}
\newtheorem{corollary}[theorem]{Corollary}

\newtheorem*{problem*}{Problem}
\theoremstyle{definition}
\newtheorem{definition}[theorem]{Definition}
\theoremstyle{remark}
\newtheorem{remark}[theorem]{Remark}

\newcommand{\vct}[1]{\bm{\mathrm{#1}}}
\newcommand{\mat}[1]{\bm{\mathrm{#1}}}
\newcommand{\R}{\mathbb R}
\newcommand{\C}{\mathbb C}
\newcommand{\Z}{\mathbb Z}
\newcommand{\Q}{\mathbb Q}
\newcommand{\E}{\mathbb E}
\newcommand{\F}{\mathbb F}
\newcommand{\ind}{\mathbf 1}
\newcommand{\cA}{\mathcal A}
\newcommand{\floor}[1]{\lfloor #1\rfloor}
\newcommand{\ceil}[1]{\lceil #1\rceil}
\newcommand{\yes}{\mathsf{YES}}
\newcommand{\no}{\mathsf{NO}}
\newcommand{\Gap}{\textnormal{GapSVP}}
\newcommand{\GapAt}[1]{#1\textnormal{-}\Gap}
\newcommand{\Lat}{\mathcal L}
\newcommand{\id}{\mathrm{id}}
\newcommand{\ii}{\mathrm{i}}
\newcommand{\dd}{\,\mathrm d}
\newcommand{\Dmin}{\Delta_{\min}}
\newcommand{\Ver}{\mathcal V}
\newcommand{\Symm}{\mathrm{Sym}}
\DeclareMathOperator{\tr}{tr}
\DeclareMathOperator{\rk}{rk}
\DeclareMathOperator{\Span}{span}
\DeclareMathOperator{\poly}{poly}
\DeclareMathOperator{\diag}{diag}
\DeclareMathOperator{\per}{per}

\begin{document}
\pagestyle{empty}
\pagenumbering{roman}
\title{Public Key Encryption from Subexponential Worst-Case Hardness \\ of $\GapAt{n^{1/2-\varepsilon}}$, which is NP-Complete}
\author{Isaac M Hair \thanks{\texttt{isaacmhair@gmail.com}} \\ UCSB, UCLA \and Amit Sahai \thanks{\texttt{sahai@cs.ucla.edu}} \\ UCLA}
\maketitle
\thispagestyle{empty}

\begin{abstract}
We base public-key encryption on the worst-case hardness of a natural
NP-complete promise problem. The problem is $\GapAt{n^{1/2-\varepsilon}}$
in the Euclidean norm, where $n$ is the lattice rank and
$0<\varepsilon<1/2$ is any fixed rational. We recently proved this
problem NP-hard under deterministic polynomial-time reductions.

Our encryption scheme is Regev's scheme with an exponential modulus, and
it is perfectly correct. We prove that it is secure against
polynomial-time adversaries provided that no classical randomized
algorithm running in time $2^{n^{1/2+\varepsilon}(\ln n)^{C}}\poly(b)$
solves this problem with bounded error at infinitely many ranks, where
$b$ is the input length and $C$ is an absolute constant. More generally,
for every fixed rational $0<\kappa<1$, security follows from the
hardness of $\GapAt{n^\kappa}$
for algorithms running in time $2^{n^{1-\kappa}(\ln n)^{C}}\poly(b)$.\par\bigskip

\emph{The main results of this paper were discovered by Codex / ChatGPT 6.3 Astra (Max Persistent) using harness components built in part for the UCLA Moonshot effort, in response to a long series of conversations with the authors. This manuscript is a preliminary draft; we have opted to share our result with the community as quickly as possible given the significance of the result, and we will revise the manuscript in the coming weeks. See the end of the introduction for a discussion.}
\end{abstract}

\clearpage
\tableofcontents
\clearpage
\pagenumbering{arabic}
\pagestyle{plain}

\section{Introduction}\label{sec:intro}

We study the worst-case hardness assumptions that suffice to build
public-key encryption~\cite{DH,GM}. Consider, for example, the
$\mathsf{CLIQUE}$ problem. Suppose we conjecture that deciding whether
a graph on $n$ vertices has a clique of a given size requires time
exponential in $n$ in the worst case. We do not know how to base
public-key encryption on this conjecture.

In joint work with Ghosal and Jain~\cite{GHJS}, we built public-key
encryption from a quantitative version of the planted clique conjecture
together with a conjecture about noisy $k$-$\mathsf{LIN}$ on expanders.
In the planted clique problem, a clique of size $n^\delta$ is planted
with probability one half in a random graph $G(n,1/2)$. The conjecture implies that for
some fixed $0<\delta<1/2$ no efficient algorithm can guess with
probability greater than $2/3$ whether a clique was planted. Even an
algorithm that guesses correctly $99\%$ of the time would be a
remarkable discovery, but it would say nothing about $\mathsf{CLIQUE}$
on a graph of our choosing.

In this work we show that a subexponential lower bound on the
worst-case running time for a natural NP-complete promise problem
suffices for public-key encryption. The problem is the gap version
of the shortest vector problem in the Euclidean norm, $\Gap$, at an
approximation factor where it is known to be NP-complete.

Two recent notes give related results. One obtains public-key
encryption from a worst-case circuit lower bound for a promise version
of the minimum circuit size problem~\cite{Note75}, and the other obtains
one-way functions from a worst-case time lower bound for weighted
Max-Cut~\cite{Note79}.

\paragraph{The main result, informally.}
We are given a lattice of rank $n$ and promised that either some
nonzero lattice vector has length at most one, or every nonzero lattice
vector has length greater than $n^{2/5}$. This promise
problem is NP-complete under deterministic polynomial-time many-one
reductions~\cite{HS}. We show that the following conjecture suffices
for public-key encryption.
\begin{quote}
No randomized algorithm running in time $2^{n^{2/3}}\poly(b)$, where
$b$ is the input length, decides this promise problem at infinitely
many ranks $n$ with error at most $1/3$ on each promised input.
\end{quote}
Our scheme runs in polynomial time and is perfectly correct. The proof
is a classical reduction: from any polynomial-time adversary that
guesses an encrypted bit with inverse-polynomial advantage, we build a
single algorithm with the stated time bound that solves the promise
problem with bounded error on every lattice of rank $n$, for
infinitely many $n$. At no point do we need a distribution on lattices.

\paragraph{The approximation factor.}
Building on Ajtai's worst-case to average-case reduction~\cite{Ajt},
Ajtai and Dwork~\cite{AD} showed long ago how to base public-key
encryption on the worst-case hardness of lattice
problems. Here we need the NP-hardness reduction and the security
reduction to meet at the \emph{same} problem, including its
approximation factor. Suppose, for instance, that $n\ge4$ and the
shortest nonzero vector has length $2n^{2/5}$. A reduction for $\GapAt{n}$
is free to answer either way on such an input, whereas our reduction
for $\GapAt{n^{2/5}}$ must reject it. There is a more fundamental obstacle as well. At
an approximation factor of order $\sqrt n$, Aharonov and Regev~\cite{AR}
placed the problem in $\mathsf{NP}\cap\mathsf{coNP}$, so a proof of
NP-hardness at such a factor would imply $\mathsf{NP}=\mathsf{coNP}$.
Security reductions from $\Gap$ with polynomial running time have so
far needed factors above $\sqrt n$.

We recently showed~\cite{HS} that $\GapAt{n^{1/2-\varepsilon}}$ is
NP-hard for every fixed $0<\varepsilon<1/2$. For rational $\varepsilon$
we give a security reduction at these very factors. The price is the
running time of the reduction, which is
$2^{n^{1/2+\varepsilon+o(1)}}\poly(b)$. NP-completeness by itself gives
no such quantitative lower bound on the time to solve the problem, and
we discuss in Section~\ref{sec:np} why the composition with the
reduction from SAT does not yield one.

\paragraph{The trapdoor.}
Much of the difficulty in building public-key encryption from a new
assumption lies in planting a trapdoor~\cite{ABW,GHJS,HSCSP}. In our
case we need not plant a trapdoor in the lattice handed to us.
The scheme is Regev's encryption
scheme~\cite{Reg}, with a particular choice of parameters and of the
error distribution. The receiver knows the secret vector used to generate the noisy linear
equations in the public key, and that is what lets the receiver
decrypt. The lattice enters only in the security proof, where we must
learn something about a specific lattice from an adversary whose only
guarantee concerns a randomly generated public key and ciphertext.

\paragraph{The square-root barrier.}
What the adversary can tell us about a lattice is, roughly, that some
sublattice has small determinant. To see why this alone cannot suffice,
suppose we are handed a sublattice of rank $r$ whose fundamental
parallelepiped has volume at most one. Minkowski's theorem then gives a
nonzero vector of length at most $\sqrt r$, and if $r=n$ this is on the
wrong side of $n^{2/5}$.

We therefore change the lattice. For each lattice vector $\vct v$ we
form the tuple $(\vct v,\vct v^{\otimes2},\ldots,\vct v^{\otimes t})$ of
its first $t$ tensor powers, and we work in the lattice generated by
these tuples. The point is visible already for two powers of an
integer. If $(a,b)$ is any integer combination of the vectors
$(u,u^2)$, $u\in\Z$, then
\[
                 (b-a)/2\in\Z .
\]
Projecting onto the squares alone loses this information, since the
squares generate all of $\Z$. Keeping both coordinates lets us test the
combination with coefficients of absolute value $1/2$. Moreover, if the
first coordinate of $(a,b)$ vanishes, then the second must be even. The
two uses of this one identity account for our two reductions below the
square root. The first reduction uses only the integrality test;
Section~\ref{sec:overview} explains why a polynomial in \emph{one}
variable suffices to control every integer combination of the
generators. At factor $n^{2/5}$ this reduction runs in time
$2^{n^{9/10+o(1)}}\poly(b)$. The second reduction also uses the
divisibility, together with a new bound on the determinants of
sublattices of symmetric tensor powers, and it reaches the time bound
stated above.

\paragraph{Notation.}
We write vectors and matrices in boldface and their entries in ordinary
type. We use row vectors for coordinates. On abstract vector spaces,
including tensor spaces, we write operators on the left. We write $[n]=\{1,\ldots,n\}$, $\log$ for the
logarithm to base two and $\ln$ for the natural logarithm.

A lattice $L$ of rank $n$ is the set of integer linear combinations of
$n$ linearly independent vectors. For a matrix $\mat B$ with these
vectors as rows, we write
$\Lat(\mat B)=\{\vct z\mat B:\vct z\in\Z^n\}=L$. For $n\ge1$ we write
$\lambda_1(L)=\min_{\vct0\ne\vct v\in L}\|\vct v\|$ for the length
of its shortest nonzero vector. We write $\Gap$ without a norm
subscript since we work in the Euclidean norm. Let
$\gamma\colon\Z_{\ge1}\to[1,\infty)$ be an approximation factor.

\begin{problem*}[$\GapAt{\gamma}$]\label{prob:gap}
Given a positive definite rational Gram matrix of a basis of a lattice
$L$ of rank $n$, and a positive rational number $s^2$, distinguish the
following two cases, promised that one of them holds.
\begin{enumerate}
\item ($\yes$) Some nonzero $\vct v\in L$ has $\|\vct v\|\le s$.
\item ($\no$) Every nonzero $\vct v\in L$ has $\|\vct v\|>\gamma(n)\,s$.
\end{enumerate}
\end{problem*}

A rational basis in any ambient dimension yields such an input. We
divide the Gram matrix by $s^2$, so that the threshold becomes one, and
we write $b$ for the bit length of the original input.

\subsection{Our Results}\label{sec:ourresults}

All our algorithms are uniform, randomized and classical, and
running time counts bit operations on every execution, including on
inputs that satisfy neither promise. The encryption scheme has a unary
security parameter $M$. We call an adversary $\cA$ running in time
polynomial in $M$ \emph{successful} if, for some fixed integer $B\ge1$,
its advantage in guessing which of two chosen bits was encrypted is at
least $M^{-B}$ for infinitely many $M$, and we call the scheme
\emph{secure} if it has no successful adversary. The precise security
experiment and the intermediate decision version of learning with
errors (LWE) are given in Section~\ref{sec:pke}.

For worst-case hardness we use the following convention. Let
$T\colon\Z_{\ge1}\to\R_{\ge1}$. We say that $\GapAt{\gamma}$ is \emph{hard for
time $T$} if every randomized algorithm which, on inputs of rank $n$
and bit length $b$, runs in time $T(n)\poly(b)$, errs with probability
greater than $1/3$ on some promised instance of rank $n$, for every
sufficiently large $n$.\footnote{Since an adversary is only required to
succeed at infinitely many security parameters, a security reduction
can only produce an algorithm that is correct at infinitely many ranks,
and this is the convention under which such an algorithm contradicts
the assumption.}

\begin{theorem}[Factor $\sqrt n$]\label{thm:sqrt}
The public-key bit encryption scheme of Section~\ref{sec:pke} runs in
polynomial time and decrypts correctly on all coins. There is an
absolute constant $C$ such that the scheme is secure if
$\GapAt{\sqrt n}$ is hard for time $2^{\sqrt n\,(\ln n)^{C}}$.
\end{theorem}

The same construction gives every factor $n^\kappa$ for fixed rational
$0<\kappa<1$, with a running time that decreases as the factor grows.

\begin{theorem}[Factor $n^\kappa$]\label{thm:main}
Fix a rational $0<\kappa<1$. There is an absolute constant $C$ such
that, if $\GapAt{n^\kappa}$ is hard for time $2^{n^{1-\kappa}(\ln n)^{C}}$,
then the scheme of Section~\ref{sec:pke} is secure. The same hypothesis
also rules out a uniform polynomial-time distinguisher with advantage
at least $M^{-B}$ for infinitely many $M$, for any fixed $B\ge1$,
against the LWE distributions of Section~\ref{sec:pke}.
\end{theorem}

Theorem~\ref{thm:sqrt} is the case $\kappa=1/2$. The following
corollary allows real exponents and a clean time bound.

\begin{corollary}\label{cor:budget}
Fix real numbers $\varepsilon,\delta>0$ with $\varepsilon+\delta<1/2$.
If $\GapAt{n^{1/2-\varepsilon}}$ is hard for time $2^{n^{1-\delta}}$, then
the scheme of Section~\ref{sec:pke} is secure.
\end{corollary}

For example, with $\varepsilon=1/10$ and $\delta=1/3$ the factor is
$n^{2/5}$ and the time bound is $2^{n^{2/3}}\poly(b)$, which is the
conjecture stated at the beginning of the introduction. The exponent
$n^{2/3}$ is sublinear in the rank. Note that an exponential dependence on
the rank could look subexponential in the bit length, since the input
Gram matrix already has $n^2$ entries.

\paragraph{The guarantees of the reductions.}
The proofs yield more than the convention requires. A successful
adversary gives a single algorithm which never accepts a $\no$ instance
and which, for infinitely many powers of two $x$, accepts each $\yes$
instance of every rank in $[x,2x]$ with probability at least $3/4$.
So security already follows if every algorithm within the time bound
errs with probability greater than $1/3$ somewhere in each interval
$[x,2x]$, for all large $x$, which is weaker than failing at every
large rank. Spending more time extends the intervals to
$[x,ax^\rho]$ for any fixed integer $a\ge2$ and rational $\rho\ge1$
with $\rho(1-\kappa)<1$. The precise statement is
Theorem~\ref{thm:intervals}, from which
Theorems~\ref{thm:sqrt} and~\ref{thm:main} and
Corollary~\ref{cor:budget} are deduced in Section~\ref{sec:sqrt-proof}.

\paragraph{NP-completeness at the same factor.}
The following theorem classifies the source problem; the security
reduction does not depend on its proof.

\begin{theorem}[{\cite[Theorem 1.3]{HS}}]\label{thm:hs-gap}
For every fixed $0<\varepsilon<1/2$, given a nonsingular integer matrix
$\mat B\in\Z^{n\times n}$ and a positive integer $s$, it is NP-hard
under deterministic polynomial-time many-one reductions to distinguish
$\lambda_1(\Lat(\mat B))\le s$ from $\lambda_1(\Lat(\mat B))>n^{1/2-\varepsilon}s$.
\end{theorem}

We have transposed the basis to use row vectors.
Apply Theorem~\ref{thm:hs-gap} with the same $\varepsilon$ as in
Corollary~\ref{cor:budget}. The map $(\mat B,s)\mapsto(\mat B\mat B^\top,s^2)$
is computable in polynomial time and preserves the rank and both
promises, since $\vct z\mat B\mat B^\top\vct z^\top=\|\vct z\mat B\|^2$.
For membership in promise NP, a $\yes$ instance with Gram matrix
$\mat G$ has a certificate $\vct0\ne\vct z\in\Z^n$ with
$\vct z\mat G\vct z^\top\le s^2$. Such a certificate has polynomial bit
length: by the Cauchy--Schwarz inequality in the inner product defined
by $\mat G$, applied to $\vct z$ and $\vct e_i\mat G^{-1}$, we have
$z_i^2\le(\mat G^{-1})_{ii}\,\vct z\mat G\vct z^\top$, and the entries of
$\mat G^{-1}$ have polynomial bit length by the cofactor formula. The
inequality can be checked exactly in polynomial time, and no $\no$
instance has such a certificate. Thus $\GapAt{n^{1/2-\varepsilon}}$ is
NP-complete under Karp reductions, and it is complete for promise NP as
well, since the inputs accepted by a promise NP verifier form an NP
language containing all $\yes$ instances and no $\no$ instances.

NP-completeness alone does not give a quantitative hardness guarantee,
because a Karp reduction may increase the rank by a large polynomial in
the formula length. Section~\ref{sec:np} explains why composing our
reduction with the construction of~\cite{HS} does not establish
security from subexponential hardness of SAT in the formula length.

\subsection{The Three Reductions}\label{sec:organization}

Fix a rational $0<\kappa<1$. The running time of each of our reductions
is governed by the largest tensor degree $t$ that it uses: a reduction
with $t=n^{\beta+o(1)}$ runs in time $2^{n^{\beta+o(1)}}\poly(b)$, and
hence gives security from hardness for time $2^{n^{\beta+o(1)}}$. We give
three reductions, including an elementary one that uses a single tensor
degree and applies only above the square root.

\begin{center}
\begin{tabular}{@{}llcc@{}}
\toprule
Reduction & Statement & Factor exponent $\kappa$ & Degree exponent $\beta$\\
\midrule
Single degree & Theorem~\ref{thm:elementary} & $(1/2,1)$ & $2(1-\kappa)$\\
Integrality test only & Theorem~\ref{thm:allgaps} & $(0,1)$ & $1-2\kappa/5$\\
Both determinants & Theorem~\ref{thm:main} & $(0,1)$ & $1-\kappa$\\
\bottomrule
\end{tabular}
\end{center}

\begin{figure}[tbp]
\centering
\begin{tikzpicture}[x=8.8cm,y=3.6cm]
  \draw[->,gray!70] (0,0) -- (1.06,0) node[below=1mm,black] {$\kappa$};
  \draw[->,gray!70] (0,0) -- (0,1.16) node[left=1mm,black] {$\beta$};
  \foreach \x in {0,0.25,0.5,0.75,1}
     \draw[gray!70] (\x,0) -- (\x,-0.015) node[below,font=\small,black] {$\x$};
  \foreach \y in {0,0.5,1}
     \draw[gray!70] (0,\y) -- (-0.008,\y) node[left,font=\small,black] {$\y$};
  \draw[gray!55,dashed] (0,1) -- (1,1);
  \node[font=\small,gray!60!black,anchor=west] at (0.02,1.07) {degree $n$};
  \draw[black,line width=0.9pt,densely dotted] (0.5,1) -- (1,0);
  \fill[white] (0.5,1) circle (1.6pt);
  \draw[black,line width=0.7pt] (0.5,1) circle (1.6pt);
  \draw[black,line width=0.9pt,dashed] (0,1) -- (1,0.6);
  \draw[black,line width=1.5pt] (0,1) -- (1,0);
  \draw[black,line width=0.9pt,densely dotted] (0.05,0.33) -- (0.12,0.33);
  \node[font=\small,anchor=west] at (0.135,0.33) {Theorem~\ref{thm:elementary}: $\beta=2(1-\kappa)$};
  \draw[black,line width=0.9pt,dashed] (0.05,0.21) -- (0.12,0.21);
  \node[font=\small,anchor=west] at (0.135,0.21) {Theorem~\ref{thm:allgaps}: $\beta=1-2\kappa/5$};
  \draw[black,line width=1.5pt] (0.05,0.09) -- (0.12,0.09);
  \node[font=\small,anchor=west] at (0.135,0.09) {Theorem~\ref{thm:main}: $\beta=1-\kappa$};
\end{tikzpicture}
\caption{The degree exponent $\beta$ as a function of the factor
exponent $\kappa$ for the three reductions. The running time of the
reduction is $2^{n^{\beta+o(1)}}\poly(b)$. The single-degree reduction
applies only for $\kappa>1/2$.}
\label{fig:ladder}
\end{figure}
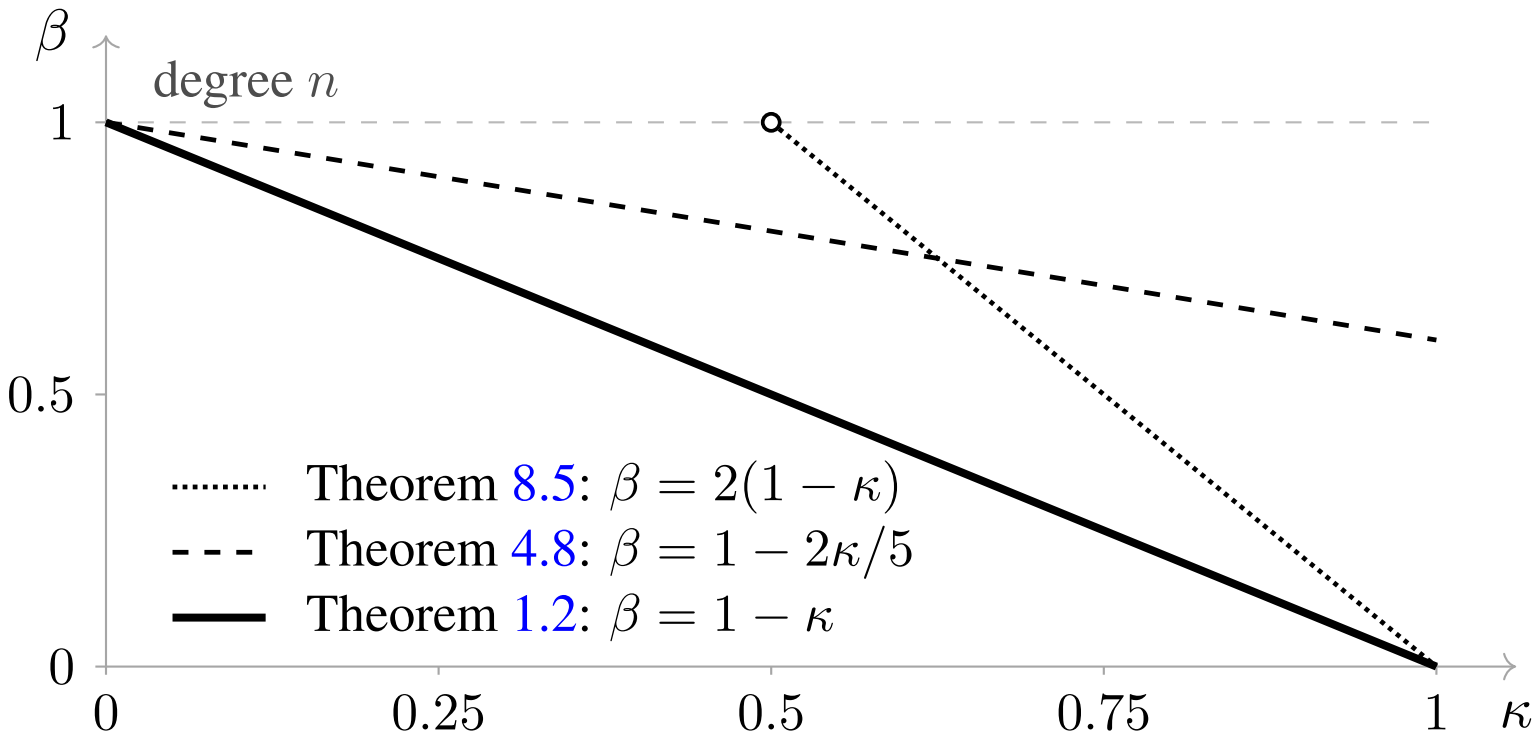

Section~\ref{sec:overview} is a technical overview, built around the
case $\kappa=2/5$. Section~\ref{sec:prelim} fixes the encryption scheme
and collects the facts about lattices, Gaussians and symmetric tensors
that we use. Section~\ref{sec:projection} proves
Theorem~\ref{thm:allgaps}, assuming one lemma about the information
that a decision LWE distinguisher reveals about a lattice; that lemma,
the Dense Sublattice Lemma, is proved in Section~\ref{sec:dense}. At
this point the reader has a complete proof for every factor $n^\kappa$
with fixed rational $0<\kappa<1$. Section~\ref{sec:degree} returns to the same
construction and shows how to lower the degree, which proves
Theorems~\ref{thm:sqrt} and~\ref{thm:main}. Its one new ingredient is a
lower bound on the determinants of sublattices of symmetric powers, to
which Section~\ref{sec:volume} is devoted. Section~\ref{sec:comparison}
contains the single-degree reduction, which is independent of the
volume bound, and a comparison with earlier reductions. Several
standard proofs are collected in Appendix~\ref{app:support}.

\paragraph{Earlier lattice reductions.}
The encryption scheme we use is Regev's, in its subset-sum
variant~\cite[Section 5]{Reg}, with a bounded error sampler that makes
decryption always correct. For classical reductions from lattice
problems to LWE see Peikert~\cite{Pei} and Brakerski, Langlois,
Peikert, Regev and Stehl\'e~\cite{BLPRS}. The reduction we build on
most directly is the one of~\cite[Sections 3--7]{Paper04}. We adapt
its Gaussian averaging and its comparison of
derivatives of a statistic under shears of the metric, and in
Section~\ref{sec:direct} we record what that reduction gives when it is
applied to the input lattice itself. Here we apply it to the lattice of
tensor powers and, in the faster reduction, to its successive
quotients.

The precise promise matters for comparisons. Theorems~\ref{thm:abb}
and~\ref{thm:jc} below concern $\Gap$ at factors above $\sqrt n$, and in
Theorem~\ref{thm:rot} the $\yes$ case specifies a whole lattice up to
isometry. The note~\cite[Table 1, Theorem 1.1 and Corollary
11.5]{Note71} obtains factor $3n^{3/4}$ for bounded-distance decoding,
where one is given a target close to the lattice and must find the
nearest lattice point. For $\Gap$ itself, using the reduction to
bounded-distance decoding of Lyubashevsky and Micciancio~\cite{LM},
the same note reports a polynomial-time reduction at factor
$O(n^{5/4}/\sqrt{\ln n})$.

\paragraph{Polynomial-time reductions.}
The subexponential running time in our result is that of the security
reduction, so our assumption must rule out algorithms running for that
long, even though the adversaries we protect against run in polynomial
time. Obtaining a polynomial-time security reduction at an NP-hard
approximation factor remains open. For barriers to basing one-way functions on
NP-hardness by nonadaptive polynomial-time reductions,
see~\cite{AGGM}. One obstacle in our own approach is already visible in
Section~\ref{sec:overview}: the lattice we construct has
superpolynomial rank, so even writing down a basis takes more than
polynomial time.

\section*{Acknowledgements and AI Use Methodology}
\addcontentsline{toc}{section}{Acknowledgements and AI Use Methodology}
\begin{flushleft}
\renewcommand{\arraystretch}{1.3}
\begin{tabular}{@{}l@{\qquad}c@{}}
\textbf{Activity} & \textbf{AI Used} \\
Asking the research question & [No] \\
Coming up with the approach & [Yes] \\
Proof development & [Yes] \\
Writing and exposition & [Yes] \\
Checking for bugs & [Yes] \\
Other supporting tasks & [Yes] \\
\end{tabular}
\end{flushleft}

The results in this paper 
are a continuation of the effort to obtain the hardness of approximation results reported in~\cite{HS}.
Our investigation began by trying to see if we could improve upon the result of Anthropic~\cite{Paper04} to build public-key encryption from a smaller approximation factor for SVP, and once we realized that $\sqrt{n}$ was reachable via a subexponential-time reduction, we wondered whether it might be possible to cross the $\sqrt{n}$ barrier to reduce to an NP-hard problem. To our delight and surprise, this turned out to be possible. \textbf{We  emphasize that all breakthrough ideas that enabled this result were entirely produced by ChatGPT 6.3 Astra}, on persistent mode within Codex, using harness components built in part for the UCLA Moonshot effort. Some effort, using ChatGPT 6.3 Astra, Claude Opus 5.5, and Claude Fable 5.1, was spent trying to simplify the construction and proof at the cost of a larger polylog power (denoted $C$); with a more complex construction, Astra claimed that $C=1$ is possible to achieve.

Given the potential significance of the result to post-quantum public-key cryptography and its complementarity to Anthropic's recent ``crypto notes'' (see, e.g., ~\cite{Note71}), we are releasing this manuscript now, even though nearly all of the text is written by AI. The authors will revise the manuscript in the coming weeks after improving the exposition.

Of course, the human authors take full responsibility for this paper and its contents. If any reader is aware of references that should be added, please contact us and we will update the manuscript.

This research was supported in part by a Laude Moonshot seed award, a Simons Investigator Award, a DARPA expMath award, NSF grant 2333935, BSF grant 2022370, a Xerox Faculty Research Award, a Google Faculty Research Award, an Okawa Foundation Research Grant, and the Symantec Chair of Computer Science.

\section{Technical Overview}\label{sec:overview}

In this section we work out one case of the first reduction. Suppose
that a polynomial-time adversary breaks our scheme. Given a lattice $L$
of rank $n$, we want to distinguish
\[
      \lambda_1(L)\le 1
      \qquad\text{from}\qquad
      \lambda_1(L)> n^{2/5}
\]
in subexponential time. For the purposes of this overview we are
content to spend time
\[
                     2^{O(n^{9/10}(\ln n)^2)}\poly(b).
\]
The exponent
$9/10$ leaves slack in the one calculation that matters; the same
argument gives $21/25$ in Theorem~\ref{thm:allgaps}, and the faster
reduction of Section~\ref{sec:degree} brings the exponent down to
$3/5+o(1)$. Neither $9/10$ nor $21/25$ requires any information about
the determinants of sublattices of symmetric powers.

Throughout, $\det Y$ denotes the covolume of a lattice $Y$, that is,
the volume of a fundamental parallelepiped in its span, and
\[
               \Delta(Y)=(\det Y)^{1/\rk Y}
\]
is its \emph{normalized determinant}. For a lattice of rank one,
$\Delta(Y)$ is the length of a generator. In general one may think of
$\Delta(Y)$ as the side of a cube with the same volume as a fundamental
parallelepiped of $Y$. Minkowski's theorem gives
$\lambda_1(Y)\le\sqrt{\rk Y}\,\Delta(Y)$.

\subsection{The Sublattice Search}\label{sec:ov:search}

One might hope to use the adversary to find a short vector in a lattice
that has one. We get something weaker. Let $Y$ be a lattice of rank
$p$ that we hand to a search procedure built from the adversary. The
procedure may return a \emph{primitive sublattice} $U$ of $Y$, that is,
the intersection of $Y$ with a linear subspace. The guarantee we obtain
is the following, and it is the only consequence of the Dense Sublattice
Lemma (Lemma~\ref{lem:dense}) that the first reduction uses. We choose a
positive integer $t$ and arrange the parameters so that the procedure
handles ranks $p\le(2n)^t$. If $\lambda_1(Y)\le1$, then at a
sufficiently large security parameter at which the adversary succeeds,
the procedure returns, with probability at least $9/10$, a nonzero
primitive sublattice $U$ with
\[
                 \Delta(U)\le\Gamma(p)\le\sqrt p\,e^t .
\]
The first inequality is a check on a Gram determinant, and we perform
it exactly after clearing denominators. The second is our choice of
parameters. We return to the origin of this procedure in
Section~\ref{sec:ov:local}.

Suppose that the check passes, for whatever reason. Minkowski's theorem
applied to $U$ gives
\begin{equation}\label{eq:overviewcost}
      \lambda_1(Y)\le\lambda_1(U)\le\sqrt{\rk U}\,\Delta(U)\le p\, e^t .
\end{equation}
This loss is large, but we can live with it if we can construct a
lattice $Y$ from $L$ such that
\begin{align*}
 \lambda_1(L)\le1 &\quad\Longrightarrow\quad \lambda_1(Y)\le1,\\
 \lambda_1(L)>n^{2/5} &\quad\Longrightarrow\quad \lambda_1(Y)>p\, e^t .
\end{align*}
Nothing is required of the procedure on a $\no$ instance: the second
implication alone makes it impossible for the check to pass.

\subsection{Tensor Powers and the Integrality Test}\label{sec:ov:tuple}

To amplify the gap on specially constructed lattices, Khot~\cite{Khot}
used an augmented tensor product and Haviv and Regev~\cite{HR} used
the ordinary tensor product.

A natural first attempt is to take $Y$ to be the lattice generated by
the $t$-th tensor powers $\vct v^{\otimes t}$, $\vct v\in L$. The tensor
$\vct v^{\otimes t}$ has length $\|\vct v\|^t$, so the unit ball is
preserved, and a length above $n^{2/5}$ becomes a length above
$n^{2t/5}$. Moreover, $\vct v^{\otimes t}$ is a symmetric tensor, and
the symmetric tensors of degree $t$ in $n$ variables form a space of
dimension only $\binom{n+t-1}t$.

The flaw in this attempt is that we have bounded the lengths of the
\emph{generators}. A short vector in the sublattice returned by the
search is an integer combination of the generators, and it may have
very little to do with any single power. We need a way of testing the
combination itself.

\paragraph{Two coordinates.}
Consider the lattice generated by the vectors $(u,u^2)$ for $u\in\Z$.
It is exactly
\[
       \Z(1,1)+\Z(0,2)
             =\{(a,b)\in\Z^2:b\equiv a\pmod2\}.
\]
Indeed $(0,2)=(2,4)-2(1,1)$, and every generator can be written as
\[
               (u,u^2)=u(1,1)+\binom u2(0,2).
\]
The projection of this lattice onto the second coordinate is all of
$\Z$. On the other hand, the vectors whose first coordinate is zero
have even second coordinate. We will use this distinction again in
Section~\ref{sec:degree}.

For now, suppose we want a linear functional that takes integer values
on the lattice. If the functional depends only on the second
coordinate, its coefficient must be an integer, because of the vector
$(1,1)$. Using both coordinates we may take $(a,b)\mapsto(b-a)/2$,
whose coefficients have absolute value $1/2$. On a generator $(u,u^2)$
this functional evaluates to $\binom u2$, and on
$\sum_u m_u(u,u^2)$ it evaluates to $\sum_um_u\binom u2$. The reason
this works is that the same coefficient $m_u$ multiplies both
coordinates of the generator.

\paragraph{The Veronese lattice.}
Returning to $L$, we put all powers from $1$ to $t$ into one tuple and
take the integer span,
\[
        \Ver_t(L)=\sum_{\vct v\in L}\Z\,(\vct v,\vct v^{\otimes2},\ldots,\vct v^{\otimes t}).
\]
We call $\Ver_t(L)$ the \emph{Veronese lattice} of $L$ of degree $t$,
since the map $\vct v\mapsto(\vct v,\vct v^{\otimes 2},\ldots,\vct v^{\otimes t})$
is, up to the choice of coordinates, the Veronese map of degree $t$
without its constant term. A typical element $\vct T$ of $\Ver_t(L)$ has
components $\vct T_j=\sum_{\vct v}m_{\vct v}\vct v^{\otimes j}$, with
the \emph{same} finitely supported integer coefficients $m_{\vct v}$ in
every degree $j$. For a vector $\vct y$ we write $\vct T_j[\vct y^j]$
for the evaluation of the symmetric tensor $\vct T_j$ at $\vct y$ in all
$j$ arguments; thus $\vct v^{\otimes j}[\vct y^j]=\langle\vct v,\vct y\rangle^j$.

Now take any nonzero polynomial $f(u)=\sum_{j=1}^tc_ju^j$ which takes
integer values at integers, and let $\vct y$ belong to the dual lattice
$L^*=\{\vct y\in\Span L:\langle\vct v,\vct y\rangle\in\Z\text{ for all }\vct v\in L\}$.
Then
\begin{equation}\label{eq:overviewtest}
 Z_{\vct T}(\vct y):=\sum_{j=1}^t c_j\,\vct T_j[\vct y^j]
        =\sum_{\vct v} m_{\vct v}\, f(\langle\vct v,\vct y\rangle)\in\Z .
\end{equation}
We have reduced the choice of an integer-valued test in $n$ variables
to the choice of a single polynomial $f$ in one variable.

There is a small catch. If, say, $c_3=0$, then the test ignores a tuple
supported in degree three. We therefore let $f$ determine the lattice
on which we run the search. Writing $S=\{j:c_j\ne0\}$ for the support
of $f$ and $\mat\pi_S$ for the projection onto the degrees in $S$, we put
\[
                   Y=\mat\pi_S\,\Ver_t(L).
\]
The formula for $Z_{\vct T}$ makes sense on this image, and every
nonzero $\vct T\in Y$ gives a nonzero polynomial $Z_{\vct T}$: some
$\vct T_j\ne\vct0$ has $c_j\ne0$, a symmetric tensor is determined by the
polynomial $\vct y\mapsto\vct T_j[\vct y^j]$, and homogeneous
polynomials of different degrees cannot cancel. This is why we may
safely discard degrees here, even though we could not discard the first
coordinate in the two-coordinate example.

\subsection{From Integrality to a Length Bound}\label{sec:ov:length}

The polynomial $Z_{\vct T}$ could vanish at many dual vectors, and
exhibiting a particular dual vector at which it does not vanish would
require information we do not have. What we do have, on a $\no$
instance, is a lower bound on $\lambda_1(L)$, and this is exactly what
is needed to average over $L^*$.

Let $\vct g$ be a standard Gaussian vector in $\Span L$ and set
$\tau=8\sqrt n/n^{2/5}$. On a $\no$ instance, Poisson summation
compares second moments of a polynomial under $\tau\vct g$ with second
moments under the discrete Gaussian on $L^*$ with weights proportional
to $e^{-\|\vct y\|^2/(2\tau^2)}$. For polynomials of degree at most
$2n$ the relative error is at most $e^{-10n}$
(Lemma~\ref{lem:inttest}): the nonzero frequencies in the summation
formula are vectors of $L$, all of length greater than $n^{2/5}$, and
the Gaussian decay at these frequencies absorbs the growth of the
polynomial.

For $t\le n$ we may apply this comparison to $Z_{\vct T}$ and to
$Z_{\vct T}^2$. Write $A=\E Z_{\vct T}(\tau\vct g)^2$, which is positive
for $\vct0\ne\vct T\in Y$. The useful fact about an integer $a$ is that
$a^2\le a^4$, including at $a=0$. Together with the fourth-moment
inequality for Gaussian polynomials this gives
\[
 (1-e^{-10n})A
 \le \E_{\vct y\sim D} Z_{\vct T}(\vct y)^2
 \le \E_{\vct y\sim D} Z_{\vct T}(\vct y)^4
 \le (1+e^{-10n})\,9^t A^2 ,
\]
where $D$ is the discrete Gaussian above. Dividing by $A$ yields
$\|Z_{\vct T}(\tau\vct g)\|_{L^2}\ge3^{-t}/\sqrt2$.

\paragraph{The metric.}
We also want an upper bound on $\|Z_{\vct T}(\tau\vct g)\|_{L^2}$ in
terms of the length of $\vct T$. This suggests measuring a symmetric
tensor of degree $j$ by the root mean square of its evaluation at a
standard Gaussian vector. We divide by the corresponding moment of a
one-dimensional standard normal, so that a pure power has its expected
length:
\[
 |\vct T_j|_j^2=\frac{\E\,\vct T_j[\vct g^j]^2}{(2j-1)!!},
 \qquad \|\vct T\|^2=\frac1t\sum_{j\in S}|\vct T_j|_j^2 ,
\]
where $(2j-1)!!=1\cdot3\cdots(2j-1)$. Since $\langle\vct v,\vct g\rangle$
is normal with variance $\|\vct v\|^2$, we get
$|\vct v^{\otimes j}|_j=\|\vct v\|^j$. On a $\yes$ instance a short
nonzero $\vct v\in L$ therefore gives a nonzero vector of $Y$ of squared
length $t^{-1}\sum_{j\in S}\|\vct v\|^{2j}\le1$, which is the first of
the two implications we wanted, for \emph{every} nonempty $S$.

For the second implication, let $R$ be a power of two between
$16\sqrt{nt}/n^{2/5}$ and twice this quantity. Each factor of
$(2j-1)!!$ is at most $2t$, so $\tau\sqrt{2t}\le R$, and the triangle
inequality gives
\[
 \frac{3^{-t}}{\sqrt2}\le\|Z_{\vct T}(\tau\vct g)\|_{L^2}
 \le\sum_{j\in S}|c_j|\,\tau^j\sqrt{(2j-1)!!}\,|\vct T_j|_j
 \le\sqrt t\,\|\vct T\|\underbrace{\sum_{j\in S}|c_j|R^j}_{=:B_R(f)} .
\]
Thus we can make every nonzero vector of $Y$ long by finding
\emph{one} integer-valued polynomial $f$ for which $B_R(f)$ is small.

\subsection{Choosing the Polynomial}\label{sec:ov:sizing}

Every integer combination of the binomial polynomials
$\binom u1,\binom u2,\ldots,\binom ut$ takes integer values on $\Z$,
negative integers included. In the monomial basis the coefficient
matrix of these polynomials is triangular. After weighting the
coefficient of $u^j$ by $R^j$, its first rows are
\[
 \begin{pmatrix}
 R&0&0&\cdots\\
 -R/2&R^2/2&0&\cdots\\
 R/3&-R^2/2&R^3/6&\cdots\\
 \vdots&\vdots&\vdots&\ddots
 \end{pmatrix},
\]
and the second row is the two-coordinate test above. The $j$-th
diagonal entry is $R^j/j!$. We want a vector of small $\ell^1$ norm in
the lattice spanned by these rows. The LLL algorithm~\cite{LLL} finds a
nonzero vector of norm at most $2^{O(t)}$ times the $t$-th root of the
determinant, so
\[
   B_R(f)\le 2^{O(t)}
          \Bigl(\prod_{j=1}^t\frac{R^j}{j!}\Bigr)^{1/t}
          \le C^t\,(R/t)^{(t+1)/2}
\]
for an absolute constant $C$, using $j!\ge(j/e)^j$ and
$\sum_{j\le t}j\ln(t/j)=O(t^2)$. Note that we run basis reduction on a
lattice of rank $t$, although the test lives in a space of much larger
dimension.

\paragraph{Parameters.}
Take $t=\Theta(n^{9/10})$. Then $R=\Theta(n^{11/20})$ and
$R/t=\Theta(n^{-7/20})$. On a $\no$ instance the estimates above give,
for all large $n$,
\[
 \begin{aligned}
   \ln\lambda_1(Y)&\ge -\ln B_R(f)-t\ln3-\tfrac12\ln(2t)
                 \ge \tfrac{7}{40}\,t\ln n-O(t),\\
   \ln p+t&\le \ln\tbinom{n+t}t+t
                 \le \tfrac{1}{10}\,t\ln n+O(t),
 \end{aligned}
\]
where we counted the monomials of degree at most $t$ in $n$ variables
using $\binom{n+t}t\le(2en/t)^t$ for $t\le n$. Since $7/40>1/10$, we
have $\lambda_1(Y)>pe^t$, and by~\eqref{eq:overviewcost} a $\no$
instance can never pass the check. This calculation uses only one
determinant, that of the returned sublattice $U$.

\subsection{From an Adversary to a Sublattice Search}\label{sec:ov:local}

It remains to explain why an adversary tells us anything about
determinants. The same search procedure will serve both reductions.

A successful adversary yields a distinguisher between the distributions
$(\mat A,\mat A\vct z^\top+\vct e^\top)$ and $(\mat A,\vct u^\top)$ modulo $q$, where
$\mat A,\vct z,\vct u$ are uniform and independent, the single secret
$\vct z$ is shared by all rows, and the entries of $\vct e$ are
independent rounded Gaussians: give the pair to the adversary as a
public key and accept if it guesses the encrypted bit correctly. The
first distribution is close to the distribution of a real public key,
and under the second distribution a random subset sum of the rows is
statistically close to uniform even given the key, so the encrypted bit
is hidden (Proposition~\ref{prop:pke}). Fix $B$ such that the
distinguisher has advantage at least $M^{-B}$ for infinitely many
security parameters $M$, and call these $M$ \emph{good}.

We must probe a lattice using this one distinguisher. The following
idea comes from~\cite[Sections 3--7]{Paper04}.
Think of the error column $\vct e^\top$ as the evaluations of random integral
linear forms on a copy of $\Z$ equipped with a metric that produces the
desired noise width. Now add a copy of the input lattice $L$, evaluate
the same forms on a basis of $L$, and use the resulting columns, after
padding and mixing, as the matrix $\mat A$. Changing the metric on
$L\oplus\Z$ changes the distribution of the pair, and we can observe the
change by running the distinguisher.

\paragraph{The statistic.}
Our experiment first draws a random covariance, then draws two
independent batches of forms conditional on that covariance. In each
batch we add $\mat A\vct z^\top$ to the error column with a fresh uniform
secret $\vct z$, and we subtract from the distinguisher's output on this
pair its output on an independent uniform pair. The statistic is the
expected product of the two differences. Consider the experiment with
the copy of $\Z$ alone: if the conditional difference of acceptance
probabilities given the covariance is $d$, then the conditional
statistic is $d^2$, so the statistic is $\E d^2$. At a sufficiently
large good parameter there is an event of inverse-polynomial
probability on which the covariance is so close to its target that
$|d|\ge M^{-B}/2$ (Lemma~\ref{lem:start}). The square keeps this
contribution even if the sign of $d$ varies.

\paragraph{Changes in the statistic.}
The experiment starts with the copy of $\Z$ alone. Each time we advance
a level we add a new copy of the input lattice as the first summand. At
a positive level we may restrict this copy to a primitive sublattice by
keeping a prefix of a reduced basis, and the metric on it is the one
obtained by minimizing over the real span of all later summands. The
sublattice we ultimately return is measured in the original input
metric.

Suppose that the input has a short nonzero vector and that we are at a
sufficiently large good parameter with accurate estimates of the
statistic. Compare the statistic with the statistic of the experiment
in which the first summand is omitted; for the copy of $\Z$ alone the
omitted statistic is zero. Fix the sign of this difference on entering
the level. We then adjust the metric until the signed difference
decreases at a definite rate under every positive rank-one change of
the metric on the first summand. Between strict restrictions each
adjustment increases a determinant, which bounds the number of
adjustments.

Before advancing, we try a new copy of $L$ with variable $\vct u$,
coupled to the current first variable $\vct y$ by adding a square to the
metric. Suppressing the changes of coordinates and scale
in~\eqref{eq:shear}, the square has the form
\[
                         \|\vct u+\vct y\mat x^\top\|^2 ,
\]
where $\mat x$ is a matrix that we are free to vary. If we omit the new
copy we set $\vct u=\vct0$, so the old metric gains $\vct y\mat x^\top\mat x\vct y^\top$.
For a rank-one choice $\mat x=h\vct a^\top\vct b$ with $\|\vct a\|=1$
this adds $h^2\langle\vct b,\vct y\rangle^2$, and the first derivative
we have just arranged in the metric becomes a second derivative in $h$.
Minimizing over real $\vct u$, on the other hand, removes the square
altogether.

Suppose that the statistics with and without the new copy stay close
on a suitable grid of shears $\mat x$. Then their second derivatives at
zero are close, so the experiment with the new copy must also have
curvature. The geometric content of Lemma~\ref{lem:flatdir} is that if
the first summand had a quotient of too large a normalized determinant,
the experiment with the new copy would be nearly flat in some
direction. The reason is that a short input vector supplies periods in
the shear parameter, and the Gaussian estimate of
Section~\ref{sec:gaussian}, applied to the lattice of periods, controls
the variation of the statistic. Consequently every nonzero quotient of
the first summand has bounded normalized determinant, including the
quotient by the zero sublattice, and at a positive level this summand
is the sublattice we return. Our choice of scales pays for passing back
to the original metric.

If, on the other hand, the two statistics differ appreciably somewhere
on the grid, we advance with the new copy as the first summand. Under
the assumptions above this must happen at the copy of $\Z$, unless an
initial basis check has already found a suitable rank-one sublattice.
There is room for at most $k$ copies, and at the last copy
Lemma~\ref{lem:flatdir}(i) gives the flatness comparison without another
shear. Section~\ref{sec:dense} proves the derivative, precision and
stopping claims, including the bit cost of following this adaptive
path.

\subsection{Putting the Trials Together}\label{sec:ov:endtoend}

We do not know which security parameters are good. At rank $n$ we try
every integer $M$ with $\log M$ in a sufficiently wide range of constant
multiples of $n^{9/10}\log n$, and we set $k=128\lceil\log(n+2)\rceil$
and $t=\lfloor\lfloor\log M\rfloor/(4\lceil\log(n+2)\rceil)\rfloor$. Then
$kp\le M$, and the factor $M^{3/k}$ in~\eqref{eq:gamma} fits inside
$e^t$ with room to spare for the remaining logarithmic factors.

Constructing the projected Veronese lattice takes $n^{O(t)}\poly(b)$
time, and one run of the search takes $M^{O_B(k)}$ times a polynomial
in the size of its input. Even paying for every trial gives the
claimed bound $2^{O_B(n^{9/10}(\ln n)^2)}\poly(b)$. On a $\no$ instance
no trial can pass, including trials at parameters where the
distinguisher has no advantage at all. On a $\yes$ instance a single
trial at a good $M$ suffices, and each sufficiently large good $M$ is
tried at every rank in an interval $[x,2x]$ with $x$ a power of two;
Section~\ref{sec:schedule} contains the short rounding argument. So the
algorithm is correct at all ranks in infinitely many dyadic intervals
(Remark~\ref{rem:intervals}). This contradicts hardness for time
$2^{n^{9/10}(\ln n)^3}$. To reach the time bound in the introduction
we need the faster reduction.

\subsection{Towards the Faster Reduction}\label{sec:ov:faster}

Suppose we try to save time by lowering the degree to
$t=n^{3/5+o(1)}$. The coefficient of $t\ln n$ in our lower bound for
$\ln\lambda_1(Y)$ drops to $1/10+o(1)$, while the coefficient in our
upper bound for $\ln p$ rises to $2/5+o(1)$. We can no longer afford to
pay for the entire rank $p$ of the image.

The loss is in~\eqref{eq:overviewcost}. Minkowski's theorem costs only $\sqrt r$ for a returned sublattice of
rank $r$; the problem is that the search itself uses the threshold
$\Gamma(p)$. In Section~\ref{sec:degree} we instead return a sublattice
$U$ of the full Veronese lattice and bound the normalized determinant
of its nonzero image by $\Gamma(r)$, where $r=\rk U$. The resulting
upper bound $re^t$ on $\lambda_1(Y)$ then forces any sublattice that
passes the check on a $\no$ instance to have very large rank. To rule
out such a sublattice we use the evenness of the second coordinate in
the two-coordinate example, in the form of a lower bound on the
determinants of sublattices of symmetric powers.

\section{The Encryption Scheme and Lattice Preliminaries}\label{sec:prelim}

This section fixes the encryption scheme and collects the facts about
lattices, Gaussian measures and symmetric tensors that the rest of the
paper uses. The only fact about the encryption scheme that is used
after this section is Proposition~\ref{prop:pke}.

\subsection{Public-Key Encryption and Learning with Errors}\label{sec:pke}

The scheme has a unary security parameter $M\ge2$. Its modulus is
exponential in $M$, which will allow us to sample the integer matrices
used in the security proof even for badly conditioned lattices. We set
\begin{equation}\label{eq:keypar}
 q=2^{32M},\qquad m=(M+1)\log q+2M,\qquad \sigma=M^{-3}.
\end{equation}

\paragraph{Decision LWE.}
Write $\Z_q=\Z/q\Z$. A \emph{distinguisher} is given $1^M$ and a sample
from one of the two distributions
\[
     (\mat A,\mat A\vct z^\top+\vct e^\top)\quad\text{and}\quad(\mat A,\vct u^\top),
 \qquad \mat A\in\Z_q^{m\times M},\quad \vct z\in\Z_q^M,\quad \vct u\in\Z_q^m ,
\]
where $\mat A$, $\vct z$ and $\vct u$ are uniform and independent, and
$\vct e$ is independent of them with independent entries obtained by
rounding $N(0,q^2\sigma^2)$ to the nearest integer. The arithmetic is
modulo $q$, and there is a single secret $\vct z$ for the whole matrix.
The \emph{advantage} of the distinguisher is the absolute difference
between its acceptance probabilities on the two distributions. We call
a polynomial-time distinguisher \emph{successful} if its advantage is
at least $M^{-B}$ for infinitely many $M$, for some fixed integer
$B\ge1$. The decision LWE problem refers to the ideal error distribution
just described.

\paragraph{The scheme.}
We use the subset-sum variant of Regev's scheme~\cite[Section 5]{Reg}.
We specify the error sampler separately, since we want a running time
bound and correct decryption for every choice of the coins. All
algorithms know $M$.
\begin{enumerate}
\item \emph{Key generation.} Choose $\mat A$ and $\vct z$ uniformly and
independently. For each entry of $\vct e$, independently run the
sampler described below, and replace the result by zero if its absolute
value exceeds $q/(8m)$. The public key is
$(\mat A,\vct b_0^\top)=(\mat A,\mat A\vct z^\top+\vct e^\top)$ and the secret key is
$\vct z$.
\item \emph{Encryption.} To encrypt $\mu\in\{0,1\}$, choose a fresh
uniform $\vct v\in\{0,1\}^m$ and output
\[
                     (\vct a,c)=(\vct v\mat A,\ \vct v\vct b_0^\top+\mu q/2)\pmod q .
\]
\item \emph{Decryption.} Compute $c-\vct a\vct z^\top$ modulo $q$ and
output $0$ if it is closer to $0$ than to $q/2$ in circular distance,
and $1$ otherwise.
\end{enumerate}
Since $c-\vct a\vct z^\top=\mu q/2+\vct v\vct e^\top\bmod q$ and
$|\vct v\vct e^\top|\le q/8$, decryption is always correct. Although
$q$ is exponential in $M$, a public key occupies only
$m(M+1)\log q=O(M^4)$ bits.

\paragraph{Security.}
In the chosen-plaintext indistinguishability game, the adversary
receives the public key and chooses two bits $\mu_0,\mu_1$. It is then
given a fresh encryption of $\mu_i$ for an independent uniform
$i\in\{0,1\}$, and it outputs a guess $i'$. Its advantage is
$|\Pr[i'=i]-1/2|$. The scheme is secure if it has no successful
adversary in the sense of Section~\ref{sec:ourresults}.

\paragraph{Sampling discrete Gaussians.}
The distance between two distributions is their total variation
distance, that is, the supremum over events of the difference of
probabilities. For discrete distributions this is half the $\ell^1$
distance of the probability vectors, and it is the mass left unmatched
by the coupling that matches the pointwise minima. A randomized
transformation does not increase the distance, and for several draws we
may couple successively and add the conditional error bounds.

We will repeatedly compare the integer weights
$w(i)=\exp(-(i-c)^2/(2v^2))$ with the normal density of mean $c$ and
standard deviation $v\ge1$. Since the integral of the absolute
derivative of this density is $O(1/v)$, comparing the integral over
each unit interval with the value at its midpoint shows that
$\sum_iw(i)=\sqrt{2\pi}\,v\,(1+O(1/v))$, uniformly in $c$, and that the
distribution with weights $w(i)$ is within $O(1/v)$ of the rounded
normal distribution. The same estimate shows that the normal
distribution reduced modulo one has bounded density.

For rational $c$ and $v^2$ with $v\ge1$, and a unary precision
parameter $P\ge2$, the distribution with weights $w(i)$ can be sampled
to within distance $e^{-\Omega(P^2)}$ in polynomial time, with a
polynomial bound on the running time that holds for every choice of the
coins. We use a bounded-time version of the rejection sampler
of~\cite[Section 4.1]{GPV}. Translate so that $|c|\le1/2$, propose a
uniform integer of absolute value at most $(P+2)2^{\ceil{\log v}}$, and accept it with
probability $w(i)$. The omitted mass is $O(ve^{-\Omega(P^2)})$ by a
Gaussian integral, and the sum of the weights is $\Omega(v)$ by counting
the integers within distance $v$ of $c$. Cap the number of proposals at
$P^4$, and cap at $P^4$ the number of attempts to draw a proposal by
rejection from the next power of two; output zero if a cap is reached
and then undo the translation. The caps cost $e^{-\Omega(P^2)}$, since
each proposal is accepted with probability $\Omega(1/P)$ and each
attempt succeeds with probability at least $1/2$. To realize the biased
coin with probability $w(i)$ exactly enough, halve the exponent $h$
times until it is at most one in absolute value, use the first odd
Taylor degree whose next term is at most $2^{-P^2-2-h}$, clip at zero,
square back $h$ times, and round down to a multiple of $2^{-P^2-2}$.
The alternating series and the inequality $|x^{2^h}-y^{2^h}|\le2^h|x-y|$
on $[0,1]$ bound the error by $2^{-P^2}$ per trial. The Taylor degree is
$O(P^2+h)$ and $2^h=O(P^2)$ on the proposal interval, so exact rational
arithmetic has polynomial bit length, and the cap times the error per
trial is still $e^{-\Omega(P^2)}$.

Taking $c=0$, $v=2^L$ and $P=L$, and scaling the output by $2^{-L}$,
couples this sample to a standard normal variable to within $2^{-L}$,
except with probability $O(2^{-L})$, by matching the common mass with
its rounding. For each error entry of the key we use this sample with
$L=M^4$, multiply the scaled sample by $q\sigma$, and round to the
nearest integer, rounding half up. Except when the coupling fails, the
result can differ from the rounded normal only if the unrounded normal
lies within $q\sigma2^{-L}$ of a rounding boundary. By the bounded
density of $N(0,q^2\sigma^2)$ modulo one, the total probability of a
discrepancy is $O(2^{-L}+q\sigma2^{-L})$. The cap on the errors changes
a rounded normal variable with probability $e^{-\Omega(M^2)}$, since
$1/(8m\sigma)=\Omega(M)$. Here and
below we use that the standard normal tail beyond $u>0$ is at most
$2e^{-u^2/2}$, by the exponential moment $e^{t^2/2}$. All algorithms of
the scheme run in polynomial time.

\begin{proposition}\label{prop:pke}
An adversary with advantage $\eta$ in the chosen-plaintext game gives
a distinguisher for decision LWE with advantage at least
$\eta-2^{-\Omega(M)}$ and polynomial overhead.
\end{proposition}
\begin{proof}
Use the given pair as the public key and accept if the adversary
guesses correctly. On the LWE distribution, the errors introduced by
the sampler and the cap add up to $2^{-\Omega(M)}$. On the uniform
distribution, let $\mat R$ be the uniform matrix
$(\mat A,\vct u^\top)$. We use the collision argument of the leftover hash
lemma~\cite{ILL,IZ}, as in~\cite[Claim 5.3]{Reg}. Two distinct subsets
$\vct v\ne\vct v'$ collide under $\mat R$ with probability $q^{-(M+1)}$,
because $\vct v-\vct v'$ has an
entry $\pm1$. Expanding the collision probability of two independent
copies of $\vct v$ and subtracting $q^{-(M+1)}$, the expected squared
Euclidean distance between the conditional distribution of
$\vct v\mat R$ and the uniform distribution is at most $2^{-m}$. By the
Cauchy--Schwarz inequality over the outputs and then over $\mat R$, the
joint distribution is within total variation
$\frac12\sqrt{q^{M+1}2^{-m}}=2^{-M-1}$ of one with an independent
uniform row. With such a row the adversary succeeds with
probability exactly $1/2$, even after the message is added.
\end{proof}

From this point on, the encryption game plays no further role. Only the
search procedure of Section~\ref{sec:dense} refers to the decision
distributions, and the proof of Theorem~\ref{thm:prior} in
Appendix~\ref{app:prior} reuses the calculation above with different
parameters.

\subsection{Lattices, Primitive Sublattices and Quotients}\label{sec:lattices}

A lattice $X$ is the integer span of a linearly independent list of
vectors, called a basis, in a real inner product space. We work in its
real span with the given inner product. The rank $\rk X$ is the size of
a basis. The determinant $\det X$ is the volume of a fundamental
parallelepiped in $\Span X$, equivalently the square root of the Gram
determinant of a basis, and $\det0=1$. For $Y\ne0$ we write
\[
 \Delta(Y)=(\det Y)^{1/\rk Y},\qquad
 \Dmin(X)=\min_{0\ne Y\le X}\Delta(Y),\qquad \Dmin(0)=+\infty ,
\]
and call $\Delta(Y)$ the \emph{normalized determinant} of $Y$. Here
$Y\le X$ means that $Y$ is a subgroup of $X$, and the minimum runs over
all nonzero subgroups. Scaling a lattice by $c>0$ scales $\Delta$ by
$c$ in every positive rank, and $\Delta(\Z^p)=1$ for $p\ge1$.

Every subgroup of a lattice is itself a lattice: in integer coordinates,
project onto the last coordinate, take one preimage of the positive
generator if the image is nonzero, and recurse on the kernel. The
minimum in $\Dmin$ exists because only finitely many values of $\det Y$
occur below any bound. Indeed, in lattice coordinates the maximal
minors of a basis of $Y$ form a nonzero integer vector; passing to
orthonormal coordinates transforms the minors linearly, with an inverse
transformation, and the squared norm of the transformed vector is the
Gram determinant.

A \emph{primitive sublattice} of $X$ is a subgroup of the form
$X\cap W$ for a linear subspace $W$. Every subgroup $Y\le X$ is a finite
index subgroup of the primitive sublattice $X\cap\Span Y$, and passing
to the primitive sublattice divides the determinant by the index, since
translates of a fundamental parallelepiped of the primitive sublattice
by representatives of its cosets modulo $Y$ form a fundamental domain
of $Y$. The index equals the absolute determinant of the integer change
of basis, as integer row reduction also shows.

A basis of a primitive sublattice $V$ extends to a basis of $X$. To see
this, note that the first basis vector of $V$ is primitive in $X$,
meaning that its coordinates have greatest common divisor one;
otherwise dividing by the common divisor would give a vector of $X$ in
$\Span V$ outside $V$. The Euclidean algorithm turns this vector into a
unit coordinate vector by elementary integer operations with integral
inverses, after which we delete that coordinate and continue by
induction.

The \emph{quotient} $X/V$ of $X$ by a primitive sublattice $V$ is the
orthogonal projection of $X$ onto $(\Span V)^\perp$. It is again a
lattice, of rank $\rk X-\rk V$. Let $X^*$ denote the dual lattice, that
is, the lattice of integral linear forms on $X$, identified with vectors
in $\Span X$ by the inner product. We have
\begin{equation}\label{eq:quot}
 \det Y\ \ge\ \det(Y\cap V)\cdot\det(\mat\pi_V Y),\qquad
 (X/V)^*=X^*\cap V^\perp ,
\end{equation}
where $\mat\pi_V$ projects onto $V^\perp$. For the inequality, extend a
basis of $Y\cap V$ to a basis of $Y$ and project the remaining basis
vectors first off $\Span(Y\cap V)$ and then off $\Span V$; their images
in the quotient are linearly independent, because their rational rank
is preserved in an extended basis. Equality holds when
$V\subseteq Y$. The dual statement is checked on lifts. Conversely
every primitive sublattice of $X^*$ arises in this way from an
extended dual basis. Since dual determinants are reciprocal, we obtain
\begin{equation}\label{eq:maxquot}
 \max_{V\subsetneq X}\Delta(X/V)=1/\Dmin(X^*)\qquad (X\ne0),
\end{equation}
where $V$ ranges over primitive sublattices. In particular, if $P$
attains $\Dmin(X)$ then $\Dmin(P^*)=1/\Delta(P)$, as one sees by
dividing the determinant of $P$ by that of any primitive sublattice.

Finally we recall Minkowski's theorem in the following form. A lattice
$Y$ of rank $r>0$ satisfies
\begin{equation}\label{eq:minkowski}
                \lambda_1(Y)\le\sqrt r\,\Delta(Y).
\end{equation}
Translate a cube of side slightly larger than $\Delta(Y)$, with respect
to an orthonormal basis of $\Span Y$, by a uniform element of
$\Span Y/Y$; its expected number of lattice points is its volume divided
by $\det Y$, which exceeds one, so some translate contains two lattice
points, whose difference has length at most $\sqrt r$ times the side.
Letting the side decrease to $\Delta(Y)$ gives the claim. Applying this
to a minimizer of $\Dmin$ shows that
$\Dmin(X)\ge\lambda_1(X)/\sqrt{\rk X}$ for $X\ne0$.

\begin{remark}\label{rem:twodirections}
Minkowski's theorem converts a bound on normalized determinants into a
bound on the shortest vector. In the other direction it gives, for
$Y\le X$ of rank $r$, only $\Delta(Y)\ge\lambda_1(X)/\sqrt r$, and this
loses force as $r$ grows. A short vector $\vct v\ne\vct0$ gives the upper
bound $\Dmin(X)\le\Delta(\Z\vct v)=\|\vct v\|$. Inside a symmetric
power, Theorem~\ref{thm:volume} will give a lower bound on $\Delta(Y)$
that \emph{increases} with $r$.
\end{remark}

\subsection{Basis Reduction and Effective Operations}\label{sec:effective}

For a basis $(\vct b_i)$ let $\vct b_i^\perp$ denote the component of
$\vct b_i$ orthogonal to $\vct b_1,\ldots,\vct b_{i-1}$, and write
$\vct b_i=\vct b_i^\perp+\sum_{j<i}\mu_{ij}\vct b_j^\perp$. We recall the
LLL basis reduction theorem. Its proof, in Appendix~\ref{app:basis},
will also let us pass between primitive sublattices and quotients at
bounded bit cost.

\begin{theorem}[{Lenstra, Lenstra and Lov\'asz~\cite[Section 1,
Proposition 1.26 and Remark 1.38]{LLL}}]\label{thm:basis}
Every lattice has a basis whose Gram--Schmidt lengths
$l_i=\|\vct b_i^\perp\|$ satisfy $l_i^2\le2l_{i+1}^2$, and whose
coefficients satisfy $|\mu_{ij}|\le1/2$ for $j<i$. Given a positive
definite rational Gram matrix, such a basis can be found in polynomial
time.
\end{theorem}

We will also use a variant with a different reduction constant. In the
swap condition $l_{i+1}^2+\mu_{i+1,i}^2l_i^2<\frac34l_i^2$ of
Appendix~\ref{app:basis}, replace $3/4$ by $11/12$. Every swap still
decreases the product of the squared prefix volumes by a fixed factor,
so the proof and the bit bound are unchanged, and at termination
$l_{i+1}^2\ge(11/12-1/4)l_i^2=\frac23l_i^2$. Hence in rank $p$ we can
ensure
\begin{equation}\label{eq:strongbasis}
              \min_i l_i\ \ge\ (2/3)^{(p-1)/2}\,l_1\ \ge\ 2^{-p/3}\,l_1 .
\end{equation}

\begin{lemma}\label{lem:sections}
Given a lattice by a rational Gram matrix, one can, in polynomial
time, compute the primitive sublattice cut out by given rational
homogeneous linear equations, extend a basis of a primitive sublattice
to a basis of the lattice, and compute the Gram matrix of a quotient.
\end{lemma}
\begin{proof}
Let the equations be $\vct z\mat B^\top=\vct0$ in the $p$ basis coordinates, with
integer $\mat B$ after clearing denominators. Gaussian elimination gives
$h$ linearly independent integer kernel vectors of polynomial bit
length and Euclidean norm at most $U$, where $h$ is the nullity. Apply
Theorem~\ref{thm:basis} to the coordinate lattice $\Z^p$ with the
positive rational quadratic form $\|\vct z\|^2+F^2\|\vct z\mat B^\top\|^2$,
where $F>(p+1)2^pU$ is an integer. If $h>0$, some kernel vector among
the $h$ ends at a reduced basis index $i\ge h$, by linear independence;
its last nonzero coefficient is an integer, so $l_i\le U$. The ratios
of the Gram--Schmidt lengths and the coefficient bounds then put the
first $h$ reduced basis vectors below length $F$, hence in the kernel,
and they generate the primitive sublattice because they extend to a
basis. If a basis of the primitive sublattice is prescribed, compute
the equations of its span by elimination and then substitute the
prescribed basis for the first $h$ vectors. If $h=0$ the identity does
the job. The Gram matrix of a quotient is a Schur complement, obtained
by minimizing the squared length over real lifts.
\end{proof}

We will also use the following observation. In any basis of a lattice,
the projection of a nonempty suffix $\vct b_{i},\ldots,\vct b_p$ off the
span of the preceding basis vectors has $\Dmin$ at least the smallest
Gram--Schmidt length $l_i,\ldots,l_p$. Indeed, the last orthogonalized
coordinate of this projection takes values in $l_p\Z$, so one may
intersect with the kernel of this coordinate and project successively,
applying~\eqref{eq:quot} at each step and skipping zero projections.

\subsection{Gaussian Averaging}\label{sec:gaussian}

We write $\mat B\preceq\mat C$ when $\mat C-\mat B$ is positive
semidefinite, $\|\mat B\|_{\rm op}$ for the largest singular value, and
$\|\mat B\|_F^2=\tr(\mat B^*\mat B)$. A standard normal vector is
centered with identity covariance. We will need a Gaussian vector to be
nearly uniform modulo a lattice. This is the smoothing question studied
by Micciancio and Regev~\cite{MR}, and the dependence on the
determinants of sublattices is related to the reverse Minkowski
conjectures of Dadush and Regev~\cite{DR} and the theorem of Regev and
Stephens-Davidowitz~\cite{RM}. For the quantitative bound
we need, we use the counting estimate of Letwin, Reis and Rothvoss.

\begin{theorem}[{Poisson summation~\cite[Lemma 2.14]{Reg}}]\label{thm:poisson}
Let $Y$ be a lattice of full rank in $\R^p$, and let $f$ be a polynomial
times a nondegenerate Gaussian density on $\R^p$. Then
\[
 \det(Y^*)\sum_{\vct w\in Y^*}f(\vct w)=\sum_{\vct v\in Y}\widehat f(\vct v),
 \qquad \widehat f(\vct v)=\int_{\R^p}f(\vct x)e^{-2\pi\ii\langle\vct v,\vct x\rangle}\dd\vct x .
\]
\end{theorem}
A proof is given in Appendix~\ref{app:poisson}.

\begin{theorem}[{Letwin, Reis and Rothvoss~\cite[Sections 3 and 4.4,
proof of Lemma 4.3]{LRR}}, with explicit constants]\label{thm:lrr}
If $Y$ has rank $p$ and $\Dmin(Y)\ge1$, then for every integer $m\ge1$,
\[
  \#\{\vct v\in Y:m\le\|\vct v\|^2<m+1\}\le 2(p+1)^{512m}.
\]
\end{theorem}
A proof is given in Appendix~\ref{app:gaussian}.

The consequence we use is the following. If $\Dmin(Y)\ge T$ and
$u^2T^2\ge64\ln(p+1)$, then, uniformly in the center $\vct z$,
\begin{equation}\label{eq:flat}
 \left|\frac{\det(Y^*)}{(2\pi u^2)^{p/2}}
     \sum_{\vct w\in Y^*}e^{-\|\vct w-\vct z\|^2/(2u^2)}-1\right|
 \le \sum_{\vct0\ne\vct v\in Y} e^{-2\pi^2u^2\|\vct v\|^2}
 \le 4e^{-\pi^2u^2T^2}.
\end{equation}
Indeed, apply Theorem~\ref{thm:poisson} to the density of
$N(\vct z,u^2\mat I)$. The Fourier transform of the standard normal
density follows from $\phi'(t)=-t\phi(t)$ and $\phi(0)=1$, and the
nonconstant Fourier coefficients have the absolute values displayed.
For the second inequality take $p\ge1$ and apply Theorem~\ref{thm:lrr}
to $Y/T$, which has $\Dmin\ge1$ and therefore no nonzero vector of
length below one; since $\pi^2u^2T^2\ge512\ln(p+1)$ the sum over the
shells is at most $2\sum_{m\ge1}e^{-\pi^2u^2T^2m}$. The case $p=0$ is
trivial.

In other words, a Gaussian vector whose covariance dominates
$u^2\mat I$, reduced modulo $Y^*$, has density within
$4e^{-\pi^2u^2T^2}$ of one relative to the uniform measure. The extra
covariance amounts to convolution with an independent Gaussian, which
does not increase the deviation from uniformity. The same bound applies
on $\Span Y$ after conditioning on the component orthogonal to
$\Span Y$: subtracting the linear regression leaves zero cross
covariance, hence independence for jointly Gaussian variables, and the
conditional covariance is a Schur complement, which still dominates
$u^2\mat I$.

\subsection{Integer-Valued Polynomials on a Dual Lattice}\label{sec:inttest}

A nonzero polynomial of bounded degree that takes integer values on a
dual lattice cannot be small in the Gaussian $L^2$ norm at a
sufficiently wide scale. In Section~\ref{sec:projection} this is what
bounds the minimum of the projected Veronese lattice from below. The
proof combines Poisson summation with the fourth-moment case of
Gaussian hypercontractivity~\cite{Nel}; the proof in
Appendix~\ref{app:fourth} starts from Bonami's inequality for
independent signs~\cite{Bon}. For an additive comparison of individual
Gaussian moments on the dual lattice, see~\cite[Lemma 2.11]{ABB}.

\begin{theorem}[{Gaussian hypercontractivity~\cite{Nel}, fourth
moment}]\label{thm:fourth}
For every real polynomial $U$ of degree at most $t$ in finitely many
independent standard normal variables,
$\E U^4\le9^t(\E U^2)^2$.
\end{theorem}

\begin{lemma}\label{lem:inttest}
Let $L$ have rank $n\ge1$ and let $\tau\ge8\sqrt n/\lambda_1(L)$. Let
$\vct Y$ be a random vector on $L^*$ with weights
$e^{-\|\vct y\|^2/(2\tau^2)}$, and let $\vct X$ be a standard normal
vector in $\Span L$. Then every real polynomial $Q$ of degree at most
$2n$ satisfies
\begin{equation}\label{eq:comparison}
       \E Q(\vct Y)^2=(1\pm e^{-10n})\,\E Q(\tau\vct X)^2 ,
\end{equation}
where $1\pm e^{-10n}$ denotes a factor in the interval
$[1-e^{-10n},1+e^{-10n}]$. Consequently, every nonzero real polynomial
$Z$ of degree at most $t\le n$ that takes integer values on $L^*$
satisfies
\begin{equation}\label{eq:intnorm}
                  \|Z(\tau\vct X)\|_{L^2}\ge3^{-t}/\sqrt2 .
\end{equation}
\end{lemma}
\begin{proof}
Put $R(\vct x)=Q(\tau\vct x)$. The Fourier transform of the Gaussian
density times $Q^2$, at a frequency $\vct v\in L$, equals
\[
       e^{-\|\vct h\|^2/2}\,\E R(\vct X-\ii\vct h)^2,\qquad \vct h=2\pi\tau\vct v ,
\]
as one sees by differentiating the Gaussian exponential moment with an
additional linear parameter. On polynomials of degree at most $2n$, a
unit directional derivative has operator norm at most $\sqrt{2n}$ with
respect to the Gaussian $L^2$ norm. To see this, rotate so that the
direction is a coordinate direction and use the orthonormal basis of
Hermite polynomials in one variable, generated by
$e^{zx-z^2/2}=\sum_iH_i(x)z^i/\sqrt{i!}$, which pair to $e^{zw}$ and
satisfy $H_i'=\sqrt i\,H_{i-1}$; then take products across
coordinates. A finite Taylor expansion now bounds the shifted norm by
$\|R(\vct X-\ii\vct h)\|_{L^2}\le e^{\sqrt{2n}\|\vct h\|}\|R(\vct X)\|_{L^2}$.

For $\vct v\ne\vct0$ we have $\|\vct h\|\ge2\pi\cdot8\sqrt n\ge8\sqrt{2n}$,
so the contribution of the frequency $\vct v$, relative to the zero
frequency, is at most $e^{-\|\vct h\|^2/4}$ in absolute value (if $R=0$
there is nothing to prove). The number of vectors of $L$ at distance
in $[i,i+1)$ from the origin, in units of $\lambda_1(L)$, is at most
$(2i+3)^n$ by packing disjoint balls of radius $\lambda_1(L)/2$, so the
nonzero frequencies contribute at most
\[
 \sum_{i\ge1}(2i+3)^ne^{-64\pi^2ni^2}
 \le \sum_{i\ge1}e^{-(64\pi^2-\ln 5)ni}\le e^{-20n}
\]
for $n\ge1$, using $2i+3\le5^i$ and $i^2\ge i$. Theorem~\ref{thm:poisson}
applied to $Q^2$ and to the constant polynomial one, followed by a
division, gives~\eqref{eq:comparison}.

For~\eqref{eq:intnorm}, apply~\eqref{eq:comparison} to $Z$ and to
$Z^2$, which have degrees at most $t$ and $2t\le2n$. Let
$A=\E Z(\tau\vct X)^2>0$. Since $Z$ is integer-valued on the support of
$\vct Y$, we have $Z(\vct Y)^2\le Z(\vct Y)^4$, and
Theorem~\ref{thm:fourth} applied to $Z(\tau\vct X)$ gives
\[
   (1-e^{-10n})A\le\E Z(\vct Y)^2\le\E Z(\vct Y)^4
                   \le(1+e^{-10n})\,9^tA^2 ,
\]
so $A\ge3^{-2t}/2$.
\end{proof}

\subsection{Symmetric Tensors}\label{sec:symmetric}

Let $L$ have rank $n$, and give the tensor powers of $\Span L$ the
standard tensor inner product, in which the tensor products of vectors
from an orthonormal basis form an orthonormal basis. For any fixed
basis we call the corresponding products \emph{basis tensors}. A
basis tensor of degree $j$ is
determined by its list of $j$ indices, one for each tensor factor. In
the pure power $\vct v^{\otimes j}$ the basis tensor with indices
$(i_1,\ldots,i_j)$ has coefficient $v_{i_1}\cdots v_{i_j}$. Let $\mat P_j$
denote the average over all permutations of the $j$ tensor factors,
which is the orthogonal projection onto the symmetric tensors. We set
\begin{equation}\label{eq:ajdef}
 \Symm^j(L)=\sqrt{j!}\,\mat P_j\,L^{\otimes j},\qquad
 N_j=\binom{n+j-1}j ,
\end{equation}
where $L^{\otimes j}$ is the integer span of the tensor products of $j$
vectors of $L$. We call $\Symm^j(L)$ the \emph{normalized symmetric
power} of $L$. It is a lattice of rank $N_j$. Indeed, in a basis of
$L$ all basis tensors with the same multiset of indices have the same
projection under $\mat P_j$. The projections for different multisets
have disjoint supports and hence are linearly independent, and there are
$N_j$ multisets of size $j$ drawn from $n$ indices. The normalization
$\sqrt{j!}$ is explained in Remark~\ref{rem:equality}.

\begin{remark}\label{rem:zexample}
For $L=\Z^a$ with the standard inner product, the basis of
$\Symm^j(\Z^a)$ just described is orthogonal, and the basis vector
belonging to a multiset with multiplicities $\vct\alpha=(\alpha_1,\ldots,\alpha_a)$
has squared length $\vct\alpha!=\prod_i\alpha_i!$. Indeed, $\mat P_j$ of
a basis tensor is the average of the $j!/\vct\alpha!$ distinct basis
tensors with the same multiset, each with weight $\vct\alpha!/j!$, and
multiplying by $\sqrt{j!}$ gives squared length
$j!\cdot(j!/\vct\alpha!)\cdot(\vct\alpha!/j!)^2=\vct\alpha!$. This is the
model case to keep in mind. For a general lattice the same multisets
index a basis, but both the lengths and the angles change.
\end{remark}

\section{The First Reduction: Projecting onto a Set of Degrees}\label{sec:projection}

In this section we prove Theorem~\ref{thm:allgaps}, which gives a
reduction for every fixed rational factor $n^\kappa$ with
$0<\kappa<1$. The only algorithmic ingredient is the Dense Sublattice
Lemma (Lemma~\ref{lem:dense}), which we state here and prove in
Section~\ref{sec:dense}. The proof in this section uses only its bound
on the determinant of a single sublattice; the additional conclusion
about quotients is needed in Section~\ref{sec:degree}.

\subsection{The Dense Sublattice Lemma}\label{sec:interface}

Let $J=\ceil{\log(M+2)}$ and let $k$ be an integer with $1\le k\le J$.
The integer $k$ bounds the number of copies of the input lattice that
appear in one experiment. For the main results we use the
parameters~\eqref{eq:keypar}, but in order to compare with earlier
work in Section~\ref{sec:direct} we prove the lemma for the decision
distributions of Section~\ref{sec:pke} with any parameters
\begin{equation}\label{eq:family}
 q=2^{d_q},\qquad M/k\le d_q\le32M,\qquad
 1\le m\le64M^2,\qquad M^{-3}\le\sigma\le1 ,
\end{equation}
where $d_q$ and $m$ are integers and $\sigma$ is a rational number of
bit length at most $M^2$. All parameters are given to the algorithm.
Fix a uniform polynomial-time distinguisher and an integer $B\ge1$. We
call $M$ \emph{good} if the distinguisher's advantage at $M$, for the
chosen parameters, is at least $M^{-B}$. Constants are allowed to depend
on the distinguisher and on $B$.

The lemma returns a sublattice all of whose quotients have small
normalized determinant. We give this property a name.

\begin{definition}[Dense sublattice]\label{def:dense}
Let $L$ be a lattice and $\Gamma\ge1$. A nonzero primitive sublattice
$Y\le L$ is \emph{$\Gamma$-dense} if
\[
       \Delta(Y/V)\le\Gamma\qquad
       \text{for every primitive sublattice } V\subsetneq Y,
\]
including $V=0$, for which the condition reads $\Delta(Y)\le\Gamma$.
\end{definition}

By~\eqref{eq:maxquot}, a nonzero primitive sublattice $Y$ is
$\Gamma$-dense if and only if $\Dmin(Y^*)\ge1/\Gamma$. For example, a
primitive rank-one sublattice $\Z\vct y$ with $0<\|\vct y\|\le\Gamma$ is
$\Gamma$-dense, since its only proper primitive sublattice is zero. In
this section we only use the case $V=0$. In Section~\ref{sec:collect}
we must bound the determinant of the \emph{image} of a lifted
sublattice under a projection, and for this we first divide by the
kernel of the projection; this is where the other quotients enter.

The threshold in the lemma is an integer $\Gamma(p)$, defined
in~\eqref{eq:scales}, which depends on the parameters~\eqref{eq:family}
and on $k$. What we need to know about it is that it is nondecreasing
in $p$ and that
\begin{equation}\label{eq:gamma}
       \Gamma(p)\le C_B\sqrt p\,J^3 M^{3/k}
              \qquad(1\le p\le M/k)
\end{equation}
for all sufficiently large $M$, uniformly in the
parameters~\eqref{eq:family}.

\begin{lemma}[Dense Sublattice Lemma]\label{lem:dense}
There is a randomized procedure which, given a lattice $L$ of rank
$1\le p\le M/k$ by a rational Gram matrix, returns either failure or a
nonzero primitive sublattice $Y\le L$ with $\Delta(Y)\le\Gamma(p)$. If
$\lambda_1(L)\le1$ and $M$ is good and sufficiently large, then with
probability at least $9/10$ the procedure returns such a $Y$ which is
moreover $\Gamma(p)$-dense. The procedure runs in time $M^{O_B(k)}$
times a polynomial in the bit length of the input.
\end{lemma}

\subsection{Choosing the Security Parameters}\label{sec:schedule}

We fix a uniform polynomial-time distinguisher for the
parameters~\eqref{eq:keypar} and an integer $B$ such that the advantage
is at least $M^{-B}$ for infinitely many $M$. These parameters
satisfy~\eqref{eq:family} for all sufficiently large $M$, since
$m=32M^2+34M$. Let $P_0$ be a positive unary confidence parameter. The
same choice of parameters serves the single-degree reduction of
Section~\ref{sec:elementary}.

The lattice we construct will have rank $R\le(2n)^t$, where $t$ is the
degree. We need room for $k$ copies of it within dimension $M$, and we
want the factor $M^{3/k}$ in~\eqref{eq:gamma} to cost less than $e^t$.
Taking $\log M$ of order $t\log n$ and $k$ of order $\log n$ meets both
requirements. Fix a rational $0<\beta<1$ and a positive integer $D$,
and put
\[
 \ell=\ceil{\log(n+2)},\qquad V(n)=D\,\ell\,\ceil{n^\beta},\qquad
 h=\floor{\log M},\qquad k=128\,\ell,\qquad t=\floor{h/(4\ell)}.
\]
The algorithm rejects when the rank is below a sufficiently large fixed
cutoff. Otherwise it tries every integer $M$ with
$8V(n)\le h\le C_1V(n)$, for a sufficiently large fixed integer
$C_1$, and accepts if any trial accepts. For these $M$ we have
$2Dn^\beta\le t=O(n^\beta)=o(n)$, $k\le J$ and $J=O(n\ell)$. Moreover
$kR\le M$, because $R\le(2n)^t\le2^{2\ell t}\le\sqrt M$. Hence
\eqref{eq:gamma} gives, for all large $n$ and $1\le r\le R$,
\begin{equation}\label{eq:coregamma}
 \ln\frac{\Gamma(r)}{\sqrt r}\le O_B(\ln n)+\frac{3\ln M}{128\,\ell}
   \le O_B(\ln n)+\frac{12\ln2}{128}(t+1)<t,
\end{equation}
where the last inequality uses $t=\Omega(n^\beta)$. Thus
$\Gamma(r)\le\sqrt r\,e^t\le\sqrt R\,e^t$ for all $1\le r\le R$.

For each large good $M$, let $x$ be the largest power of two with
$8V(2x)\le h$. Then $x$ tends to infinity along the good parameters,
and
\[
             8V(2x)\le h<8V(4x)\le C_1V(x),
\]
because the ratio $V(4x)/V(x)$ is bounded. Since $V$ is nondecreasing,
every rank in $[x,2x]$ tries this $M$. The comparisons needed to run
the schedule are integer comparisons, because $\beta$ is a fixed
rational.

If constructing the lattice costs $n^{O(t)}\poly(b)$ bit operations,
then constructing it and making $P_0$ calls to the procedure of
Lemma~\ref{lem:dense} costs at most $2^{O_B(h\ell)}\poly(b,P_0)$ per
trial, since each call takes $M^{O_B(k)}$ times a polynomial in the
constructed bit length. Even charging for all $2^{1+C_1V(n)}$ trials,
the total cost is
\[
            2^{O_{B,D,\beta}(n^\beta(\ln n)^2)}\poly(b,P_0).
\]

\subsection{The Veronese Lattice}\label{sec:lift}

Let $L$ be the input lattice, of rank $n$, with the length threshold
normalized to one, and fix a positive integer $t$, the \emph{degree}.
We use the normalized symmetric powers
$\Symm^j(L)=\sqrt{j!}\,\mat P_jL^{\otimes j}$ of Section~\ref{sec:symmetric},
of rank $N_j=\binom{n+j-1}j$. The Veronese lattice of degree $t$ is
\[
 X=\Ver_t(L)=\sum_{\vct v\in L}\Z\,(\vct v,\vct v^{\otimes2},\ldots,\vct v^{\otimes t}).
\]
The essential feature of $X$ is that a single integer coefficient
multiplies the \emph{whole} tuple.

\subsubsection{The Metric and the Projections}\label{sec:lift:metric}

We need a metric on tuples that measures the size of a polynomial at a
random argument, and we make the degrees orthogonal. For a symmetric
tensor $\vct T$ of degree $j$ write $\vct T[\vct y^j]$ for its
evaluation at $\vct y$ in all $j$ arguments. We use
\begin{equation}\label{eq:lmetric}
 \|(\vct T_j)_{j=1}^t\|_X^2=\frac1t\sum_{j=1}^t |\vct T_j|_j^2,\qquad
 |\vct T|_j^2=\frac{\E\,\vct T[\vct g^j]^2}{(2j-1)!!},\qquad \vct g\sim N(\vct0,\mat I_n),
\end{equation}
where $(2j-1)!!=1\cdot3\cdots(2j-1)$. A homogeneous polynomial
determines its symmetric coefficient tensor, so this is a positive
definite quadratic form. For a nonempty set
$S\subseteq[t]$ of degrees let $\mat\pi_S$ be the orthogonal
projection onto the summands indexed by $S$, and give its image the
inherited metric $t^{-1}\sum_{j\in S}|\cdot|_j^2$. Then $\mat\pi_S$ is a
contraction. The choice of $S$ is made in Section~\ref{sec:project}.
Since $\langle\vct v,\vct g\rangle$ is normal with variance
$\|\vct v\|^2$, we have
\begin{equation}\label{eq:normalization}
                   |\vct v^{\otimes j}|_j=\|\vct v\|^j .
\end{equation}
In particular, on a $\yes$ instance, the projection of the tuple of a
shortest vector has length at most one, for every choice of $S$.

\subsubsection{A Basis, and the Effect of Eliminating Low Degrees}
\label{sec:lift:basis}

Fix a basis $\vct b_1,\ldots,\vct b_n$ of $L$, and for $\vct x\in\Z^n$
let $F(\vct x)$ be the tuple of $\sum_ix_i\vct b_i$. Write
$\partial_iF(\vct x)=F(\vct x+\vct e_i)-F(\vct x)$ for the forward
difference in the $i$-th coordinate, and for
$\vct\alpha\in\Z_{\ge0}^n$ put $|\vct\alpha|=\sum_i\alpha_i$ and
$\partial^{\vct\alpha}=\prod_i\partial_i^{\alpha_i}$.

\begin{lemma}\label{lem:extract}
The vectors
\begin{equation}\label{eq:basis}
              \partial^{\vct\alpha}F(\vct0),\qquad 1\le|\vct\alpha|\le t ,
\end{equation}
form a basis of $X=\Ver_t(L)$, which therefore has rank
$R=\binom{n+t}t-1$. Moreover, for every $1\le j\le t$,
\begin{equation}\label{eq:factor}
 \{\vct T_j:(\vct T_i)_{i=1}^t\in X,\ \vct T_1=\cdots=\vct T_{j-1}=\vct0\}
                       =\sqrt{j!}\,\Symm^j(L).
\end{equation}
\end{lemma}
\begin{proof}
Expand tuples in the basis tensors built from the $\vct b_i$. In
$F(\vct x)$, every basis tensor whose indices have multiplicities
$\vct\alpha$ has coefficient $\vct x^{\vct\alpha}$. Hence in
$\vct T=\sum_{\vct x}m_{\vct x}F(\vct x)$, where the integer weights
$m_{\vct x}$ have finite support, all these basis tensors have the
common coefficient $M_{\vct\alpha}=\sum_{\vct x}m_{\vct x}\vct x^{\vct\alpha}$.
For $1\le|\vct\alpha|\le t$ consider the new coordinates
\[
 C_{\vct\alpha}(\vct T)=\sum_{\vct x}m_{\vct x}\prod_i\binom{x_i}{\alpha_i}
  =\frac{M_{\vct\alpha}}{\vct\alpha!}
       +\sum_{1\le|\vct\gamma|<|\vct\alpha|} d_{\vct\alpha\vct\gamma}M_{\vct\gamma},
 \qquad \vct\alpha!=\prod_i\alpha_i! ,
\]
where the second expression comes from expanding the product of
binomial coefficients: it has no constant term, and its only term of
degree $|\vct\alpha|$ is $\vct x^{\vct\alpha}/\vct\alpha!$. The
triangular shape shows that the $C_{\vct\alpha}$ depend only on
$\vct T$ and determine it. The first expression shows that they are
integers, also for negative $x_i$, since
$\binom{-a}j=(-1)^j\binom{a+j-1}j$ for $a>0$.

The $C_{\vct\alpha}$ can be prescribed independently as arbitrary
integers. By Pascal's rule a
forward difference lowers the lower index of a binomial coefficient by
one, and the difference of a constant is zero, so
\[
 C_{\vct\alpha}(\partial^{\vct\beta}F(\vct0))=
 \Bigl.\partial^{\vct\beta}\prod_i\binom{x_i}{\alpha_i}\Bigr|_{\vct x=\vct0}
 =\ind_{\{\vct\alpha=\vct\beta\}}.
\]
Each difference $\partial^{\vct\beta}F(\vct0)$ belongs to $X$, and these
vectors give all unit vectors in the new coordinates, which proves the
basis claim. The rank is the number of nonconstant monomials of degree
at most $t$ in $n$ variables.

If the components of degree below $j$ vanish, then
$M_{\vct\alpha}=\vct\alpha!\,C_{\vct\alpha}$ in degree $j$. Conversely,
we may set the $C$-coordinates of lower degree to zero and prescribe
those of degree $j$ arbitrarily in $\Z$. A basis tensor with
multiplicities $\vct\alpha$ appears $\vct\alpha!$ times among the $j!$
permutations of any one of them, so the degree-$j$ components obtained
in this way are exactly
$j!\,\mat P_jL^{\otimes j}=\sqrt{j!}\,\Symm^j(L)$.
\end{proof}

\begin{remark}\label{rem:classical}
The expansion in the proof is multivariate Newton interpolation. A
polynomial with rational coefficients is integer-valued on $\Z^n$ if
and only if its coefficients in the binomial basis are integers, since
those coefficients are its iterated differences at zero and the binomial
polynomials are integer-valued (see~\cite{CC} for the one-variable case).
The lemma adds the bookkeeping
of multiplicities: in the degree-$j$ component of $F(\vct x)$ the
coefficient $\vct x^{\vct\alpha}$ is shared by $j!/\vct\alpha!$ basis
tensors, and the difference $\partial^{\vct\alpha}$ multiplies their
sum by $\vct\alpha!$, giving $j!\,\mat P_j\vct b^{\vct\alpha}$ for any
basis tensor $\vct b^{\vct\alpha}$ with multiplicities $\vct\alpha$.
The one-variable case of the same binomial basis is the lattice reduced
in Lemma~\ref{lem:unipoly}.
\end{remark}

\paragraph{Comparison with the tensor metric.}
By Isserlis' formula~\cite{Iss}, the expectation of a product of $2j$
Gaussian linear forms is the sum over all pairings of the products of
the inner products within pairs. In $\E\,\vct T[\vct g^j]^2$ the $j!$
pairings that match each argument of the first copy of $\vct T$ with an
argument of the second contribute $\|\vct T\|^2$ each, in the tensor
metric, and every other pairing contributes a squared norm as well, by
symmetry. Hence
\begin{equation}\label{eq:ordinary}
                 |\vct T|_j\ge 2^{-j/2}\,\|\vct T\|,
\end{equation}
using $(2j-1)!!\le2^jj!$. This lets us transfer determinant bounds
proved in the tensor metric to the metric of $X$.

\paragraph{Computing the Gram matrices.}
Use the basis~\eqref{eq:basis} for $X$. In the degree-$j$ summand use,
for each multiset of size $j$, the sum of the distinct basis tensors
with that multiset. In these coordinates the matrix of $\mat\pi_S$ is
integral: its entry at a multiset $\vct\beta$ of size $j$ and a column
$\vct\alpha$ is the coefficient of one basis tensor with multiplicities
$\vct\beta$ in the degree-$j$ component of
$\partial^{\vct\alpha}F(\vct0)$, namely $(\partial^{\vct\alpha}\vct x^{\vct\beta})(\vct0)$.
Both Gram matrices are rational by the pairing formula applied in the
basis of $L$. For $1\le t\le n$ the construction takes
$n^{O(t)}\poly(b)$ bit operations: each difference is a signed sum of
at most $2^t$ tuples, each moment is a sum over $(2j-1)!!$ pairings,
and each term involves at most $t$ entries of the Gram matrix of $L$.
Multiplying by the $t$-th power of a common denominator of the input
and by $t\prod_{j\le t}(2j-1)!!$ clears all fractions, the number of
terms has logarithm $O(t\ln(n+2))$, and the integer coefficients have
polynomial bit length.

\subsection{Choosing the Degrees}\label{sec:project}

We choose the set $S$ of degrees to keep from $n$, $t$ and $\kappa$
alone, so that the choice applies to every $\no$ instance of rank $n$.
In view of~\eqref{eq:overviewcost}, we must make the minimum of the
projected lattice larger than its rank times $e^t$.

It is instructive to see why a single degree is not enough. To show
that a tensor in the image is long we pair it with a dual vector and use
that the result is an integer. A one-variable test supported in degree
$j$ alone has the form $f(u)=cu^j$, and if $f$ is nonzero and
integer-valued on $\Z$ then $c=f(1)$ is a nonzero integer, so the
coefficient cannot be made smaller than one.

\subsubsection{A Small Integer-Valued Polynomial}\label{sec:unipoly}

For a real polynomial $f(u)=\sum_{i\ge1}c_iu^i$ with $f(0)=0$ and a
radius $R>0$ write
\[
            B_R(f)=\sum_{i\ge1}|c_i|R^i .
\]
This is a norm on the coefficient vector of $f$, not a value of $f$,
and it is submultiplicative.

\begin{lemma}\label{lem:unipoly}
There is an absolute constant $C$ such that for every integer $h\ge1$
and every $R>0$ there is a nonzero polynomial $f$ with integer values
at the integers, $f(0)=0$, $\deg f\le h$ and
\begin{equation}\label{eq:brbound}
            B_R(f)\le C^h\,(R/h)^{(h+1)/2}.
\end{equation}
For rational $R$ such an $f$ can be computed in time polynomial in $h$
and the bit length of $R$.
\end{lemma}
\begin{proof}
Consider the coefficient space of polynomials $\sum_{i=1}^hc_iu^i$,
with the $i$-th coordinate scaled by $R^i$, so that the Euclidean norm
dominates $B_R$ up to a factor $\sqrt h$. The integer-valued polynomials
we use are the integer combinations of the binomial polynomials
$\binom uj$, $1\le j\le h$, all of which vanish at zero. The scaled
coefficient vectors of these polynomials span a lattice of rank $h$. In
the monomial basis the matrix of this lattice is triangular, since
$\binom uj$ has degree $j$ and leading coefficient $1/j!$, so its
determinant is
\[
    \prod_{j=1}^h\frac{R^j}{j!},\qquad
    \ln\det=\frac{h(h+1)}2\ln R-\sum_{j=1}^h\ln(j!).
\]
Now $\sum_{j\le h}\ln(j!)=\sum_{i\le h}(h+1-i)\ln i$, and bounding
$\ln i\ge\ln h-\ln(h/i)$ together with
$\sum_{i\le h}\ln(h/i)=h\ln h-\ln(h!)\le h$ gives
\[
     \sum_{j=1}^h\ln(j!)\ \ge\ \frac{h(h+1)}2\ln h-O(h^2).
\]
Hence $\det\le e^{O(h^2)}(R/h)^{h(h+1)/2}$, and the $h$-th root of the
determinant is at most $C^h(R/h)^{(h+1)/2}$. Minkowski's theorem
\eqref{eq:minkowski} gives a nonzero lattice vector of Euclidean norm at
most $\sqrt h$ times this root; passing to $B_R$ costs another factor
$\sqrt h$, and $h$ is absorbed into $C^h$.

To compute such an $f$, apply Theorem~\ref{thm:basis} to this basis.
The Gram--Schmidt lengths of the reduced basis satisfy
$l_i\ge2^{-(i-1)/2}l_1$, so $\det=\prod_il_i\ge2^{-h(h-1)/4}l_1^h$, and
the first reduced vector has norm at most $2^{(h-1)/4}$ times the
determinant root, again within the allowance. The coefficients of the
binomial polynomials have polynomial bit length, so the Gram matrix
does too, and the output is an integer combination of the $\binom uj$.
\end{proof}

\subsubsection{The Minimum of the Projected Lattice}\label{sec:projdef}

In this subsection we write $F(\vct v)$ for the tuple of $\vct v\in L$.

\begin{lemma}\label{lem:projmin}
Let $\rk L=n$, $1\le t\le n$, and $\lambda_1(L)\ge n^\kappa$ for some
$\kappa>0$. Let $f$ be a nonzero integer-valued polynomial with
$f(0)=0$ and $\deg f\le t$, let $S$ be the set of degrees at which its
coefficients are nonzero, and let
\[
             R\ \ge\ 16\sqrt{nt}\,/\,n^\kappa .
\]
Then every nonzero $\vct T\in\mat\pi_S\Ver_t(L)$ satisfies
\begin{equation}\label{eq:projmin}
   \|\vct T\|\ \ge\ \frac{3^{-t}}{\sqrt{2t}\;B_R(f)} .
\end{equation}
\end{lemma}
\begin{proof}
Write $f(u)=\sum_{i\in S}c_iu^i$ and define, for $\vct y\in\Span L$,
\[
             Z(\vct y)=\sum_{i\in S}c_i\,\vct T_i[\vct y^i],
\]
a real polynomial of degree at most $t$. It is nonzero, because its
summands are homogeneous of distinct degrees and some $\vct T_i\ne\vct0$
with $c_i\ne0$ contributes a nonzero homogeneous polynomial.

We first show that $Z$ takes integer values on $L^*$. On a projected
generator $\mat\pi_SF(\vct v)$ the $i$-th component is $\vct v^{\otimes i}$,
and $\vct v^{\otimes i}[\vct y^i]=\langle\vct y,\vct v\rangle^i$, so there
\[
   Z(\vct y)=\sum_{i\in S}c_i\langle\vct y,\vct v\rangle^i=f(\langle\vct y,\vct v\rangle),
\]
which is an integer for $\vct y\in L^*$ because $f$ is integer-valued
and $\langle\vct y,\vct v\rangle\in\Z$. A general element of
$\mat\pi_S\Ver_t(L)$ is an integer combination of projected generators, and
$Z$ depends linearly on $\vct T$. This is the step that uses one
integer coefficient for the whole tuple: with independent coefficients
in different degrees, the integrality of $f(\langle\vct y,\vct v\rangle)$
would say nothing about $Z(\vct y)$.

For the lower bound, put $\tau=8\sqrt{2n}/n^\kappa$, so that
$\tau\lambda_1(L)\ge8\sqrt{2n}\ge8\sqrt n$. Lemma~\ref{lem:inttest}
applies to $Z$, of degree at most $t\le n$, and gives
$\|Z(\tau\vct X)\|_{L^2}\ge3^{-t}/\sqrt2$ for a standard normal vector
$\vct X$ in $\Span L$.

For the upper bound, \eqref{eq:lmetric} gives
$\E\,\vct T_i[(\tau\vct X)^i]^2=\tau^{2i}(2i-1)!!\,|\vct T_i|_i^2$.
Since $(2i-1)!!\le(2t)^i$ and $|\vct T_i|_i\le\sqrt t\,\|\vct T\|$ in
the inherited metric, the triangle inequality gives, for
$R\ge\tau\sqrt{2t}$,
\[
 \|Z(\tau\vct X)\|_{L^2}
   \le\sum_{i\in S}|c_i|\,\tau^i\sqrt{(2i-1)!!}\;|\vct T_i|_i
   \le\sqrt t\,\|\vct T\|\sum_{i\in S}|c_i|R^i
   =\sqrt t\,\|\vct T\|\,B_R(f).
\]
Comparing the two bounds proves~\eqref{eq:projmin}, and
$\tau\sqrt{2t}=16\sqrt{nt}/n^\kappa$ is the stated condition on $R$.
\end{proof}

The following proposition records the lower bound as a function of the
degree. We keep the full dependence on $t$ in~\eqref{eq:margin}; the
weaker bound~\eqref{eq:marginz} is what the faster reduction uses.

\begin{proposition}\label{prop:margin}
Fix $0<\kappa<1$. There is an absolute constant $C_2$ such that for
every $1\le t\le n$ there is a nonempty $S\subseteq[t]$
such that every lattice $L$ of rank $n$ with
$\lambda_1(L)\ge n^\kappa$ satisfies
\begin{equation}\label{eq:margin}
   \ln\lambda_1\bigl(\mat\pi_S\Ver_t(L)\bigr)\ \ge\
   \frac t2\Bigl(\bigl(\kappa-\tfrac12\bigr)\ln n+\tfrac12\ln t\Bigr)
   -C_2\,t .
\end{equation}
In particular, if $t\ge n^{1-\kappa}$, then for all sufficiently large
$n$,
\begin{equation}\label{eq:marginz}
   \ln\lambda_1\bigl(\mat\pi_S\Ver_t(L)\bigr)\ \ge\ \frac\kappa6\,t\ln n .
\end{equation}
For fixed rational $\kappa$ the set $S$ can be computed in time
polynomial in $t$ and the bit length of $n$.
\end{proposition}
\begin{proof}
Put $A=(\kappa-\frac12)\ln n+\frac12\ln t$. If $A<0$ take $S=\{1\}$.
The minimum of the projected lattice in the inherited metric is then
$\lambda_1(L)/\sqrt t\ge1/\sqrt t$, whose logarithm is at least
$-\frac12\ln t\ge tA/2-C_2t$ as soon as $C_2\ge1$.

If $A\ge0$, let $R$ be a power of two between $16\sqrt{nt}/n^\kappa$
and twice this quantity, apply Lemma~\ref{lem:unipoly} with $h=t$, and
let $S$ be the support of the resulting polynomial $f$, which is
nonempty since $f\ne0$. As $\ln(R/t)=-A+O(1)$,
inequality~\eqref{eq:brbound} gives
\[
   \ln B_R(f)\le\frac{t+1}2\ln\frac Rt+O(t)
             \le-\frac{t+1}2A+O(t)\le-\frac t2A+O(t).
\]
Substituting into~\eqref{eq:projmin} and absorbing
$t\ln3+\frac12\ln(2t)$ into $C_2t$ gives~\eqref{eq:margin}. For fixed
rational $\kappa$, the test $A\ge0$, which reads $tn^{2\kappa-1}\ge1$,
and the choice of $R$ are integer comparisons after clearing the fixed
denominators in the exponents; the bit length of $R$ is
$O(\ln(n+2))$, so Lemma~\ref{lem:unipoly} gives the claimed running
time.

For~\eqref{eq:marginz}, if $t\ge n^{1-\kappa}$ then
$\frac12\ln t\ge\frac{1-\kappa}2\ln n$, so the bracket
in~\eqref{eq:margin} is at least $\frac\kappa2\ln n$, and the right side
is at least $\frac\kappa4t\ln n-C_2t\ge\frac\kappa6t\ln n$ once
$\ln n\ge12C_2/\kappa$.
\end{proof}

\subsection{The Reduction}\label{sec:allgaps}

\begin{theorem}\label{thm:allgaps}
Fix a rational $0<\kappa<1$ and a rational $\beta$ with
$1-2\kappa/5\le\beta<1$. Suppose that the scheme of
Section~\ref{sec:pke} has a successful adversary, or that there is a
successful uniform distinguisher for its decision distributions. Then
there is a classical randomized algorithm for $\GapAt{n^\kappa}$ which,
on inputs of bit length $b$ and a positive unary confidence parameter
$P_0$, halts within $2^{O_{B,\kappa,\beta}(n^\beta(\ln n)^2)}\poly(b,P_0)$
bit operations on every execution, never accepts a $\no$ instance, and
for infinitely many powers of two $x$ accepts every $\yes$ instance of
rank in $[x,2x]$ with probability at least $1-2^{-P_0}$. In particular,
the scheme is secure if $\GapAt{n^\kappa}$ is hard for time
$2^{n^\beta(\ln n)^3}$.
\end{theorem}
\begin{proof}
Use the schedule of Section~\ref{sec:schedule} with the given $\beta$
and with a fixed positive integer $D$ so large that
$\frac54\ln(2D)>C_2+2+\ln2$, where $C_2$ is the constant of
Proposition~\ref{prop:margin}. One trial, at security parameter $M$,
proceeds as follows. Compute the set $S$ of
Proposition~\ref{prop:margin} and build
\[
             Y=\mat\pi_S\Ver_t(L),\qquad p=\rk Y .
\]
The kernel of $\mat\pi_S$ on $\Ver_t(L)$ is a primitive sublattice defined
by rational equations; extend a basis of it to a basis of $\Ver_t(L)$
by Lemma~\ref{lem:sections}. The images of the additional basis vectors
are linearly independent and generate $Y$, and we use their Gram matrix
in the inherited metric. This costs $n^{O(t)}\poly(b)$ by
Section~\ref{sec:lift:basis}, and since
$1\le p\le\binom{n+t}t-1\le(2n)^t$ the schedule gives $kp\le M$.

Run the procedure of Lemma~\ref{lem:dense} on $Y$, independently $P_0$
times, and accept the trial if some run returns a nonzero primitive
sublattice $U$ with $\Delta(U)\le\Gamma(p)$. For a Gram matrix
$\mat G_U$ of a basis of $U$ this is the exact test
$\det\mat G_U\le\Gamma(p)^{2\rk U}$.

On a $\yes$ instance, a nonzero $\vct v\in L$ of length at most one
gives a nonzero projected tuple of squared length
$t^{-1}\sum_{j\in S}\|\vct v\|^{2j}\le1$, by~\eqref{eq:normalization}.
At every sufficiently large good $M$ the probability that all $P_0$
runs fail is therefore at most $10^{-P_0}\le2^{-P_0}$.

On a $\no$ instance, suppose that some run returned a sublattice $U$
passing the test, whether or not the run was accurate. Then
Minkowski's theorem and~\eqref{eq:coregamma} would give
\[
       \lambda_1(Y)\le\sqrt{\rk U}\,\Delta(U)\le\sqrt p\,\Gamma(p)\le p\,e^t.
\]
On the other hand $\lambda_1(L)>n^\kappa$ and $t\le n$, so
\eqref{eq:margin} and $p\le(2en/t)^t$ give
\[
\begin{aligned}
 \frac{\ln\lambda_1(Y)-\ln p-t}{t}
 &\ge \frac12\Bigl((\kappa-\tfrac12)\ln n+\tfrac12\ln t\Bigr)
             -C_2-\ln(2en/t)-1\\
 &=\frac54\ln\!\bigl(t/n^{1-2\kappa/5}\bigr)-C_2-2-\ln2>0 ,
\end{aligned}
\]
where the last inequality uses $t\ge2Dn^\beta\ge2Dn^{1-2\kappa/5}$.
This contradiction shows that every trial rejects.

Finally, Proposition~\ref{prop:pke} turns a successful adversary into a
successful distinguisher, after increasing $B$ by one if necessary,
and the cost and interval computations of Section~\ref{sec:schedule}
apply to the construction and the calls above.
\end{proof}

\section{Finding a Dense Sublattice}\label{sec:dense}

In this section we prove the Dense Sublattice Lemma
(Lemma~\ref{lem:dense}). The input is an arbitrary lattice of the
allowed rank, given by a rational Gram matrix, and the proof makes no
use of tensor powers. Throughout the section, $L$ denotes this input
and $p$ its rank, and we use the distinguisher and the
parameters~\eqref{eq:family} of Section~\ref{sec:interface}.

We adapt from~\cite[Sections 3--7]{Paper04} the Gaussian averaging,
the shears of the metric and the comparison of derivatives. As in the
first approach of that work, we allow a
polynomial loss in accuracy at each of $k$ levels. The argument
compares two Hessians at zero by testing a fixed list of directions;
the random rows of the experiment smooth a bounded test enough for
these derivatives to be recovered from values. The outcome is the
following dichotomy. On an accurate run at a sufficiently large good
parameter, once the curvature test applies and there is room for
another copy of $L$, either a discrepancy between two statistics
allows the search to proceed to the next level, or the existence of a
short nonzero vector in $L$ forces the current sublattice to be dense.
No coordinates of the short vector are ever needed.

Fix the input $L$ of rank $p$ and set
\begin{equation}\label{eq:precision}
 \begin{gathered}
 A_0=M^{1000(B+1)},\qquad W=A_0^{k+1},\qquad
 \theta_i=A_0^{-1-i}\quad(0\le i\le k),\\
 s=\bigl\lceil\sqrt{C(kp+1+\ceil{\log W})}\,\bigr\rceil,\qquad
 T=\bigl\lceil C\sqrt{\ceil{\log W}}\,\bigr\rceil,\qquad \epsilon=W^{-200},
 \end{gathered}
\end{equation}
where $C$ is a sufficiently large absolute integer. Thus
$\theta_k=1/W$, $\log W=O_B(J^2)$, and $s,T\le M$ for large $M$. The
number $s^2$ is a sample size and $T$ is a threshold for Gaussian
averaging. We work at large $M$ throughout, with bounds uniform in $p$
and $k$; below a fixed cutoff the procedure may simply fail.

\subsection{The Sampling Experiment and Its Statistic}\label{sec:statistic}

In this section $X$ denotes the lattice used in the experiment. It is
an orthogonal direct sum of at most $k$ copies of $L$, or of primitive
sublattices of $L$, together with one copy of $\Z$, which we call the
\emph{noise summand} because it plays the role of the LWE error. We fix
integral bases of the summands and a positive definite quadratic form
$\mat G$ on $X$, which may couple the summands. The experiment is
defined for any such lattice with at most $kp$ basis vectors outside
the noise summand.

The rows of the LWE matrix will be integral linear forms on $X$. We
draw the forms on the copies of $L$ from the same random metric as the
form on the noise summand, so that adding an integral combination of
the other coordinates to the noise coordinate is a symmetry of the
experiment.
\begin{enumerate}
\item Draw $s^2$ independent normal rows with mean zero and
covariance $\mat G$ into a matrix $\mat Z$, and put
$\mat V=\mat Z^\top\mat Z/s^2$, which is positive definite almost
surely. This $\mat V$ is used for all subsequent rows.
\item Draw $2m$ independent integral linear forms on $X$, conditional
on $\mat V$, where a form with coordinate vector $\vct w$ in the chosen
basis has weight
\begin{equation}\label{eq:weights}
                   \exp\bigl(-\vct w\mat V^{-1}\vct w^\top/(2q^2)\bigr).
\end{equation}
Write the forms as rows modulo $q$, keeping the noise column
$\vct c^\top$ separate.
\item Pad the remaining columns to $M$ columns with independent uniform
entries, and multiply on the right by a uniform invertible matrix over
$\Z_q$ to obtain $\mat A$. Split $(\mat A,\vct c^\top)$ into two batches of
$m$ rows. For each batch $(\mat A^{(i)},(\vct c^{(i)})^\top)$, publish
$(\mat A^{(i)},(\vct c^{(i)})^\top+\mat A^{(i)}(\vct z^{(i)})^\top)$
with an independent uniform $\vct z^{(i)}\in\Z_q^M$.
\end{enumerate}
For each batch, subtract the distinguisher's output on an independent
uniform pair from its output on the published pair, using fresh coins
for every run of the distinguisher. The \emph{statistic}
$\Phi_X(\mat G)$ is the expected product of the two differences; it
lies in $[-1,1]$. For the empty lattice, with no noise summand, both
published pairs are uniform and the statistic is zero.

Two invariances will be used repeatedly. A change of basis of the
summands other than the noise summand is absorbed by the uniform
invertible matrix. Adding a vector from those summands to the noise
coordinate is absorbed by the uniform secrets, since the added column
lies in the image of $\mat A$ even when the columns of $\mat A$ are
dependent. More precisely, pulling $\mat G$ back by such a change of
basis pulls the real rows back by the same change and pulls the
integral forms back by a weight-preserving bijection, so the
distribution of the published pairs \emph{conditional on corresponding
real rows} is unchanged. This is what supplies the periods in
Lemma~\ref{lem:flatdir}.

\begin{lemma}\label{lem:start}
For the noise summand alone with quadratic form $\sigma^2$, and every
sufficiently large good $M$, we have $\Phi_\Z(\sigma^2)\ge\theta_0$.
\end{lemma}
\begin{proof}
Write $x=\mat V/\sigma^2$, a positive scalar. Conditional on $x$, the
matrix $\mat A$ is uniform and the two batches are independent with
equal centered expectations, so the conditional statistic is a square,
whatever the sign of the distinguisher's advantage.

Suppose that $|x-1|\le M^{-B-5}$. The batch with discrete Gaussian
errors of deviation $q\sigma\sqrt x$ is within distance
$O(m/(q\sigma)+m|x-1|)=o(M^{-B})$ of the LWE distribution, since
$m\le64M^2$ and $q\sigma\ge2^{M/J}M^{-3}$ by~\eqref{eq:family}. Here
we used the comparison with the rounded normal from
Section~\ref{sec:pke}, and the fact that a change of the logarithm of
the deviation by $\delta$ changes the normal distribution by at most
$2|\delta|$ in total variation, since the derivative of the density with
respect to the log deviation is the density times the standardized
square minus one. The conditional statistic is therefore at least
$M^{-2B}/4$ on this event.

Finally, $x$ is the average of $h=s^2$ independent squared standard
normals. Its density is proportional to $x^{h/2-1}e^{-hx/2}$ on $x>0$,
with mode $1-2/h$, and its variance is $2/h$. The interval $[1/2,3/2]$
has probability at least $1/2$ for large $h$, so the maximum of the
density is bounded below by a positive constant, and the density
decreases by at most a constant factor from the mode to any point of
the interval $|x-1|\le M^{-B-5}$, since $h\le M^2$. This last interval
therefore has probability $\Omega(M^{-B-5})$, and averaging the
conditional square gives the claim.
\end{proof}

\subsection{Removing a Sublattice with Large Quotient}\label{sec:erase}

Two estimates will be used throughout, each with failure probability or
error at most $\epsilon^2/(2m+1)^2$ once $C$ is large enough. The first
is the concentration of the sample covariance,
\begin{equation}\label{eq:wishart}
                    \mat G/2\preceq\mat V\preceq2\mat G .
\end{equation}
To see it, whiten the rows. In a fixed unit direction the centered
square of a coordinate has cumulant generating function
$-u-\frac12\ln(1-2u)=O(u^2)$ for $|u|\le1/4$, so the average of $s^2$
of them deviates from one by more than $1/4$ with probability
$2e^{-\Omega(s^2)}$. A maximal $1/8$-separated subset of the unit
sphere has at most $17^{kp+1}$ points, by volume, and replacing a unit
vector by the nearest point of this set changes the value of a
quadratic form by at most a quarter of its operator norm. A union bound
over the net gives~\eqref{eq:wishart}. The second estimate is
\eqref{eq:flat} with $\Dmin(Y)\ge T/2$, $u\ge1/2$ and rank at most
$M^2$: there $u^2\Dmin(Y)^2\ge T^2/16$ exceeds $64\ln(M^2+1)$ and
$4e^{-\pi^2T^2/16}\le\epsilon^2/(2m+1)^2$ by~\eqref{eq:precision}.

\begin{lemma}\label{lem:erase}
Let $X'\le X$ consist of the noise summand together with a primitive
sublattice of the remaining summands, or let $X'=0$ when $X$ is the
noise summand alone. If $\Dmin(X/X')\ge T$ in the metric $\mat G$, then
$|\Phi_X(\mat G)-\Phi_{X'}(\mat G|_{X'})|\le\epsilon$.
\end{lemma}
\begin{proof}
Condition on real rows satisfying~\eqref{eq:wishart}. In the metric
$\mat V$ the quotient $Y=X/X'$ has $\Dmin(Y)\ge T/\sqrt2$. Represent a
form by the vector $\vct w\mat V^{-1}$ in this metric. Its restriction
to $X'$ fixes the component parallel to $\Span X'$, and every integral
form on $X'$ extends to $X$ by extending a basis. The components
orthogonal to $\Span X'$ run over a translate of $Y^*$, and the weights
\eqref{eq:weights} factor accordingly. By~\eqref{eq:flat} with $u=q$,
the sum of the weights over the orthogonal components is constant up
to the relative error above, so the distribution of the restricted
forms is the Gaussian distribution for $X'$ up to this error.
Prescribing the residues modulo $q$ of the values on lifts of a basis
of $Y$ selects a coset of $qY^*$ inside the translate; dividing lengths
by $q$ and applying~\eqref{eq:flat} with $u=1$ shows that these residues
are uniform up to the same relative error. A relative error of at most
$\delta\le1/2$ in each weight costs at most $4\delta$ in total variation
after normalization.

In an extended basis these uniform columns join the uniform padding.
If the noise summand is removed as well, its uniform residue makes both
published pairs uniform. The restricted real rows have exactly the
required distribution before conditioning. Adding the row errors,
paying once for the exceptional real rows, and allowing a factor two
for the signed statistic gives the bound.
\end{proof}

\subsection{Shears and Curvature}\label{sec:probe}

\subsubsection{Shearing the Metric}\label{sec:shear}

Let $Y$ be the first summand of the current lattice $X=Y\oplus X_0$;
it may be the noise summand only when $X_0=0$. Let $f=\rk Y$, and
let $\mat N$ be the Schur complement of $\mat G$ on $Y$, obtained by minimizing $\mat G$
over $\Span X_0$. We fix length coordinates $\mat R$ for this quotient
form and $\mat S$ for the input $L$, with Gram matrix $\mat G_L$: these
are square invertible dyadic matrices with
\[
 \mat N/4\preceq\mat R^\top\mat R\preceq\mat N,\qquad
 \mat G_L/4\preceq\mat S^\top\mat S\preceq\mat G_L .
\]
Thus $\mat N=\mat R^\top\mat A\mat R$ with $\mat I\preceq\mat A\preceq4\mat I$.
Let $K=\Lat(\mat R^{-1})$ be the dual of the coordinate lattice
$\Lat(\mat R^\top)$. By~\eqref{eq:maxquot}, the largest normalized determinant
of a quotient of $\Lat(\mat R^\top)$ is $1/\Dmin(K)$, so an upper bound on
this quantity is exactly a density guarantee in the sense of
Definition~\ref{def:dense}.

For a symmetric matrix $\mat D$ define the modified form
$\mat G[\mat D](\vct y,\vct w)=\mat G(\vct y,\vct w)+\vct y\mat R^\top\mat D\mat R\vct y^\top$,
and let $\mat\Theta$ be the gradient at $\mat D=\mat0$ of
$\mat D\mapsto\Phi_X(\mat G[\mat D])$ with respect to the trace inner
product. The differentiation under the Gaussian expectation that
justifies this gradient, even for an arbitrary bounded distinguisher,
is explained in Section~\ref{sec:local}. The data $\mat N,\mat R,\mat A,\mat\Theta$
refer to the current basis and metric; we hold the coordinates fixed
during a step, and a change of sublattice or metric calls for fresh
coordinates and a fresh gradient estimate.

When there is room for another copy of $L$, we add one as a new first
summand at scale $e>0$, and we couple it to $Y$ by a shear. For a real
$p\times f$ matrix $\mat x$ put
\begin{equation}\label{eq:shear}
 \begin{aligned}
 \mat G_{\mat x}(\vct u,\vct y,\vct w)&=\|e\vct u\mat S^\top+\vct y\mat R^\top\mat x^\top/s\|^2+\mat G(\vct y,\vct w),\\
 a(\mat x)&=\Phi_{L\oplus X}(\mat G_{\mat x}),\qquad
 b(\mat x)=\Phi_X(\mat G[\mat x^\top\mat x/s^2]).
 \end{aligned}
\end{equation}
Thus $b$ is the statistic of the experiment in which the new summand
is omitted by setting $\vct u=\vct0$, while minimizing over $\vct u$
removes the new square entirely, so the Schur complements of the old
summands are unchanged by the shear. For $\|\mat x\|_{\rm op}\le s$ the
Schur complement of the new summand dominates $e^2\mat G_L/8$, since
$e^2\|\vct u\mat S^\top\|^2\le2\|e\vct u\mat S^\top+\vct y\mat R^\top\mat x^\top/s\|^2+2\|\vct y\mat R^\top\|^2$
and $\mat G(\vct y,\vct w)\ge\|\vct y\mat R^\top\|^2$.

\subsubsection{Flatness and Curvature}\label{sec:flatcurv}

The following lemma is the heart of the search. Its first part says
that a quotient of large normalized determinant makes the current
statistic insensitive to a change of the metric. Its second part says
that a short nonzero vector in $L$, together with such a quotient,
makes the \emph{enlarged} statistic insensitive to a shear.

\begin{lemma}\label{lem:flatdir}
\begin{enumerate}
\item[\textup{(i)}] If $\Dmin(K)\le1/T$, then some unit vector $\vct z$
satisfies $|\Phi_X(\mat G[t\vct z^\top\vct z])-\Phi_X(\mat G)|\le2\epsilon$
for all $t\ge0$.
\item[\textup{(ii)}] If $\lambda_1(L)\le1$ and $\Dmin(K)\le1/(Tes)$,
then some matrix $\mat D_0$ with $\|\mat D_0\|_F=1$ satisfies
$|a(t\mat D_0)-a(\mat0)|\le\epsilon$ for all real $t$.
\end{enumerate}
\end{lemma}
\begin{proof}
Let $P\le K$ attain $\Dmin(K)$. For (i), keep the annihilator of $P$
in $Y$, namely the vectors $\vct y$ with $\vct y\mat R^\top\perp P$, together
with all of $X_0$. In the length coordinates $\mat R$, the quotient of
$Y$ by this annihilator is $P^*$, which has $\Dmin(P^*)\ge T$; its
actual quotient metric is at least as large, by minimization and
$\mat A\succeq\mat I$. Take a unit vector $\vct z\in\Span P$. Adding
$t\vct z^\top\vct z$ does not change the metric on the kept sublattice
and only increases the quotient, so Lemma~\ref{lem:erase} applied to
both forms gives (i).

For (ii), choose a nonzero $\vct v\in\Z^p$ with $\|\vct v\mat S^\top\|\le1$,
which exists since $\lambda_1(L)\le1$. A lattice of periods of the
shear is
\[
                   \Lambda=\{es(\mat S\vct v^\top)\vct h:\vct h\in P\}.
\]
Indeed, changing $\mat x$ by such a matrix adds
$\vct v\langle\vct h,\vct y\mat R^\top\rangle$ to $\vct u$, which is an
integral change of basis of $L\oplus X$, allowed also when $Y$ is the
noise summand. Rescaling shows that the dual of $\Lambda$ in its span
satisfies
\[
          \Dmin(\Lambda^*)=\Dmin(P^*)/(es\|\vct v\mat S^\top\|)\ge T.
\]

Periodicity gives approximate constancy on the whole span of
$\Lambda$ for the following reason. Write the columns of the new copy
in the real rows for $\mat G_{\mat x}$ as $e\mat Z_0\mat S$, with
$\mat Z_0$ a standard normal matrix of size $s^2\times p$. Conditional
on the columns of $X_0$, the columns of $Y$ are a fixed regression plus
\[
                         (\mat Z_1+\mat Z_0\mat x/s)\mat R ,
\]
where $\mat Z_1$ has independent $N(\vct0,\mat A)$ rows and $\mat Z_0$ is
independent of all older data. Fix $\mat Z_0$ and the component of
$\mat Z_1$ orthogonal to the column space of $\mat Z_0$. The remaining
component is $\mat Z_0\mat D/s$, where
$\mat D=s(\mat Z_0^\top\mat Z_0)^{-1}\mat Z_0^\top\mat Z_1$ has
conditional covariance $s^2(\mat Z_0^\top\mat Z_0)^{-1}\otimes\mat A$
in row order; this is the orthogonal projection of Gaussian columns,
and the two projections are independent.

With these data fixed, the shear parameter enters only through
$\mat x+\mat D$, and the conditional expected output of the
distinguisher is periodic modulo $\Lambda$ by the conditional
invariance of Section~\ref{sec:statistic}. The covariance of $\mat D$
dominates $\mat I/2$ except on the exceptional event
of~\eqref{eq:wishart} for $\mat Z_0$. Condition also on the component
of $\mat D$ orthogonal to $\Span\Lambda$. By~\eqref{eq:flat} on that
span, the remaining shift is nearly uniform modulo $\Lambda$, so a
translation anywhere in $\Span\Lambda$ changes the conditional
distribution by at most twice the deviation from uniformity. Integrate
over the conditioning, include the exceptional event, allow a factor
two for the signed statistic, and take any unit $\mat D_0$ in
$\Span\Lambda$.
\end{proof}

\subsubsection{Second Derivatives from Values}\label{sec:grid}

The statistic with the new summand omitted satisfies
\begin{equation}\label{eq:curvature}
        b''(\mat0)[\mat D,\mat D]=\frac{2}{s^2}\tr(\mat\Theta\mat D^\top\mat D).
\end{equation}
If $\mat\Theta$ is negative definite with a margin, then $b$ has
curvature in \emph{every} direction, and by the derivative estimate
below the second part of Lemma~\ref{lem:flatdir} will force $a-b$ to
have a large Hessian whenever its hypotheses hold. The issue is to
detect this without knowing $\mat D_0$. A Taylor estimate of fixed
order would need a step size depending on the current advantage, and
could raise its reciprocal to a power at every level. Instead we use a
grid.

\begin{lemma}\label{lem:grid}
Let $h=\ceil{20\log W}$ and $z_i=i/(32h)$ for $-h\le i\le h$. For
$\|\mat D\|_F\le2$, let $F(z)$ be one of $a(z\mat D)$, $b(z\mat D)$, or
their difference, possibly with a constant subtracted. Then
\[
                 |F''(0)|\le C_1h^2\max_{|i|\le h}|F(z_i)|+W^{-20}
\]
for an absolute constant $C_1$.
\end{lemma}
\begin{proof}
Use the same real rows for both experiments, ignoring the new columns
in the case of $b$. Under the distribution at $z=0$, translating the
mean of $\mat Z_1$ by $z\mat Z_0\mat D/s$ multiplies the density by
$\exp(zX-z^2V/2)$, where, conditional on $\mat Z_0$,
\[
 X\sim N(0,V),\qquad V=\|\mat Z_0\mat D\mat A^{-1/2}\|_F^2/s^2 .
\]
This is the Gaussian likelihood ratio, and the remaining conditional
test is a fixed bounded function of the rows. At $r=1/8$ the sum of the
absolute values of the Taylor coefficients weighted by $r^{\rm degree}$,
excluding any subtracted constant, is at most
\[
       2\,\E e^{r|X|+r^2V/2}\le4\,\E e^{r^2V}=O(1),
\]
because $V$ is a sum of independent squared standard normals with
nonnegative weights adding up to at most four, and
$\E e^{ug^2}=(1-2u)^{-1/2}$ with $-\ln(1-v)\le2v$ on $[0,1/2]$. This
justifies termwise integration, and the Taylor polynomial of degree
$2h$ approximates $F$ at the grid points to within $O(4^{-2h})$.

For a polynomial of degree at most $2h$, the second derivative at zero
is a linear combination of the values at the grid points whose
coefficients have absolute values adding up to $O(h^2)$. Indeed, in
units of the grid spacing, the Lagrange basis polynomial at $i\ne0$ has
second derivative of absolute value
\[
                \frac{2(h!)^2}{i^2(h-i)!(h+i)!}\le\frac2{i^2}
\]
at zero, as one sees by factoring out the root at the origin in
$\prod_{l\ne i}(x-l)/(i-l)$ and differentiating the remaining product
once, using $\sum_{l\ne0,i}(-1/l)=1/i$; the coefficient at $i=0$ is
minus the sum of the others, since constants have zero second
derivative. Rescaling by $(32h)^2$ and applying this formula to the
Taylor polynomial, whose second derivative at zero is exact, gives the
claim with total error below $W^{-20}$.
\end{proof}

\subsection{The Algorithm}\label{sec:local}

We now describe the procedure of Lemma~\ref{lem:dense}. After an
initial test of a reduced basis, each level consists of two phases.
First we enlarge the metric along directions of small signed loss until
the curvature test applies. Then we either pass to the next level or
stop. We show that if $L$ has a short nonzero vector, then accurate
estimates at a sufficiently large good parameter give the density
guarantee on stopping. Bit costs and sampling errors are analyzed in
Section~\ref{sec:bits}.

Level zero consists of the noise summand alone with quadratic form
$\sigma^2$. Level $i$ is reached by adding copy $i$ of $L$ at scale
$e_i$. We choose
\begin{equation}\label{eq:scales}
 g=2^{\ceil{\log(16T/\sigma)/k}},\qquad
 e_i=\frac{\sigma g^{i-1}}{4Ts}\quad(1\le i\le k),\qquad
 \Gamma(p)=16Tsg .
\end{equation}
Here $s$ depends on $p$ while $T$ and $g$ do not. Since
$s=O_B(\sqrt p\,J)$, $T=O_B(J)$ and $g\le2(16T)^{1/k}M^{3/k}$, this
gives~\eqref{eq:gamma}, and $\Gamma$ is nondecreasing in $p$, as
Section~\ref{sec:collect} requires. All scales and their reciprocals
are polynomial in $M$, because $g^k\le2^k\cdot16T/\sigma$.

On entering level $i$ the algorithm estimates the sign of the
difference between the current statistic and the statistic with the
first summand omitted. The analysis maintains the invariant
\begin{equation}\label{eq:entry}
       |\Phi_X(\mat G)-\Phi_{X_0}(\mat G|_{X_0})|\ge\theta_i
\end{equation}
at entry to each level. It holds at level zero by
Lemma~\ref{lem:start}, and on accurate estimates the rule for advancing
in Section~\ref{sec:advance} preserves it; the algorithm never tests
\eqref{eq:entry} directly. Within a level the second statistic stays
fixed, since we change only the first summand $Y$ or its diagonal
block of the metric. The sign $\nu\in\{-1,1\}$ of the difference at
entry orients all derivatives at the level. For $i>0$ the first summand
is a primitive sublattice of $L$ whose Schur complement dominates
$e_i^2/8$ times its original metric, by~\eqref{eq:shear}: positive
additions preserve this inequality, and restricting the first summand
restricts the Schur form. The noise summand starts at length $\sigma$,
and the bounds on the Schur complements of older summands persist by
minimization.

\paragraph{Making the curvature definite.}
First compute the basis~\eqref{eq:strongbasis} for $L$. If its first
vector has length at most $\Gamma(p)$, return the rank-one sublattice it
generates; this sublattice is $\Gamma(p)$-dense, as noted after
Definition~\ref{def:dense}. Otherwise $\lambda_1(L)\ge2^{-p/3}$, by
considering the last nonzero coefficient of any lattice vector, since
$\Gamma(p)\ge1$.

All comparisons of statistics use estimates. We analyze the algorithm
on the event that every estimate has absolute error at most $W^{-40}$,
and bound the probability of this event and the running time of every
execution in Section~\ref{sec:bits}. Use the sign of the estimated
difference at entry, with $+1$ in case of a tie; on this event the
sign is correct by~\eqref{eq:entry}.

For $\|\mat D\|_{\rm op}\le1/2$, the first and second directional
derivatives of $\Phi_X(\mat G[\mat D])$ in symmetric directions of
Frobenius norm at most two are bounded by $M^{30}$. Indeed, only the
$s^2$ Gaussian regression residuals in the coordinates $\mat R$ vary,
and their covariance is $\mat A+\mat D$. For one row $\vct u$ at
covariance $\mat C_0$, the derivative of the log density in a direction
$\mat F$ is
\[
 -\tfrac12\tr(\mat C_0^{-1}\mat F)+\tfrac12\vct u\mat C_0^{-1}\mat F\mat C_0^{-1}\vct u^\top ,
\]
and the next derivative replaces one inverse at a time by
$-\mat C_0^{-1}\mat F\mat C_0^{-1}$. Both are $O(f+\|\vct u\|^2)$
because $\mat I/2\preceq\mat C_0\preceq5\mat I$. Sum over the rows, and
for the second derivative of the density include the square of the
first log derivative. Integration against the bounded test costs
$O((s^2f)^2)$ by Gaussian fourth moments, and local domination by a
polynomial times a Gaussian justifies the differentiation.

Set $\tau=\theta_i/M^{12}$ and $\delta=W^{-5}$. At a level, repeat the
following two steps.
\begin{enumerate}
\item Reduce the current first summand in its Schur metric, and
restrict it to the prefix of the reduced basis ending at the last
Gram--Schmidt length below $T$. The discarded suffix has $\Dmin\ge T$
by Theorem~\ref{thm:basis} and the observation at the end of
Section~\ref{sec:effective}, and Schur minimizations compose, so this
restriction changes the statistic by at most $\epsilon$ by
Lemma~\ref{lem:erase}. An empty prefix ends the search in failure.
\item Recompute $\mat R$ and estimate the symmetric gradient
$\mat\Theta$ by forward differences with step $\delta$ in the
coordinate directions, varying both symmetric positions and halving for
an off-diagonal entry. The estimate $\widehat{\mat\Theta}$ has Frobenius
error at most $2M(2W^{-40}/\delta+M^{30}\delta)<\tau/4$. If
$\nu\widehat{\mat\Theta}\preceq-2\tau\mat I$, the adjustment is
complete, and on the accurate event
\begin{equation}\label{eq:neg}
                         \nu\mat\Theta\preceq-\tau\mat I .
\end{equation}
Otherwise find a dyadic vector $\vct z$ with $1/2\le\|\vct z\|\le1$ and
$\nu\vct z\widehat{\mat\Theta}\vct z^\top\ge-5\tau/2$, and replace
$\mat G$ by $\mat G[\delta\vct z^\top\vct z]$. On the accurate event
$\nu\vct z\mat\Theta\vct z^\top\ge-3\tau$.
\end{enumerate}
Each update is computed by rational elimination, as detailed in
Section~\ref{sec:bits}. By the derivative bound it costs at most
$4\tau\delta$ in signed statistic, while the logarithm of the squared
determinant of $Y$ in its Schur metric increases by
$\ln(1+\delta\vct z\mat A^{-1}\vct z^\top)\ge\delta/32$, by the rank-one
determinant identity and $\mat A\preceq4\mat I$.

Just before each update, the retained prefix of the freshly reduced
basis has Gram--Schmidt lengths at most $2^pT$, by the last length and
the ratios, while the minimum of the Schur form is at least
$e_i2^{-p/3}/\sqrt8$ for $i>0$ and $\sigma$ for the noise summand.
Minkowski's theorem therefore bounds the logarithm of the squared
determinant below by $-O(M^2)$, and the lengths bound it above by
$O(M^2)$. There are at most $p+1$ runs of updates without a strict
restriction, so fewer than $M^6/\delta$ updates suffice for large $M$,
and we impose this cap. The total signed loss, including the
restrictions, is at most $4M^6\tau+(p+1)\epsilon<\theta_i/2$. In
particular, on an accurate run satisfying~\eqref{eq:entry} the first
summand can never be restricted to zero, since that would give the
omitted statistic.

\subsubsection{Advancing or Stopping}\label{sec:advance}

At a level $i<k$, take $e=e_{i+1}$. For every matrix $\mat D$ which is
a single coordinate matrix or the sum of two distinct coordinate
matrices, estimate $a(z_l\mat D)-b(z_l\mat D)$ on the grid of
Lemma~\ref{lem:grid}. If some estimated difference has absolute value
at least $2\theta_{i+1}$, keep the sheared metric with the new summand
and go to level $i+1$. On accurate estimates this preserves
\eqref{eq:entry}, since $b$ is the new omitted statistic and
$2W^{-40}\le\theta_{i+1}$. All shears used have norm less than one, and
the list of $O(M^4h)$ grid points is fixed once $p$ and $f$ are known.

Suppose that no grid point works. Then all differences on the grids
have absolute value at most $3\theta_{i+1}$, and by Lemma~\ref{lem:grid}
and polarization every entry of the Hessian of $a-b$ at zero is
$O(h^2\theta_{i+1}+W^{-20})$. These Hessians exist by the same Gaussian
differentiation, or by the likelihood ratio in the proof of
Lemma~\ref{lem:grid}. In any direction of Frobenius norm one, the
Hessian is therefore bounded by $pf$ times this entry bound, which is
$o(\tau/s^2)$ because $pf\le M^2$, $h\le M$ for large $M$, and
$\theta_{i+1}=\theta_i/A_0$. On the other hand, \eqref{eq:neg} and
\eqref{eq:curvature} give $|b''(\mat0)[\mat D,\mat D]|\ge2\tau/s^2$ in every
such direction. If $\lambda_1(L)\le1$, then Lemma~\ref{lem:flatdir}(ii)
and Lemma~\ref{lem:grid} applied to $a(z\mat D_0)-a(\mat0)$ would
contradict this, unless
\begin{equation}\label{eq:stuck}
                          \Dmin(K)>1/(Te_{i+1}s).
\end{equation}
At the noise summand $\Dmin(K)\le2/\sigma$, since the metric has only
increased, while the right side of~\eqref{eq:stuck} equals $4/\sigma$
there. Hence, if $L$ has a short vector, the algorithm must advance
from level zero.

At level $i=k$ there is no room for another copy, and we omit the grid
test. Now \eqref{eq:neg} forces $\Dmin(K)>1/T$: otherwise
Lemma~\ref{lem:flatdir}(i) with $t=\delta$ and the second derivative
bound would give $|\vct z\mat\Theta\vct z^\top|\le2\epsilon/\delta+M^{30}\delta<\tau$.

In either stopping case with $i>0$, the algorithm returns $Y$ after
checking that its normalized determinant in the original metric is at
most $\Gamma(p)$, and fails if the check fails. A stop at the noise
summand returns failure. To verify the density guarantee when
$\lambda_1(L)\le1$, note that every quotient of $\Lat(\mat R^\top)$ has
normalized determinant at most $1/\Dmin(K)$ by~\eqref{eq:maxquot}, and
that returning to the original metric costs a factor at most
$\sqrt{32}/e_i$, also on quotients, by minimization. So every quotient
of $Y$ in the original metric has normalized determinant at most
\[
 \frac{\sqrt{32}}{e_i}
 \begin{cases}
      Te_{i+1}s & (1\le i<k),\\
      T          & (i=k)
 \end{cases}
 \ \le\ \Gamma(p),
\]
which is $\Gamma(p)$-density. The case $i=k$ uses $g^k\ge16T/\sigma$
from~\eqref{eq:scales}; this is what dictates the first scale and the
geometric growth of the later ones.

\subsubsection{Bit Complexity and Accuracy}\label{sec:bits}

Two independent issues require care. The calls to the distinguisher
involve real random covariances, and a cost polynomial in the
\emph{current} bit length need not remain polynomial over many changes
of the metric.

\paragraph{Storing the metric.}
We use integral basis coordinates and cap all loops as above; a failed
check can always return failure. When the prefix is the whole basis we
keep the stored basis, which has the same determinant as the freshly
reduced basis used in the termination argument. After a strict
restriction the retained reduced vectors have Schur lengths at most
$(p+1)2^pT$ by size reduction, and original lengths at most
$\sqrt8/e_i$ times this for a copy of $L$. Together with the bound on
the inverse of the input Gram matrix, all stored basis vectors of
sublattices of $L$ have bit length polynomial in $M$ and in the input
length $b_0$, and changes between such bases use nonsingular minors.

We bound the sizes of the forms independently of their denominators.
Relative to the orthogonal sum of the original forms, with a unit form
on the noise summand, the current form is bounded below by
$\min(\sigma^2,\min_ie_i^2/8)/(k+1)$, by averaging the individual Schur
lower bounds. A positive update at most doubles the form, because
$\mat G\ge\|\vct y\mat R^\top\|^2$, and a shear costs at most a factor three
relative to the old form plus $e_i^2\mat G_L$, by~\eqref{eq:shear}.
Restriction preserves these comparisons. With the caps, the norms of
the stored Gram matrices and of their inverses are therefore at most
$2^{\poly(W,b_0)}$. For the inverse in a basis of a sublattice, the
integer matrix of full row rank has a right inverse of polynomial bit
length obtained from a nonzero minor, and the same bounds hold for
Schur complements by minimization.

To be specific, we take a triangular square root of a Gram matrix,
scale it by $3/4$, and round its entries to a common dyadic mesh,
refining the mesh until the two inequalities required of $\mat R$ or
$\mat S$ hold exactly. By the bound on the inverse, polynomially many
digits suffice, since an additive error below one eighth of the
smallest singular value of the unscaled root is enough. Elimination
expresses the root through rational quantities and square roots of
positive rational pivots, so bisection suffices. To find an update
direction we test $\nu\widehat{\mat\Theta}+2\tau\mat I$ for negative
semidefiniteness by successive pivots and Schur complements, which
either certify it or produce, by back substitution, a vector on which
the form is positive: a positive diagonal entry works directly, a zero
diagonal entry with a nonzero off-diagonal entry gives a positive value
on two coordinates after a small signed perturbation, and a zero row can
be dropped. We scale the result to length $3/4$ and round to dyadic
coordinates within $\tau M^{-40}$ in norm, which gives the stated
Rayleigh quotient bound since the estimate has norm at most $M^{30}+1$
on accurate runs; we then check the norm and the estimated bound
$\nu\vct z\widehat{\mat\Theta}\vct z^\top\ge-5\tau/2$, failing if the
check fails.

Only the rounded square roots and the rounded directions enter a
stored update or shear, and their bit lengths are bounded independently
of the denominator of the old metric by the magnitude bounds and the
specified precisions. The rational scales, the grid and the step sizes
have polynomial bit length. Each step adds polynomially many bits to a
common denominator, and integral changes of basis add none. This gives
a uniform polynomial bound in $W$ and $b_0$ on the stored data and on
each temporary computation, including the gradient estimates.

\paragraph{Sampling the statistic.}
We describe a bounded-time sampler whose mean has error at most
$W^{-100}$ for every query. When the modulus is at the lower end
of~\eqref{eq:family}, it matters that we choose a basis separately in
each summand, whose rank is at most $p$ even though the whole lattice
can have rank $kp+1$.

For a nonempty query, take the orthogonal sum of the original metrics
on the summands and the unit metric on the noise summand. The queried
form $\mat G$ dominates this sum times $M^{-O(1)}$ by the Schur bounds
above, since even a difference probe changes the form by a relative
amount at most $2\delta$. In each summand use the
basis~\eqref{eq:strongbasis} for its original metric. Each summand has minimum at
least $\min(1,\lambda_1(L))\ge2^{-p/3}$ after the initial test, so all
Gram--Schmidt lengths of the concatenated basis, in the orthogonal sum,
are at least $2^{-2p/3}$. Each such length is the minimum norm of a
basis vector after subtracting a real combination of the earlier ones,
so in \emph{any} metric dominating $\mat G/4$ the same basis has all
Gram--Schmidt lengths at least $2^{-3d_q/4}$ for large $M$, because
$p\le d_q$ and $d_q\ge M/J$. This basis is used only for sampling, and
we convert the integer evaluations back to the query basis afterwards.

Construct the real rows to mesh precision as in Section~\ref{sec:pke},
retaining a rational approximation $\widetilde{\mat V}$ of the sample
covariance within relative error $2^{-8M}$ in the quadratic form order,
on the good event of~\eqref{eq:wishart}, apart from probability
$o(W^{-100})$. Explicitly, choose a polynomial-size integer $b_1$ with
$\|\mat G\|$, $\|\mat G^{-1}\|$ and the norm of the triangular root at
most $2^{b_1}$, and use $D=100(b_1+M+\ceil{\log W})^2$ binary digits for
the root and for the standard normal draws. On the coupling with all
normal variables of absolute value at most $D$, each entry of a row has
error at most $(M+1)(2^{b_1}+D+1)2^{-D}$, and expanding the Gram
product makes the operator error below $2^{-8M-2-b_1}$, which suffices
by~\eqref{eq:wishart}. The coupling and the normal tail give the
stated exception.

Both $\mat V$ and $\widetilde{\mat V}$ dominate $\mat G/4$ on this
event. Replacing $\mat V$ by $\widetilde{\mat V}$ in~\eqref{eq:weights}
costs $O(M2^{-8M})$ per row: enclose both weight functions between
those for $\mat V$ with $q$ replaced by $q\sqrt{1\pm2^{-8M}}$. At
either deviation $u$ the sum of the weights is
\[
    \sqrt{\det\mat V}\,(2\pi u^2)^{\rk X/2}\bigl(1+O(e^{-M^2})\bigr)
\]
by~\eqref{eq:flat} for the primal lattice, whose $\Dmin$ is at least
$2^{-3d_q/4}$ by the Gram--Schmidt lengths and the observation at the
end of Section~\ref{sec:effective}; thus $u\Dmin\ge2^{d_q/4-1}$ with
$d_q\ge M/J$. The ratio of the two enclosing sums is $1+O(M2^{-8M})$,
which bounds the total variation after normalization.

We use Klein's randomized nearest-plane procedure~\cite{Kle} as
analyzed for Gaussian sampling by Gentry, Peikert and
Vaikuntanathan~\cite[Section 4.2]{GPV}. Take the dual of the
concatenated basis in the metric
$\widetilde{\mat V}$. In the reversed dual basis the Gram--Schmidt
lengths are the reciprocals of the primal ones in reverse order, by the
inverse transpose of a triangular matrix. Choose the integer
coefficients from last to first: if the current Gram--Schmidt length is
$l$ and the later coefficients already contribute $c$ times the current
orthogonalized vector, sample an integer with center $-c$ and deviation
$q/l$ by the sampler of Section~\ref{sec:pke} with $P=M^2$. By
orthogonality, the product of the unnormalized weights is exactly
\eqref{eq:weights} for $\widetilde{\mat V}$. Since $q/l\ge2^{d_q/4}$,
the normalizing constants are $\sqrt{2\pi}q/l$ up to a uniform relative
error $O(2^{-d_q/4})$, so the joint relative error before scalar
sampling is $O(M2^{-d_q/4})$. The squared deviations and the
coefficients used to compute $c$ are rational, obtained by elimination,
and by the proposal cap each step increases one plus the maximum
absolute coefficient by at most a factor of polynomial bit length.
Finally convert the dual vector back to integral evaluations in the
original basis.

Check that $\widetilde{\mat V}$ is positive definite before
orthogonalizing, and check the primal bounds $l_i\ge2^{-3d_q/4}$ before
sampling, comparing fourth powers so as to use only rationals. A uniform
square matrix modulo $q$ is invertible exactly when its determinant is
odd; exposing its columns modulo two gives probability
$\prod_{j=1}^M(1-2^{-j})\ge1/4$, so we cap rejection sampling at $M^2$
attempts. On a failed check or an exhausted cap, use zero as the value
of this sample. The errors from the polynomially many rows, the
defaults and the exceptional events add up to less than $W^{-100}$,
because $\log W=O_B(J^2)$ and $d_q\ge M/J$.

\paragraph{The probability of an accurate run.}
Each requested statistic is estimated by a fresh average of
$\ceil{W^{110}}$ bounded samples. By the variance bound, the estimate
has error below $W^{-40}$, including the bias, except with probability
$O(W^{-30})$. The caps allow at most $W^{10}$ requests, counting the
grids, the gradient entries and all levels. Conditional on any accurate
history, the next estimate has the stated guarantee, so a union bound
gives probability above $9/10$ for an accurate run. The bit cost is
$\poly(W,b_0)=M^{O_B(k)}\poly(b_0)$ on every execution, whether or not
the run is accurate and whether or not the distinguisher has any
advantage. This completes the proof of Lemma~\ref{lem:dense}. \qed

\section{The Second Reduction: Lowering the Degree}\label{sec:degree}

In this section we prove Theorems~\ref{thm:sqrt} and~\ref{thm:main}.
We keep the Veronese lattice and the projection $\mat\pi_S$ of
Section~\ref{sec:projection}, but we run the search on the full
Veronese lattice rather than on its image, and we use a second
determinant bound.

\subsection{Keeping the Full Tuple}\label{sec:ov:large}

At factor $n^{2/5}$, our goal is to take the degree $t$ close to $n^{3/5}$.
We already know how to build $X=\Ver_t(L)$ and choose $S$ so that, on
a $\no$ instance, $\lambda_1(\mat\pi_SX)\ge n^{(1/10-o(1))t}$ at this
degree. Our upper bound
on $\rk(\mat\pi_SX)$ is as large as $n^{(2/5+o(1))t}$, so the argument of
Section~\ref{sec:projection} loses too much in~\eqref{eq:overviewcost}.

Suppose for a moment that we could charge only for the rank $r$ of the
sublattice $U$ returned by the search. The check
$\Delta(\mat\pi_SU)\le\sqrt r\,e^t$, together with $\mat\pi_SU\ne0$, would give
\[
               n^{(1/10-o(1))t}\le\lambda_1(\mat\pi_SX)\le r\,e^t.
\]
This does not immediately help, since the search might return the whole
lattice. But it says that on a $\no$ instance \emph{any} sublattice
passing the check must contain an enormous number of independent
directions. We count these directions by degree.
Eliminate degree one in $U$, then degree two, and so on. If the $j$-th
step accounts for $r_j$ dimensions, then $\sum_jr_j=r$ and
$r_j\le n^j$. A rank as large as the one forced above cannot therefore
come mostly from degrees $j=o(t)$. We measure this by the mean degree
$\bar j=\sum_jjr_j/r$.

Here the distinction between projecting and eliminating becomes
essential. In the lattice of pairs $(a,b)$ with $b-a$ even, projecting
onto $b$ gives $\Z$, while eliminating $a$ first gives $2\Z$. In degree
$j$, elimination gains a factor $j!$ by Lemma~\ref{lem:extract}. We
would lose the premise for this gain if we discarded the other degrees
at the outset, which is why the search works in $X$ and carries the
projection $\mat\pi_S$ along.

\paragraph{The required determinant bound.}
In rank $r_j$ we have to beat a normalized determinant proportional to
$\sqrt{r_j}$, and Minkowski's theorem goes the wrong way. We need a
lower bound that \emph{increases} with $r_j$. For the normalized
symmetric power $\Symm^j(L)$ the bound we will prove is
\[
 \Delta(Y)\ge\left(\frac{\Dmin(L)}{\Lambda}\right)^{\!j}
                  \sqrt{\frac{r_j}{N_j}}
 \quad\text{for every subgroup }Y\le\Symm^j(L)\text{ of rank }r_j>0,
 \qquad \Lambda=(\ln(3n))^{C_0}.
\]
The $j$-th piece after elimination lies in $\sqrt{j!}\,\Symm^j(L)$,
which contributes a further factor $\sqrt{j!}$. Since
$N_j\le(2en/j)^j$ and $\Dmin(L)>n^{\kappa-1/2}$ on a $\no$ instance,
the gain over $\sqrt{r_j}$, in the metric of $X$, is at least
\[
             t^{-1/2}\left(\frac{c\,j}{n^{1-\kappa}\Lambda}\right)^{\!j}.
\]
One factor $\sqrt j$ per tensor position comes from the factorial and
the other from counting symmetric coordinates. Together they explain
the degree $n^{1-\kappa}$, up to logarithms.

Determinants multiply along successive quotients, and projecting a
quotient onto a coordinate can only decrease its determinant, so the
product of the determinants of the eliminated pieces is a lower bound
on $\det U$. Taking logarithms gives a weighted average of the gains
with weights $r_j/r$. Replacing the individual normalizations
$\sqrt{r_j}$ by $\sqrt r$ costs half the entropy of these weights,
which is at most $\frac12\ln t$. The function
$j\mapsto j\ln(cj/(n^{1-\kappa}\Lambda))$ is convex, so the very same
mean degree that the image forces to be large gives a lower bound on
the full determinant, and this contradicts $\Delta(U)\le\sqrt r\,e^t$
once $t\ge n^{1-\kappa}\Lambda\ln(3n)$.

\paragraph{Paying only for the answer.}
The Dense Sublattice Lemma pays for the rank of its input. We apply it
to successive quotients, collecting sublattices as we go. If a short
vector is not yet in the collected sublattice, its image in the
quotient is still short and nonzero, so with high probability we can
continue until all short vectors are covered. A proper nonzero answer
lets us restart the whole procedure in a smaller rank, and when we
finally return the entire current lattice, the input and output ranks
of the last round agree.

There is one complication. A small determinant need not give a small
determinant after projection, because a kernel of very small
determinant can disappear. This is exactly why Lemma~\ref{lem:dense}
bounds the normalized determinant of every quotient of its answer.

\subsection{Searching Relative to a Projection}\label{sec:interfaces}

We consider a lattice $X$ together with a linear map
$\mat\pi\colon\Span X\to W$ into an inner product space $W$. We specify a
basis of $X$ and a basis of $W$ by positive definite rational Gram
matrices, and we assume that $\mat\pi$ is a contraction,
$\|\mat\pi\vct v\|\le\|\vct v\|$ for all $\vct v$, with a rational matrix in
the specified bases. Clearing denominators shows that $\mat\pi X$ is
discrete. Determinants of images are computed in the metric of $W$;
the zero image has determinant one and no normalized determinant. In
our application $\mat\pi$ is the restriction of an orthogonal projection,
so it is automatically a contraction. A kernel is allowed, and so is
$\mat\pi=\mat0$.

\begin{definition}[Acceptable sublattice]\label{def:acceptable}
Let $\Gamma\colon\Z_{\ge1}\to[1,\infty)$ be nondecreasing. A subgroup
$U\le X$ is \emph{$\Gamma$-acceptable} for $(X,\mat\pi)$ if, with
$r=\rk U$,
\begin{enumerate}\renewcommand{\labelenumi}{(\roman{enumi})}
\item $r>0$ and $\mat\pi U\ne0$;
\item $\Delta(U)\le\Gamma(r)$;
\item $\Delta(\mat\pi U)\le\Gamma(r)$.
\end{enumerate}
\end{definition}

Both comparisons use the rank $r$ of $U$ itself, even when
$\rk(\mat\pi U)<r<\rk X$. This matters because the threshold in
Proposition~\ref{prop:separation} grows like $\sqrt r$, so a bound
established at rank $\rk X$ may be too weak for a smaller answer. The
search below therefore restarts whenever a round ends with a proper
nonzero sublattice. For the integer thresholds used by the algorithm
the checks are exact: for a lattice of rank $d>0$ with Gram matrix
$\mat G'$ the comparison is $\det\mat G'\le\Gamma(r)^{2d}$.

The two normalized determinants can be very different even for a
coordinate projection. If $U$ is generated by $K^{-1}\vct e_1$ and
$K\vct e_2$ for an integer $K>1$, and $\mat\pi$ projects onto the second
axis, then $\Delta(U)=1$ and $\Delta(\mat\pi U)=K$; with generators
$\vct e_1,K\vct e_2$ and projection onto the first axis the two values
are $\sqrt K$ and $1$. In Proposition~\ref{prop:separation} the image
forces a lower bound on the rank, and the rank forces a lower bound on
the full determinant.

\begin{theorem}\label{thm:search}
Let $\Gamma$ be the nondecreasing integer threshold of~\eqref{eq:gamma}.
There is a randomized procedure which takes $(X,\mat\pi)$ as above with
$1\le\rk X\le M/k$ and a positive unary confidence parameter $P$, runs
in time $M^{O_B(k)}\poly(b',P)$ on every execution, where $b'$ is the bit
length of the whole input, and returns either failure or a primitive
sublattice $U\le X$, possibly zero. At every sufficiently large good
$M$, with probability at least $1-2^{-P}$ on each input, it returns a
sublattice containing \emph{every} vector of $X$ of length at most one.
On every execution, a nonzero return $U$ of rank $r$ satisfies
\begin{equation}\label{eq:both}
  \Delta(U)\le\Gamma(r),\qquad
  \Delta(\mat\pi U)\le\Gamma(r)\quad\text{if }\mat\pi U\ne0 .
\end{equation}
The procedure outputs a basis of $U$ in the original integer
coordinates, and it verifies both determinant bounds on every nonzero
return, using $\det0=1$ when the image vanishes.
\end{theorem}

\subsubsection{Collecting the Sublattices}\label{sec:collect}

\begin{proof}[Proof of Theorem~\ref{thm:search}]
Start with $L=X$. At the beginning of each round set $p=\rk L$ and
$V=0$. While $V\ne L$, apply the procedure of Lemma~\ref{lem:dense} to
the quotient $L/V$. If it returns a nonzero sublattice, lift it to its
full preimage $V'$ in $L$, and replace $V$ by $V'$ only if
\[
    \det V'\le\Gamma(p)^{\rk V'}\qquad\text{and}\qquad
    \det(\mat\pi V')\le\Gamma(p)^{\rk(\mat\pi V')}.
\]
Try up to $P+4J+10$ times, independently, to enlarge $V$, and end the
round if all trials fail. If the final $V$ is $0$ or $L$, return $V$.
Otherwise start a new round with $L=V$, in its original metric
restricted to $V$. A nonzero return has therefore passed both checks at
its own rank; this is the reason for starting a new round even when a
proper sublattice has passed both checks at the preceding, possibly
much larger, rank.

We first explain why a dense answer of the local procedure passes both
checks. Write $Y=V'/V$ and $d=\rk Y$. The bound on $V$ holds by
induction, starting from $\det0=1$, and
$\Gamma(p-\rk V)\le\Gamma(p)$, so
\[
 \det V'=\det V\cdot\det Y\le\Gamma(p)^{\rk V}\,\Gamma(p)^{d}.
\]
For the image, let $\mat P_0$ be the orthogonal projection off
$\Span(\mat\pi V)$. The map $\vct x+V\mapsto\mat P_0\mat\pi\vct x$ on $L/V$ is
well defined and a contraction, since
$\|\mat P_0\mat\pi\vct x\|\le\|\mat\pi(\vct x-\vct v)\|\le\|\vct x-\vct v\|$ for
every real $\vct v\in\Span V$. Its kernel $K$ in $Y$ is a primitive
sublattice, and the induced map on $Y/K$ is still a contraction, by the
same minimization, and injective on the real span by rationality. If
$d'=\rk(\mat P_0\mat\pi V')>0$, density of $Y$ therefore gives
\[
   \det(\mat P_0\mat\pi V')\le\det(Y/K)\le\Gamma(p)^{d'} ,
\]
and for $d'=0$ the bound holds by convention. Finally
$K'=\mat\pi V'\cap\Span(\mat\pi V)$ contains $\mat\pi V$ with finite index, so
$\det K'\le\det(\mat\pi V)$, and~\eqref{eq:quot} applied to this primitive
sublattice of $\mat\pi V'$ gives
\[
 \det(\mat\pi V')=\det K'\cdot\det(\mat P_0\mat\pi V')
         \le\Gamma(p)^{\rk(\mat\pi V)+d'} .
\]

Now suppose that some vector of $L$ of length at most one lies outside
$V$. Then the quotient $L/V$ has a nonzero vector of length at most
one, so at a sufficiently large good parameter, conditional on the
history before the current group of trials, the probability that all
$P+4J+10$ trials fail is at most $10^{-(P+4J+10)}$. There are at most
$(M+1)^2$ groups of trials, by the strict changes of rank, so except
with probability $2^{-P}$ every restriction keeps all these vectors. No
guarantee is needed from a trial on a quotient that has no such
vector.

All checks use squared determinants and exact arithmetic. An image
basis is computed by extending a basis of the kernel and taking the
images of the additional basis vectors, by Lemma~\ref{lem:sections},
and its Gram matrix in the metric of $W$. We store accepted sublattices
by reduced bases in $X$. Their determinants are at most
$\Gamma(\rk X)^{\rk X}$ by the checks, and each Gram--Schmidt length is
at least $2^{-M}\lambda_1(X)$, which is at least $2^{-\poly(M,b')}$ by the
bound on the inverse Gram matrix. The product therefore bounds every
length by $2^{\poly(M,b')}$, and size reduction with the inverse Gram
bound gives polynomial bit length in the original coordinates. All
quotients are rebuilt from these stored bases, so each lift, check and
reduction costs one polynomial on data of bounded size, and the costs
add over the rounds.
\end{proof}

\begin{remark}\label{rem:whytight}
For the first check we used only $\Delta(Y)\le\Gamma(p)$. For the
second, the kernel $K$ can be any primitive sublattice of $Y$, which is
why we need the bound on all quotients of $Y$. Note that density of
$Y=V'/V$ does not imply density of the preimage $V'$: take $L$
generated by $2\vct e_1,\vct e_2/2,\vct e_3$, let $V$ be generated by
the first two vectors, and let $\mat\pi=\id$. Then $V$ and $L$ have
normalized determinant one and $Y=L/V$ is $1$-dense, but $L$ has the
quotient $2\Z\vct e_1$ of normalized determinant two.
\end{remark}

\subsection{Elimination of Low Degrees}\label{sec:extraction}

For a coordinate projection, the image of the whole lattice in a given
degree and the degree-$j$ piece after eliminating the lower degrees can be
different lattices. For the image in a single degree we have
\begin{equation}\label{eq:topdegree}
                \mat\pi_{\{j\}}\Ver_t(L)=\sum_{\vct v\in L}\Z\,\vct v^{\otimes j},
\end{equation}
since $\Ver_t(L)$ is generated by the tuples of the $\vct v\in L$ and
$\mat\pi_{\{j\}}$ reads off the $j$-th coordinate. The piece after
elimination is given by~\eqref{eq:factor}: the degree-$j$ components of
those vectors of $\Ver_t(L)$ whose components of degree below $j$
vanish form the lattice $\sqrt{j!}\,\Symm^j(L)$. For $L=\Z$ and $t=2$
the image in degree two is $\Z$ while the eliminated piece is $2\Z$,
which is the two-coordinate example again. The minimum in
Proposition~\ref{prop:margin} concerns the image, and the determinant
argument below concerns the eliminated pieces.

\begin{remark}\label{rem:equality}
The lattice $\mat P_jL^{\otimes j}=\Symm^j(L)/\sqrt{j!}$ contains the
degree-$j$ component of every vector of $\Ver_t(L)$, by inspection.
After elimination the basis of Lemma~\ref{lem:extract} places the
component in $j!\,\mat P_jL^{\otimes j}=\sqrt{j!}\,\Symm^j(L)$, which is
the inclusion $\subseteq$ in~\eqref{eq:factor}. Only this inclusion is
used in Proposition~\ref{prop:separation}, where it is applied to the
eliminated pieces of an \emph{arbitrary} subgroup $U\le X$.
\end{remark}

\begin{remark}[The underlying abelian group]\label{rem:passi}
The finite differences of Lemma~\ref{lem:extract} also appear in
Passi's theory of polynomial maps on groups~\cite{Passi}. For the
additive group $L$, the Passi group of degree $t$ is $I/I^{t+1}$, where
$I$ is the augmentation ideal of the group ring $\Z[L]$, that is, the
set of finite sums $\sum_{\vct v}m_{\vct v}[\vct v]$ with
$\sum_{\vct v}m_{\vct v}=0$~\cite[Definition 5.1]{HPV}. As an abelian
group, $I/I^{t+1}$ is isomorphic to $\Ver_t(L)$: send $[\vct v]$
linearly to the tuple of $\vct v$. Products of $t+1$ differences
$[\vct v]-[\vct0]$ map to zero by the degree bound, and the monomials of
degree $1$ to $t$ in the differences $[\vct b_i]-[\vct0]$ generate
$I/I^{t+1}$, because in the ring $\Z[L]/I^{t+1}$ the inverse of
$[\vct b_i]$ is $\sum_{h=0}^t(-1)^h([\vct b_i]-[\vct0])^h$, so every
$[\vct v]-[\vct0]$ expands in these monomials; their images are exactly the
basis~\eqref{eq:basis}. This remark concerns the group alone. The
metric, and the use of two determinants, are additional structure.
\end{remark}

\subsection{Determinants of Sublattices of Symmetric Powers}\label{sec:volumestatement}

The following theorem is the geometric input to the faster reduction.
It is proved in Section~\ref{sec:volume}, independently of everything
that involves the search.

\begin{theorem}\label{thm:volume}
There is an absolute integer $C_0\ge1$ such that for every Euclidean
lattice $L$ of rank $n\ge1$, every $1\le j\le n$, and every subgroup
$Y\le\Symm^j(L)$ of rank $r>0$, in the tensor metric,
\begin{equation}\label{eq:volume}
       \Delta(Y)\ \ge\
 \left(\frac{\Dmin(L)}{(\ln(3n))^{C_0}}\right)^{\!j}\sqrt{\frac r{N_j}} .
\end{equation}
\end{theorem}

For earlier bounds on the maximal slope of a symmetric power see
Gaudron and R\'emond~\cite[Theorem 6.1]{GR}, who use the quotient
metric without the factor $\sqrt{j!}$ and the opposite sign for slopes.

For $L=\Z^n$ and $Y=\Symm^j(\Z^n)$ the left side is at least one by
Remark~\ref{rem:zexample}, while the right side is
$(\ln(3n))^{-C_0j}$, so the theorem is a statement about general
lattices normalized by $\Dmin(L)$. The dependence on $r$ is the point:
the bound grows like $\sqrt r$, whereas Minkowski's theorem gives a
lower bound on $\Delta(Y)$ that decays like $1/\sqrt r$.

\subsection{Combining the Two Determinants}\label{sec:sound}

\begin{proposition}\label{prop:separation}
Fix $0<\kappa<1$ and $0<\alpha<\kappa$. Let $L$ have rank $n\ge1$ with
$\lambda_1(L)>n^\kappa$, let $z=n^{1-\kappa}$, and let $t$ satisfy
\[
              z\,(\ln(3n))^{C_0+1}\le t\le n^{1-\alpha},
\]
where $C_0$ is the constant of Theorem~\ref{thm:volume}. Let
$X=\Ver_t(L)$ and $\mat\pi=\mat\pi_S$ with $S$ chosen as in
Proposition~\ref{prop:margin}. Then for all sufficiently large $n$,
every subgroup $U\le X$ of positive rank $r$ with $\mat\pi U\ne0$ satisfies
\[
         \max\{\Delta(U),\,\Delta(\mat\pi U)\}>\sqrt r\,e^t.
\]
In particular no subgroup of $X$ is $\Gamma$-acceptable for any
threshold with $\Gamma(r)\le\sqrt r\,e^t$ for $1\le r\le\rk X$.
\end{proposition}
\begin{proof}
Suppose that $\Delta(U)\le\sqrt r\,e^t$, $\Delta(\mat\pi U)\le\sqrt r\,e^t$
and $\mat\pi U\ne0$. Write $\Lambda=(\ln(3n))^{C_0}$. Since $t\ge z=n^{1-\kappa}$,
inequality~\eqref{eq:marginz} applies, and together with Minkowski's
theorem it gives
\[
 \exp\bigl((\kappa/6)\,t\ln n\bigr)\le\lambda_1(\mat\pi X)
 \le\sqrt{\rk(\mat\pi U)}\,\Delta(\mat\pi U)\le r\,e^t .
\]
This lower bound on $r$ is used exactly once, as follows.

For each $j$ let
\[
 U_j=\{\vct T_j:\vct T\in U,\ \vct T_i=\vct0\text{ for }i<j\},\qquad r_j=\rk U_j ,
\]
with the metric inherited from the degree-$j$ summand of $X$. By
\eqref{eq:factor}, $U_j\le\sqrt{j!}\,\Symm^j(L)$, so $U_j$ is a lattice.
Taking successive kernels gives $\sum_jr_j=r$ and
$\det U\ge\prod_j\det U_j$, because at each step the coordinate
projection is a contraction on the quotient, so the quotient has at
least the determinant of its image.

Omit the indices with $r_j=0$ and put $\vct p=(p_j)_j$, where $p_j=r_j/r$, so that the mean
degree is $\bar j=\sum_jp_jj$. The entropy $h(\vct p)=\sum_jp_j\ln(1/p_j)$ is
at most $\ln t$ by concavity of the logarithm. Since
$r_j\le N_j\le n^j$, the lower bound on $r$ gives
\[
 (\kappa/6)\,t\ln n-t\le\ln r
 =h(\vct p)+\sum_jp_j\ln r_j
 \le\ln t+\bar j\ln n ,
\]
so $\bar j\ge(\kappa/12)\,t$ for all sufficiently large $n$.

Next, Minkowski's theorem gives $\Dmin(L)\ge\lambda_1(L)/\sqrt n>\sqrt n/z$.
Apply~\eqref{eq:volume} to $U_j/\sqrt{j!}\le\Symm^j(L)$ in the tensor
metric. Passing back to the inherited metric costs a factor at most
$2^{j/2}\sqrt t$ in normalized determinant, by~\eqref{eq:ordinary}
and~\eqref{eq:lmetric}. Using $N_j\le(2en/j)^j$ and $j!\ge(j/e)^j$, we
obtain, with $c=1/(2e)$,
\begin{equation}\label{eq:gain}
 \frac{\Delta(U_j)}{\sqrt{r_j}}\ge
 \frac{2^{-j/2}\sqrt{j!}}{\sqrt{tN_j}}
 \left(\frac{\sqrt n}{z\Lambda}\right)^{\!j}
 \ge t^{-1/2}\left(\frac{c\,j}{z\Lambda}\right)^{\!j}.
\end{equation}
Taking logarithms in the determinant product and applying Jensen's
inequality to the convex function $u\mapsto u\ln(cu/(z\Lambda))$ on
$u>0$ gives
\[
 \begin{aligned}
 \ln\frac{\Delta(U)}{\sqrt r}
 &\ge\sum_jp_j\ln\frac{\Delta(U_j)}{\sqrt{r_j}}-\tfrac12h(\vct p)\\
 &\ge-\ln t+\sum_jp_j\,j\ln\frac{c\,j}{z\Lambda}
 \ \ge\ -\ln t+\bar j\ln\frac{c\,\bar j}{z\Lambda}\\
 &\ge-\ln t+\frac{\kappa t}{12}
             \ln\!\left(\frac{c\kappa}{12}\ln(3n)\right)>t ,
 \end{aligned}
\]
where we used $c\bar j/(z\Lambda)\ge(c\kappa/12)\ln(3n)$, which
eventually exceeds one and tends to infinity. This contradicts
$\Delta(U)\le\sqrt r\,e^t$. An acceptable subgroup would satisfy both
bounds, which proves the last assertion.
\end{proof}

\subsection{Parameters and One Trial}\label{sec:trial}

By Proposition~\ref{prop:pke}, a successful adversary gives a successful
distinguisher, after increasing $B$ by one if necessary; we fix such a
distinguisher. Throughout we use the parameters~\eqref{eq:keypar},
which satisfy~\eqref{eq:family} for every allowed $k$ and all large
$M$, since $m=32M^2+34M$ and $\sigma=M^{-3}$. We do not know which $M$
are good, but it is safe to try many of them, because the determinant
checks guard against false acceptances.

\paragraph{Parameters.}
Let $\ell=\ceil{\log(n+2)}$ and $h=\floor{\log M}$, and set
\begin{equation}\label{eq:choose}
     k=128\,\ell,\qquad t=\floor{h/(4\ell)},\qquad
     U_\nu(n)=\ceil{n^\nu}\,(2\ell)^{C_0+2}\quad(\nu>0),
\end{equation}
where $C_0$ is the constant of Theorem~\ref{thm:volume}. The choice of
$k$ keeps $M^{3/k}$ affordable in~\eqref{eq:gamma}, and the choice of
$t$ leaves room for $k$ copies of $\Ver_t(L)$. We use degrees in the
range
\begin{equation}\label{eq:valid}
      n^{1-\kappa}(\ln(3n))^{C_0+1}\le t\le n^{1-\alpha}
                   \qquad(0<\alpha<\kappa),
\end{equation}
which is exactly the range required by
Proposition~\ref{prop:separation}. The lower end provides the gain
in~\eqref{eq:gain}, and the upper end keeps the degree below $n$ by a
fixed power. For sufficiently large $n$ we have $k\le J=\ceil{\log(M+2)}$
and
\[
 R+1=\binom{n+t}t\le(2n)^t\le2^{2\ell t}\le\sqrt M,
 \qquad kR\le M ,
\]
together with $J=O(n\ell)$. Uniformly for $1\le r\le R$,
\begin{equation}\label{eq:gammasmall}
      \ln\frac{\Gamma(r)}{\sqrt r}
      \le O_B(\ln n)+\frac{3\ln M}{128\,\ell}
      \le O_B(\ln n)+\frac{12\ln2}{128}(t+1)\le t ,
\end{equation}
so $\Gamma(r)\le\sqrt r\,e^t$ for every $1\le r\le R$, as
Proposition~\ref{prop:separation} requires.

\paragraph{The trial.}
Compute $S$ by Proposition~\ref{prop:margin}, and construct
$X=\Ver_t(L)$ and $\mat\pi=\mat\pi_S$ as in Section~\ref{sec:lift}. Run the
procedure of Theorem~\ref{thm:search} with confidence $P$. Accept the
trial exactly when it returns a $\Gamma$-acceptable sublattice, that is,
a sublattice $U$ of positive rank $r$ with $\mat\pi U\ne0$ for which both
checks~\eqref{eq:both} pass. Otherwise reject the trial.

\begin{proposition}\label{prop:complete}
Let $S\subseteq[t]$ be nonempty. If $\lambda_1(L)\le1$ and
$U$ is a primitive sublattice of $\Ver_t(L)$ containing every vector of
$\Ver_t(L)$ of length at most one, then $\mat\pi_SU\ne0$.
\end{proposition}
\begin{proof}
Let $\vct v$ be a shortest nonzero vector of $L$. By~\eqref{eq:lmetric}
and~\eqref{eq:normalization}, the tuple of $\vct v$ has squared length
$t^{-1}\sum_{j=1}^t\|\vct v\|^{2j}\le1$. Hence it lies in $U$, and each
of its components $\vct v^{\otimes j}$ is nonzero.
\end{proof}

\begin{theorem}\label{thm:maintech}
Fix a uniform polynomial-time distinguisher for the decision
distributions of Section~\ref{sec:pke} with the
parameters~\eqref{eq:keypar}, and an integer $B\ge1$; call $M$ good if
the advantage at $M$ is at least $M^{-B}$. Fix a rational $0<\kappa<1$
and a real $0<\alpha<\kappa$. Let $L$ have rank $n$ and bit length $b$,
with the threshold normalized to one, let $n$ be sufficiently large, let
$\ell,h,k,t$ be as in~\eqref{eq:choose} with $t$ in the
range~\eqref{eq:valid}, and let $P\ge1$ be unary. Then the trial
described above, at security parameter $M$, has the following
properties, with constants depending on the distinguisher.
\begin{enumerate}\renewcommand{\labelenumi}{(\roman{enumi})}
\item \emph{(Soundness.)} If $\lambda_1(L)>n^\kappa$, the trial
rejects. This holds on every execution, for every $M$ in the range,
whether or not $M$ is good and whether or not the internal estimates of
the search were accurate.
\item \emph{(Completeness.)} If $\lambda_1(L)\le1$ and $M$ is good and
sufficiently large, the trial accepts with probability at least
$1-2^{-P}$.
\item \emph{(Cost.)} The trial halts within $2^{O_B(h\ell)}\poly(b,P)$
bit operations on every execution, including the choice of $S$, the
construction of $X$ and $\mat\pi$, both Gram matrices, and the two checks.
\end{enumerate}
\end{theorem}
\begin{proof}
On a $\yes$ instance at a sufficiently large good $M$, the search keeps
every vector of length at most one with probability at least
$1-2^{-P}$; then $\mat\pi U\ne0$ by Proposition~\ref{prop:complete}, and the
checks pass by Theorem~\ref{thm:search}. On a $\no$ instance,
\eqref{eq:valid} puts $t$ in the range of
Proposition~\ref{prop:separation}, which together with
Theorem~\ref{thm:volume} and~\eqref{eq:gammasmall} forbids an acceptable
return, so the trial rejects even on an inaccurate run or at a bad $M$.
The time per trial is
\[
             M^{O_B(k)}\,n^{O(t)}\poly(b,P)=2^{O_B(h\ell)}\poly(b,P),
\]
which includes choosing $S$, constructing the input, computing both
metrics and checking the result.
\end{proof}

\subsection{Intervals of Ranks}\label{sec:intervals}

We now assemble the trials into an algorithm. We do not know which
security parameters are good, and a good $M$ is useful only for ranks
$n$ for which the degree $t=\floor{h/(4\ell)}$ lies in the
range~\eqref{eq:valid}.
The following theorem makes the resulting guarantee precise.

\begin{theorem}\label{thm:intervals}
Fix a rational $0<\kappa<1$, a rational $\rho\ge1$ with
$\rho(1-\kappa)<1$, and an integer $a\ge2$. Suppose that the scheme of
Section~\ref{sec:pke} has a successful adversary, or that there is a
uniform polynomial-time distinguisher for its LWE distributions with
advantage at least $M^{-B}$ for infinitely many $M$, for some fixed
integer $B\ge1$. Then there is a classical randomized algorithm for $\GapAt{n^\kappa}$ which, on inputs of
bit length $b$ and a positive unary confidence parameter $P$, halts
within
\begin{equation}\label{eq:maincost}
       2^{O_{\cA,B,\kappa,\rho,a}
          (n^{\rho(1-\kappa)}(\ln n)^{C_0+3})}\poly(b,P)
\end{equation}
bit operations on every execution, never accepts a $\no$ instance, and
for infinitely many powers of two $x$ accepts every $\yes$ instance of
every rank in $[x,ax^\rho]$ with probability at least $1-2^{-P}$. Here
$C_0$ is the constant of Theorem~\ref{thm:volume}.
\end{theorem}
\begin{proof}
As in Section~\ref{sec:trial}, fix a distinguisher and an integer $B$
for which infinitely many $M$ are good, increasing $B$ by one if the
hypothesis is an adversary. Given a lattice of rank $n$, reject if $n$ is
below a fixed cutoff. Otherwise try every integer $M$ with
\[
          8\,U_{1-\kappa}(n)\le h\le C_1U_{\rho(1-\kappa)}(n)
\]
for a sufficiently large fixed integer $C_1$, where $h=\floor{\log M}$
and $U_\nu$ is as in~\eqref{eq:choose}, and accept if any trial
accepts. Take $0<\alpha<1-\rho(1-\kappa)$. The lower end of the range
gives the lower bound in~\eqref{eq:valid} by~\eqref{eq:choose}, since
$2\ell\ge\ln(3n)$ for large $n$, and the upper end gives the upper
bound by the strict inequality between the exponents. By
Theorem~\ref{thm:maintech}(i) no trial accepts a $\no$ instance. There
are fewer than $2^{1+C_1U_{\rho(1-\kappa)}(n)}$ trials, each costing at
most $2^{O_B(C_1U_{\rho(1-\kappa)}(n)\ell)}\poly(b,P)$ by
Theorem~\ref{thm:maintech}(iii), which gives~\eqref{eq:maincost}.

For a large good $M$ let $x$ be the largest power of two with
$8U_{1-\kappa}(\floor{ax^\rho})\le h$. It exists and tends to infinity
along the good parameters, and
\[
           h<8U_{1-\kappa}(\floor{a(2x)^\rho})
                         \le C_1U_{\rho(1-\kappa)}(x)
\]
for a fixed $C_1$, because $\ln(a(2x)^\rho)=O_{a,\rho}(\ln x)$. Since
$U_\nu$ is nondecreasing, every rank in $[x,ax^\rho]$ tries this $M$,
and by Theorem~\ref{thm:maintech}(ii) the single trial at $M$ accepts
each $\yes$ instance with the required probability. No union bound
over inputs, ranks or bad parameters is needed. All exponents in the
loop limits are fixed rationals, so integer comparisons suffice. The
proof shows the existence of uniform algorithms; it gives no numerical
value for $C_0$ or for the rank cutoff, but these constants can be
fixed once in the algorithm, and neither $M$ nor the good intervals
are advice.
\end{proof}

\subsection{Proofs of the Main Theorems}\label{sec:sqrt-proof}

\begin{proof}[Proof of Theorems~\ref{thm:sqrt} and~\ref{thm:main}]
The correctness and running time of the scheme were established in
Section~\ref{sec:pke}. Let $C=C_0+4$ and suppose, for a contradiction,
that $\GapAt{n^\kappa}$ is hard for time $2^{n^{1-\kappa}(\ln n)^C}$ but
the scheme has a successful adversary, or the LWE distributions have a
distinguisher as in Theorem~\ref{thm:main}. Apply
Theorem~\ref{thm:intervals} with $\rho=1$, $a=2$ and $P=2$. The
resulting algorithm runs in time
$2^{O(n^{1-\kappa}(\ln n)^{C_0+3})}\poly(b)\le2^{n^{1-\kappa}(\ln n)^{C}}\poly(b)$
for all large $n$, and at the finitely many smaller ranks the
exponential factor is a constant. For infinitely many $n$ it decides
every promised instance of rank $n$ with error at most $1/4$. This
contradicts the hardness assumption, which requires the algorithm to
err with probability greater than $1/3$ on some promised instance of
rank $n$ for every large $n$.
Theorem~\ref{thm:sqrt} is the case $\kappa=1/2$.
\end{proof}

\begin{proof}[Proof of Corollary~\ref{cor:budget}]
Choose a rational $\kappa$ with $\delta<\kappa\le1/2-\varepsilon$,
which is possible since $\varepsilon+\delta<1/2$. A $\no$ instance of
$\GapAt{n^{1/2-\varepsilon}}$ is also a $\no$ instance of $\GapAt{n^\kappa}$,
and the $\yes$ promise is the same, so an algorithm for the latter is
an algorithm for the former. Hence hardness of
$\GapAt{n^{1/2-\varepsilon}}$ for time $2^{n^{1-\delta}}$ implies hardness
of $\GapAt{n^\kappa}$ for time $2^{n^{1-\kappa}(\ln n)^C}$, because
$n^{1-\kappa}(\ln n)^C\le n^{1-\delta}$ for large $n$, and
Theorem~\ref{thm:main} applies.
\end{proof}

\begin{remark}[Which assumption is used]\label{rem:intervals}
Take $P=2$ and $T(n)=2^{n^{\rho(1-\kappa)}(\ln n)^{C_0+4}}$. The
algorithm of Theorem~\ref{thm:intervals} is correct on all ranks
in $[x,ax^\rho]$ for infinitely many powers of two $x$, which is more
than correctness
at infinitely many ranks. Consequently the scheme is secure under the
following assumption, which is weaker than hardness for time $T$ in the
sense of Section~\ref{sec:ourresults}: every randomized algorithm
running in time $T(n)\poly(b)$ errs with probability greater than $1/3$
on some promised instance of some rank in $[x,ax^\rho]$, for all large
$x$. With $\rho=1$ and $a=2$ this asks only that the hard ranks
appear in every interval $[x,2x]$, and larger $\rho$
tolerates hard ranks with polynomial gaps, at the cost of the larger
time bound~\eqref{eq:maincost}. The mere existence of infinitely many
hard ranks would not by itself contradict this guarantee, since those
ranks could avoid every interval that a given sequence of good security
parameters covers.

Part of this strengthening is available by padding. Suppose an
algorithm never accepts a $\no$ instance and is correct with bounded
error at infinitely many ranks $x$. To run it at rank $x\ge n$, adjoin
$x-n$ mutually orthogonal vectors of length $2x$ perpendicular to $L$.
A $\yes$ instance stays a $\yes$ instance, and a $\no$ instance at
factor $x^\kappa$ becomes a $\no$ instance of rank $x$. Try every
integer $x\in[n,2n]$ and accept if any run accepts. At factor
$(2n)^\kappa$ this is sound on every run, and a good $x$ covers
$[x/2,x]$. The constant factor $2^\kappa$ can be absorbed by increasing
$\kappa$ slightly.

For $\rho>1$ the cost is a power of $n$. Trying all ranks in
$[n,n^\rho]$ with the dyadic algorithm of Theorem~\ref{thm:intervals}
gives intervals $[y,y^\rho]$ at factor $n^{\rho\kappa}$ in time
$2^{n^{\rho(1-\kappa)+o(1)}}\poly(b)$. Indeed, for a good interval
$[x,2x]$ take $y=\ceil{x^{1/\rho}}$. For $y\le n\le y^\rho$ the rank
$\max(n,x)$ is tried and lies in $[x,2x]$ for large $x$.
Theorem~\ref{thm:intervals} gives intervals of the same form at factor
$n^\kappa$ in the same time.
\end{remark}

\section{Determinants of Sublattices of a Symmetric Power}\label{sec:volume}

In this section we prove Theorem~\ref{thm:volume}. Nothing here depends
on encryption or on the search; the section can be read on its own.

\subsection{The Plan}\label{sec:ov:volume}

A lower bound on $\lambda_1$ gives a lower bound on normalized
determinants that decays like $1/\sqrt r$ in the rank $r$. To obtain a
bound that grows with $r$, we keep track of the normalized determinants
of all the successive quotients in the canonical filtration of the
lattice~\cite{Stu,Gra}. This filtration is built by repeatedly taking
the primitive sublattice of maximal rank among those of minimal
normalized determinant and continuing in the quotient. The logarithms
of the normalized determinants of its graded pieces, each repeated
according to the rank of the piece, are the \emph{slopes}
$w_1\le\cdots\le w_p$ of $X$ (Definition~\ref{def:levels}). For
$Y\le X$ of rank $r>0$ we will see that
\[
       \Delta(Y)^2\ge r\Big/\sum_ie^{-2w_i}.
\]
So we need an upper bound on the sum of the inverse squares of the
normalized determinants of the graded pieces. After the normalization
of Section~\ref{sec:target} we take $X=\Symm^j(E)$ for a lattice $E$ of
rank at most $n$ with $\Dmin(E)=\Delta(E)=1$. If $\mat D_j$ is the
operator that acts by the slopes on the graded pieces, the estimate we
prove, \eqref{eq:target}, reads
\[
   \ln\!\left(\frac{\tr e^{-2\mat D_j}}{\rk\Symm^j(E)}\right)
            \le Cj\ln\ln(3n)\qquad (1\le j\le n).
\]

We argue by contradiction. Suppose the estimate fails along a sequence.
Maximizing a weighted logarithm of the normalized trace over lattices,
degrees and orders of the exponential produces a positive semidefinite
matrix $\mat\rho$ of trace one on symmetric tensors, which we call a
density matrix following the quantum information literature. Its
partial trace onto a single tensor factor is exactly the normalized
identity. Nevertheless, a group of $s$ tensor factors puts almost all
of its weight on slopes near $-ds/2$ for some $d\to\infty$. We then
take $k$ independent copies of this $s$-factor partial trace, give them
distinct labels, add $k$ further labels carrying no tensor factors, and
mix the labels by a normalized sign matrix, leaving the vectors in the
tensor factors alone. We compute the mean total slope of the resulting
density matrix in two ways. One computation gives at least $-o(m)$,
where $m=ks$ is the total degree; it rests on a comparison between a
tensor factor together with its $s-1$ companions and an independent
uniformly distributed tensor factor with the same companions, which
holds up to a large multiplicative constant and a small additive error,
and mixing enough copies makes this comparison useful. The other
computation gives at most $-0.001\,dm$; it rests on the integral map
induced by the unnormalized sign matrix, through a norm comparison
strengthened, in the difficult range, by the divisibility of large
minors. The two bounds are incompatible.

\subsection{The Canonical Filtration and Its Slopes}\label{sec:flag}

A nonzero lattice $X$ is \emph{semistable} if $\Delta(X)=\Dmin(X)$, and
\emph{normalized} if $\Delta(X)=1$. Starting from $X$, take a primitive
sublattice of maximal rank attaining $\Dmin(X)$, pass to the quotient,
and repeat, lifting the sublattices found in the quotients to primitive
sublattices of $X$. By the multiplicativity of determinants and the
maximality of the rank, the minimal normalized determinant strictly
increases at each step, so the successive quotients are semistable with
strictly increasing normalized determinants.

\begin{definition}[Slopes]\label{def:levels}
Let $X\ne0$ have rank $p$ and let
$0=V_0\subsetneq V_1\subsetneq\cdots\subsetneq V_c=X$ be the filtration
just described, the \emph{canonical filtration} of $X$. The
\emph{slope operator} $\mat D(X)$ acts on
$\Span(V_i)\cap(\Span V_{i-1})^\perp$ as multiplication by
$\ln\Delta(V_i/V_{i-1})$. Its eigenvalues $w_1\le\cdots\le w_p$, each
repeated according to the rank of the corresponding quotient, are the
\emph{slopes} of $X$.
\end{definition}

Consider \emph{any} filtration of $X$ by primitive sublattices whose
successive quotients are semistable with strictly increasing
normalized determinants, and let $w_i$ be the logarithms of these
normalized determinants, repeated by rank. Intersecting a subgroup
with the members of the filtration and projecting successively, using
\eqref{eq:quot}, gives
\begin{equation}\label{eq:flag}
 \ln\det Y\ge\sum_{i=1}^rw_i\quad(\rk Y=r),\qquad
 \ln\det(X/V)\le\sum_{i=p-r+1}^pw_i\quad(\rk(X/V)=r).
\end{equation}
Indeed, the projection of $Y\cap V_i$ to $V_i/V_{i-1}$ has rank
$\rk(Y\cap V_i)-\rk(Y\cap V_{i-1})$; these ranks add up to $r$, and
semistability bounds the log determinant of each piece below by its
rank times the corresponding slope. The second inequality follows by
dividing $\det X$ by $\det V$.

This also shows that such a filtration is unique. The first member
$V_1$ has normalized determinant $e^{w_1}$, which is minimal by the
first inequality, and a subgroup not contained in $V_1$ has a nonzero
piece at a strictly higher slope, hence a strictly larger normalized
determinant. So $V_1$ contains every minimizer and is the unique
minimizer of maximal rank, and repeating the argument in $X/V_1$ shows
that the filtration is the canonical one. In particular, slopes
restrict to the members of the filtration and to the complementary
quotients, and every member attains equality in~\eqref{eq:flag}.

For $Y\le X$ of rank $r>0$, the arithmetic--geometric mean inequality
applied to the $r$ largest numbers $e^{-2w_i}$ gives
\begin{equation}\label{eq:inverse}
                \Delta(Y)^2\ge r\big/\tr e^{-2\mat D(X)} .
\end{equation}
The right side grows linearly in $r$, which is what
Theorem~\ref{thm:volume} requires.

Two consequences will be used repeatedly. First, if a linear map
$\mat B$ satisfies $\mat B(X)\subseteq Y$ and $\|\mat B\|_{\rm op}\le c$
for some $c>0$, then $\mat B$ sends the span of the slopes $\le w$ of
$X$ into the span of the slopes $\le w+\ln c$ of $Y$. Otherwise,
restrict $\mat B$ to that
member of the filtration of $X$ and project to the complementary
quotient of $Y$ above slope $w+\ln c$. The resulting map is nonzero and
integral, the source modulo its kernel has normalized determinant at
most $e^w$, and the image has normalized determinant greater than
$ce^w$ by~\eqref{eq:flag}; this contradicts the bound on the geometric
mean of the nonzero singular values. The kernel is spanned by lattice
vectors because the map has integral coordinates. We refer to this as
the \emph{map bound}. Second, the slope operator of an orthogonal sum
is the orthogonal sum of the slope operators: merge the two
filtrations, combining pieces of equal slope, and note that each
combined quotient is semistable by~\eqref{eq:quot}, so the uniqueness
argument applies.

The tensor product of two filtrations can always be formed by adding
slopes. The content of the following theorem is that this gives the
canonical filtration of the tensor product lattice. This is the
filtration form of Bost's conjecture~\cite[Problems 1.3--1.5]{BC}.

\begin{theorem}[{Chen and Yuan~\cite[Theorem 1.2, Section 2.6 and
Corollary 7.3]{CY}}, Euclidean case]\label{thm:cy}
For nonzero Euclidean lattices $X$ and $Y$, with the integral tensor
product and the product metric,
\[
 \mat D(X\otimes Y)=\mat D(X)\otimes\mat I+\mat I\otimes\mat D(Y).
\]
In particular the tensor product of two normalized semistable lattices
is normalized semistable.
\end{theorem}
A self-contained proof of the Euclidean case is given in
Appendix~\ref{app:tensor}. To compare conventions with the source,
specialize to the field $\Q$ with integral structures at the finite
places and the given real norms. Rational subspaces correspond to
primitive sublattices, the arithmetic degree is minus the log
determinant, so the decreasing slope filtration there is our increasing
filtration, and its tensor product rule sums the filtered pieces at
pairs of slopes with sum at most a cutoff; taking orthogonal differences
gives the displayed identity.

\subsection{Separating Tensor Factors}\label{sec:separate}

Fix a normalized semistable lattice $E$ of rank $a\le n$. Let $A$ be
the complexification of $\Span E$ with its Hermitian inner product, and
let $H_j=\Symm^jA$ be the space of symmetric tensors of degree $j$.
Real linear maps act complex linearly. We write
\[
     N_j=\binom{a+j-1}j,\qquad \mat D_j=\mat D(\Symm^j(E)),\qquad
     r_j(v,E)=N_j^{-1}\tr e^{-2v\mat D_j}.
\]
In degree zero, $H_0=\C$, the lattice is $\Z$ and the slope is zero.
For $E=\Z^a$ the basis of $\Symm^j(\Z^a)$ of Remark~\ref{rem:zexample}
is orthogonal with squared lengths $\vct\alpha!\ge1$, so
$r_j(v,\Z^a)\le1$ for $v\ge0$. For general $E$ we have
\begin{equation}\label{eq:elementary}
           \|\mat D_j\|_{\rm op}\le\tfrac12\ln(j!),\qquad
                           \tr\mat D_j\ge0 .
\end{equation}
For the first inequality, $E^{\otimes j}$ has all slopes zero by
Theorem~\ref{thm:cy}, and both the projection onto $H_j$ and its
adjoint map the respective lattices into each other after
multiplication by $\sqrt{j!}$, because $j!\,\mat P_j$ is a sum of
permutations; apply the map bound in both directions. For the trace,
the logarithm of the determinant of $\Symm^j(E)$ is the same as for the
orthonormal case $\Z^a$: by the singular value decomposition of a
basis of $E$, the ratio $\det\Symm^j(E)/\det\Symm^j(\Z^a)$ is a
product over multisets of products of singular values, each index being used
equally often in total, and $\Delta(E)=1$.

Let $\mat J_{j,i}\colon H_j\to H_i\otimes H_{j-i}$ be the isometric
embedding that separates $i$ of the $j$ tensor factors, and write
$\mat J_j=\mat J_{j,1}$. In the eigenbases of the slope operators we
have
\begin{equation}\label{eq:band}
    (\mat J_{j,i})_{(w',w''),w}\ne0\quad\Longrightarrow\quad
       |w-w'-w''|\le\tfrac12\ln\binom ji .
\end{equation}
To see this, let $\vct u$ be a basis tensor in a basis of $E$, and for
a set $S$ of positions let $\vct u_S$ be the basis tensor formed by the
factors in positions $S$. Grouping the permutations by the positions
they send to the first group gives
\[
 \sqrt{\tbinom ji}\,\mat J_{j,i}\bigl(\sqrt{j!}\,\mat P_j\vct u\bigr)
   =\sum_{|S|=i}
     \bigl(\sqrt{i!}\,\mat P_i\vct u_S\bigr)\otimes\bigl(\sqrt{(j-i)!}\,\mat P_{j-i}\vct u_{S^c}\bigr).
\]
Thus $\sqrt{\binom ji}\,\mat J_{j,i}$ is integral. Its adjoint sends a
tensor product of two symmetrized basis tensors to a single symmetrized
basis tensor, since the full symmetrization absorbs the two partial
ones, so the adjoint is integral as well. Now apply the map bound in
both directions together with Theorem~\ref{thm:cy}.

\subsection{The Trace Bound}\label{sec:target}

We claim that, uniformly in $a\le n$ and $j\le n$,
\begin{equation}\label{eq:target}
                  \ln r_j(1,E)\le Cj\ln\ln(3n).
\end{equation}
By~\eqref{eq:inverse}, this implies Theorem~\ref{thm:volume} for
normalized semistable lattices. For an arbitrary nonzero $L$, apply the
map $\exp(-\mat D(L))$ to $L$. This rescales each graded piece of the
canonical filtration to normalized determinant one, so the image is
normalized semistable by~\eqref{eq:quot}. The map has operator norm
$1/\Dmin(L)$, and its $j$-th tensor power carries $\Symm^j(L)$ onto the
normalized symmetric power of the image, with norm at most
$\Dmin(L)^{-j}$. Applying the normalized case to the image of $Y$ and
comparing determinants gives the theorem, after increasing $C_0$ to an
integer if necessary.

If~\eqref{eq:target} fails, a maximizing lattice and degree supply a
density matrix whose one-factor partial trace is uniform but which puts
nearly all of its weight on very negative slopes for a short group of
factors. We then mix independent copies of this short partial trace and
compute the mean total slope in two ways. The lower bound replaces
tensor factors one at a time, bringing each occupied degree of one
output label close to the uniform density matrix with a controlled change of
the mean. The upper bound uses the integral map induced by the
unnormalized sign matrix, with a divisibility argument for the
remaining range. We now carry this out.

\subsection{An Extremal Lattice}\label{sec:maximum}

The reason for passing to an extremal lattice is the following. A
density matrix concentrated on unusually negative slopes could favor a
few directions of $A$. At a maximum we can vary the metric in these directions, and stationarity
forces the one-factor partial trace to be uniform. We will use this
uniformity even though several factors together can be very far from
uniform.

Fix a hypothetical sequence of counterexamples to~\eqref{eq:target}
with constants tending to infinity, and write $L_0=\ln(3n)$ throughout
the proof. We will need to vary the order of the exponential moment on
both sides of its chosen value in order to bound two tails, so we
choose the order slightly below an endpoint. A weight that vanishes at
the upper endpoint keeps the maximum in the interior, and placing the
endpoint above one leaves the order one available for the rank bound
later. For each $n$, maximize
\begin{equation}\label{eq:max}
          (v_*-u)\,\frac{\ln r_j(u,G)}{j},\qquad v_*=1.01 ,
\end{equation}
over normalized semistable lattices $G$ of rank at most $n$, degrees
$1\le j\le n$, and orders $0\le u\le v_*$. Let $E$ be a maximizer of
smallest possible rank, and let $a$, $t$ and $v$ be its rank, degree
and order. (The letter $t$ denotes the maximizing degree only in this
section.)

The maximum is attained. In a fixed rank, the normalized semistable
lattices have compact representatives up to isometry: in a reduced
basis as in Theorem~\ref{thm:basis} the first length is at least one,
the product of the Gram--Schmidt lengths is one, and the ratio and
size-reduction bounds control all entries; the defining conditions are
closed. For continuity, note that the partial sums of the slopes,
interpolated linearly between integers, form the largest convex
function below the minimal log determinants in each rank,
by~\eqref{eq:flag} and the equality at the members of the filtration. A
distortion of $\Symm^j(G)$ by factors between $e^{-\eta}$ and $e^\eta$
changes each minimal log determinant by at most $N_j\eta$, so
translating either convex function down by $N_j\eta$ puts it below the
other, which proves continuity of the slopes in the basis.

A \emph{density matrix} is a positive semidefinite matrix of trace one,
and the mean of a Hermitian operator $\mat D$ in the density matrix
$\mat\rho$ is $\tr(\mat\rho\mat D)$. When convenient we extend a
density matrix on symmetric tensors by zero to the full tensor space.
The \emph{partial trace} onto some of the tensor factors is obtained by
summing the diagonal blocks with respect to an orthonormal basis of the
complementary factors; it preserves the trace and positivity, and the
mean of an operator on the retained factors equals the mean of its
tensor product with the identity on the others. Define
\[
      \mat\rho=\frac{e^{-2v\mat D_t}}{\tr e^{-2v\mat D_t}},\qquad
      \mat\tau_f=\tr_{H_{t-f}}\bigl(\mat J_{t,f}\mat\rho\mat J_{t,f}^*\bigr),
\]
so that $\mat\tau_f$ is the partial trace of $\mat\rho$ onto $f$ of the
$t$ tensor factors; by symmetry it does not matter which $f$. The
maximum is eventually positive, so $0<v<v_*$. Put
\begin{equation}\label{eq:parameters}
 z=v_*-v,\quad F=\frac{\ln r_t(v,E)}t,\quad
 d=-\frac{2}{t}\tr(\mat\rho\mat D_t)=\frac Fz,\quad \beta=vd-F .
\end{equation}
The equation $d=F/z$ follows by differentiating~\eqref{eq:max} in $u$
at the maximum. In an eigenbasis of $\mat D_t$ with probabilities $p_i$
for $\mat\rho$,
\[
             t\beta=\ln N_t+\sum_ip_i\ln p_i\ge0
\]
by the concavity of the logarithm applied to $1/p_i$. In particular
$\beta/d=2v-v_*\in[0,v_*)$. Since \eqref{eq:target} fails at order one,
$zF/\ln L_0\to\infty$, and \eqref{eq:elementary} gives $d\le\ln t$.
Hence $\ln L_0=o(F)$, $\ln L_0=o(d)$, and $t$ eventually exceeds every
fixed power of $L_0$. All asymptotic statements below refer to this
sequence.

\subsubsection{The One-Factor Partial Trace Is Uniform}

\begin{lemma}\label{lem:balanced}
$\mat\tau_1=\mat I_A/a$.
\end{lemma}
\begin{proof}
We first record a comparison of lists. If two nondecreasing lists have
the property that the partial sums of the first dominate those of the
second, then $\sum_ie^{-2vw_i}$ is no larger for the first list. Indeed,
$\sum_i(c-w_i)_+$ equals the maximum over prefix lengths $l$, including
zero, of $lc-\sum_{i\le l}w_i$, and integrating against
$4v^2e^{-2vc}\dd c$ gives the claim.

Suppose that $E$ has a proper nonzero primitive sublattice $E_1$ of
normalized determinant one. Then $E_1$ and $E_2=E/E_1$ are both
normalized semistable by~\eqref{eq:quot}. Extend a basis of $E_1$ to a
basis of $E$, and let $W_h$ be the integer span of the symmetrized
basis tensors of $\Symm^t(E)$ with at most $h$ factors from the
extension vectors, with $W_{-1}=0$. These are primitive sublattices,
since the symmetrized basis tensors indexed by multisets form a basis.
For $0\le h\le t$ and $i=t-h$,
\[
                  W_h/W_{h-1}\simeq\Symm^i(E_1)\otimes\Symm^h(E_2).
\]
To see this, in a symmetrized basis tensor with $h$ extension vectors
project each of them off $\Span E_1$. The change in the tensor lies in
$\Span W_{h-1}$, and the new tensor is orthogonal to $\Span W_{h-1}$. Summing
over the $\binom ti$ orthogonal placements of the two groups of
factors and dividing by $\sqrt{\binom ti}$ gives an isometry, and the
normalizations agree because $i!\,h!\binom ti=t!$.

The sorted union of the slopes of these quotients has partial sums no
larger than the partial sums of the slopes of $\Symm^t(E)$. Indeed, let
$Y$ be a member of the canonical filtration, and let $Y_h$ be the image
of $Y\cap W_h$ in $W_h/W_{h-1}$. The kernel of this projection is
$Y\cap W_{h-1}$, so $\sum_h\rk Y_h=\rk Y$, and
\eqref{eq:quot} gives $\det Y\ge\prod_h\det Y_h$. Applying
\eqref{eq:flag} to each factor bounds $\ln\det Y$ below by the sum of
the $\rk Y$ smallest slopes in the union; between members of the
filtration use the convexity of the sorted partial sums. By the list
comparison and Theorem~\ref{thm:cy}, $r_t(v,E)$ is at most a weighted
average of the products $r_i(v,E_1)\,r_{t-i}(v,E_2)$, with weights the
dimensions of the quotients divided by $N_t$. Each product is strictly
less than $e^{tF}$, because $E$ has minimal rank among the maximizers.
This contradiction shows that every proper nonzero primitive sublattice
of $E$ has normalized determinant strictly above one, and by the
finiteness of determinants below any bound, above $1+\eta$ for some
$\eta>0$.

Now let $\mat X$ be a real traceless symmetric matrix on $\Span E$, and
deform $E$ by $e^{h\mat X}$ for small real $h$. The deformed lattice is
still normalized semistable. Transport the canonical filtration of
$\Symm^t(E)$ by the induced map. The logarithms of the normalized
determinants of its successive quotients remain strictly increasing for
small $h$, and their partial sums with multiplicities dominate the
partial sums of the true slopes of the deformed lattice,
by~\eqref{eq:flag} at the transported members and by convexity in
between. The transported inverse trace is therefore a local maximum at
$h=0$, where the two traces agree.

The derivative at $h=0$ of the log determinant of a transported member
is $\tr(\mat P\mat X^{(t)})$, where $\mat P$ is the orthogonal
projection onto the span of the member and $\mat X^{(t)}$ is the sum of
$\mat X$ acting on each of the $t$ factors; this is the derivative of
half the log Gram determinant in an orthonormal basis of the span.
Subtracting successive derivatives and dividing by the rank of the
quotient gives the derivatives of the slopes, and the rank cancels the
multiplicity in the trace. Dividing the vanishing derivative by
$-2v\tr e^{-2v\mat D_t}$ gives
$0=\tr(\mat\rho\mat X^{(t)})=t\tr(\mat\tau_1\mat X)$. Since
$\mat\tau_1$ is real symmetric of trace one and $\mat X$ is an
arbitrary traceless symmetric matrix, $\mat\tau_1=\mat I_A/a$.
\end{proof}

\subsubsection{Room for the Copies}

We will take $k=\exp(\beta+o(d))$ copies of a group of $s\le t$ tensor
factors. We want the total degree $ks$ to be much smaller than $a$, so
that inserting a fresh vector into a tensor factor rapidly destroys the
dependence on the old ones. The following estimate ensures this. Here a
logarithmic loss in $n$ per tensor factor brings a simplification: we
can use~\eqref{eq:flat} at a single width for all degrees.

\begin{lemma}\label{lem:room}
With $a,t,d,\beta$ as above, $\ln(a/t)\ge d+\beta-o(d)$.
\end{lemma}
\begin{proof}
We first show that $\lambda_1(\Symm^j(E))\ge(C\sqrt{L_0})^{-j}$ for an
absolute constant $C$. Use the coordinates given by pairing with a
basis of $E$, extended bilinearly, and let $P$ be a nonzero homogeneous
form of degree $j$ with coefficients in $\Z[\ii]$. Let $\vct G$ be a
standard complex normal vector, with density $\pi^{-1}e^{-|x|^2}$ per
complex coordinate, and let $V=\E|P(\vct G)|^2$. Distinct monomials in
orthonormal coordinates are orthogonal by rotation invariance, with
squared norms $\vct\alpha!$ by radial integration, and a symmetrized
basis tensor has squared norm $\vct\alpha!/j!$ there. Hence
$V=j!\,\|\vct T\|^2$ for the symmetric coefficient tensor $\vct T$ with
$P(\vct x)=\vct T[\vct x^j]$, and $\E|P(\vct G)|^4\le4^jV^2$ by applying
the same formula to $P^2$, whose tensor is
$\mat P_{2j}(\vct T\otimes\vct T)$, and using $\binom{2j}j\le4^j$. Forms
with coefficients in $\Z$ correspond exactly to
$\vct T\in\mat P_jE^{\otimes j}$, and for these $\sqrt V$ is the norm of
$\sqrt{j!}\,\vct T$ in $\Symm^j(E)$. We prove the lower bound for
coefficients in $\Z[\ii]$ so that it survives the complex translations
below.

Put $u=16\sqrt{L_0}$ and $b=128u$. Draw $\vct U\in E^*+\ii E^*$
independently of $\vct G$ with weights $e^{-\|\vct U\|^2/b^2}$. For
$h\in\{u,b\}$ the density of $\vct U+h\vct G$ is within factors $1/2$
and $2$ of the density of $\sqrt{b^2+h^2}\,\vct G$, everywhere. Indeed,
complete the square in each real and imaginary part at a point
$\vct y$. The ratio in each part is the normalized sum on the left
of~\eqref{eq:flat}, before subtracting one, with center
$b^2\vct y/(b^2+h^2)$ and variance $b^2h^2/(2(b^2+h^2))$, divided by the
same sum with center zero and variance $b^2/2$. Both variances are at
least $u^2/4=64\ln(3n)\ge64\ln(a+1)$, and $\Dmin(E)=1$, so each sum is
within $4(3n)^{-64\pi^2}$ of one, and the bounds hold even after
multiplying the ratios.

For fixed $\vct U$ let $B_h=\E_{\vct G}|P(\vct U+h\vct G)|^2$. By
orthogonality of degrees, $B_h$ is a sum of $h^{2i}$ times the squared
Gaussian norms of the homogeneous parts of degree $i$ of
$P(\vct U+\vct x)$, all of which have Gaussian integer coefficients in
the original coordinates. Let $\mathcal E$ be the event that some part
of degree at most $j/2$ is nonzero. Off $\mathcal E$ we have
$B_u\le128^{-j}B_b$. By the density bounds and homogeneity,
\[
 \E[\ind_{\mathcal E}B_u]\ge
     \bigl(\tfrac12-2(2/128)^j\bigr)b^{2j}V,\qquad
 \E B_u^2\le2\cdot16^jb^{4j}V^2 ,
\]
where the second inequality uses Jensen's inequality and the fourth
moment. Hence $\Pr(\mathcal E)\ge c^j$ for an absolute $c>0$ and all
$j\ge1$. We now prove $\sqrt V\ge(C_1u)^{-j}$ by induction on $j$,
starting from a nonzero constant at $j=0$. On $\mathcal E$ some part of
degree $i\le j/2$ is nonzero and contributes at least
$C_1^{-2i}\ge C_1^{-j}$ to $B_u$, so $\E B_u\ge(c/C_1)^j$, while
$\E B_u\le2(2b^2)^jV$. Taking $C_1\ge4\cdot128^2/c$ closes the
induction.

Now consider a member of the canonical filtration of $\Symm^t(E)$ of
rank $i$. Its slope $w_i$ is at least the logarithm of its normalized
determinant, and Minkowski's theorem with the minimum just proved gives
$-2w_i\le\ln i+O(t\ln L_0)$. The weights $p_i$ in~\eqref{eq:parameters}
are nonincreasing and constant on the blocks of the filtration. On a
block ending at index $i$ the mean of $\ln$ of the indices is at least
$\ln i-1$, even for the whole prefix, by comparison with an integral.
Averaging over blocks and using $p_i\le1/i$ gives
\[
 td\le-\sum_ip_i\ln p_i+O(t\ln L_0),\qquad
 d+\beta\le\ln\bigl(e(1+a/t)\bigr)+O(\ln L_0).
\]
Since $\ln L_0=o(d)$, the lemma follows.
\end{proof}

\subsubsection{A Short Group of Tensor Factors}\label{sec:history}

Each tensor factor carries a vector of $A$. Although the partial trace
onto one factor is uniform, that factor can depend on the other
factors. We first bound how much of a short group of factors can have
unusually large density, and then use this to bound how well one factor
can be predicted from the others.

Put
\[
 s=\floor{t/L_0^{160}},\qquad b=\floor{t/L_0^{120}},\qquad
 \eta=(\ln L_0/F)^{1/4}.
\]
Both $s$ and $b$ eventually exceed every fixed power of $L_0$, and
$sd=o(b)$ and $\eta=o(1)$. For $s\le f\le2b$ let $\mat Q_f$ be the
spectral projection of $-2\mat D_f$ onto the eigenvalues in
$[(1-\eta)df,(1+\eta)df]$. For a matrix, $\|\cdot\|$ denotes the
operator norm and $\|\mat T\|_2^2=\tr\mat T^*\mat T$ the squared
Hilbert--Schmidt norm.

\begin{lemma}\label{lem:piece}
Uniformly for $s\le f\le2b$, there are $g$ with $g/\ln L_0\to\infty$
and $B_1\ge1$ with $\ln B_1=\beta+o(d)$ such that
\[
  \tr\bigl((\mat I-\mat Q_f)\mat\tau_f\bigr)\le e^{-gf},\qquad
  \|\mat Q_f\mat\tau_f\mat Q_f\|\le N_f^{-1}e^{(\beta+o(d))f}
                           \le f!\,(B_1/a)^f .
\]
\end{lemma}
\begin{proof}
If an isometry $\mat J$ sends the eigenspaces of $\mat D$ with
eigenvalue at most $w$ into the eigenspaces of $\mat D'$ with eigenvalue
at most $w+c$, for every $w$, then
$\mat J\ind_{\{\mat D\le w\}}\mat J^*\preceq\ind_{\{\mat D'\le w+c\}}$.
Integrating against $2ve^{-2vw}\dd w$ gives
$\mat Je^{-2v\mat D}\mat J^*\preceq e^{2vc}e^{-2v\mat D'}$. Apply this
with $\mat J=\mat J_{t,f}$, using~\eqref{eq:band} with the sum of the
two slope operators as $\mat D'$, and take the partial trace over
$t-f$ factors. This gives
\begin{equation}\label{eq:piece}
  \mat\tau_f\preceq
       \binom tf^{v}e^{-2v\mat D_f}
        \frac{N_{t-f}\,r_{t-f}(v,E)}{N_t\,r_t(v,E)}
  \preceq N_f^{-1}\exp\bigl(-2v\mat D_f-fF\mat I+O(f\ln L_0)\mat I\bigr).
\end{equation}
Here the maximality of $E$ bounds $\ln r_{t-f}(v,E)$ by $(t-f)F$, and
$N_fN_{t-f}/N_t\le\binom tf$ by counting the ways of splitting a
multiset; also $\ln\binom tf\le f\ln(et/f)=O(f\ln L_0)$. Compressing to
the range of $\mat Q_f$ and using $vd-F=\beta$ and $N_f\ge a^f/f!$ gives
the second assertion.

For the tail of $-2\mat D_f$ above $(1+\eta)df$, raise the order $v$ in
the exponential by $yz$, where $y=\eta/4$. Each such eigenvalue gains a
factor at least $e^{yz(1+\eta)df}$, while \eqref{eq:max} bounds
$\ln r_f(v+yz,E)$ by $fF/(1-y)$. The log probability of this tail per
tensor factor is therefore at most
\[
             F\bigl((1-y)^{-1}-1-y(1+\eta)\bigr)+O(\ln L_0).
\]
For the tail below $(1-\eta)df$, decrease the order by $yz$ instead,
which gives $(1+y)^{-1}-1+y(1-\eta)$ inside the parentheses. Both
orders are admissible since $v\ge v_*/2$, and both parentheses are
eventually at most $-\eta^2/8$ by expansion, while
$\eta^2F/\ln L_0\to\infty$.
\end{proof}

Let
\begin{equation}\label{eq:copies}
 B_0=L_0^{240}B_1,\quad k=2^{\ceil{\log(B_0L_0^{100})}},\quad
 m=ks,\quad P=\ln(a/s),\quad R=P-\beta .
\end{equation}
Here $k$ counts copies and $m$ counts tensor factors; these letters
have this meaning only in the proof of Theorem~\ref{thm:volume}. Then
$\ln k=\beta+o(d)$, $P\ge d+\beta-o(d)$ by Lemma~\ref{lem:room},
$m=o(a)$, $\ln m=O(L_0)$ and $\ln N_s=sP+O(s)$ by factorial bounds.
Note that $\ln k$ is determined to leading order even when $\beta$ is
close to $d$; the arithmetic of the mixing matrix below requires this
precision.

\subsubsection{One Factor Given the Others}

\begin{lemma}\label{lem:conditional}
Let $r=s-1$ and $\varrho=B_0s/a$. Then
\begin{equation}\label{eq:excess}
   \zeta=\tr\bigl(\mat J_s\mat\tau_s\mat J_s^*-\varrho\,\mat I_A\otimes\mat\tau_r\bigr)_+
                      =O(L_0^{-30}),
\end{equation}
where the positive part of a Hermitian matrix replaces its negative
eigenvalues by zero.
\end{lemma}
\begin{proof}
Write $\mat Y=\mat J_s\mat\tau_s\mat J_s^*$, a density matrix on
$A\otimes H_r$. Diagonalizing the matrix in~\eqref{eq:excess} shows
that every operator $\mat0\preceq\mat D\preceq\mat I$ on $A\otimes H_r$
satisfies
\[
       \tr(\mat D\mat Y)\le a\varrho\,\tr\bigl(\mat D((\mat I_A/a)\otimes\mat\tau_r)\bigr)+\zeta ,
\]
with equality for the projection $\mat D$ onto the positive eigenspaces.
This compares the first factor together with the others to an
independent uniform first factor with the same others. Fix this
$\mat D$ and let $u=\tr(\mat D\mat Y)$, so that $\zeta\le u$ and
$\tr(\mat\tau_r\tr_A\mat D)\le u/\varrho$. Let $\mat Q$ act as the
identity on $A$ and, on $H_r$, as the spectral projection of
$\tr_A\mat D$ onto eigenvalues at most $M_0=4/\varrho$. Then
$\tr((\mat I-\mat Q)\mat Y)\le u/4$. The positive contraction
$\mat S=\mat Q\mat D\mat Q$ satisfies
$\tr_A\mat S^2\preceq\tr_A\mat S\preceq M_0\mat I$, and inserting
$\mat Q+(\mat I-\mat Q)$ gives
\[
        \sqrt u=\|\mat D\sqrt{\mat Y}\|_2\le\sqrt{\tr(\mat S\mat Y)}+\sqrt u/2 ,
\]
so it suffices to bound $\tr(\mat S\mat Y)$.

Work in $H_r\otimes A^{\otimes(t-r)}$, extending $\mat\rho$ by zero.
Average $\mat S$ over the $t-r$ choices of a fresh tensor factor, always
with the same $r$ factors as the others and acting as the identity
elsewhere, to form a positive contraction $\mat C$. We multiply such
operators in this space without projecting back to the symmetric
subspace. Pick $b$ choices of a fresh factor independently with
replacement, and let $\mat W$ be the ordered product of the
corresponding operators, each acting on the $r$ fixed factors and on
its own fresh factor; let $j$ be the number of distinct fresh factors
used. Then, with $\mat\tau_{r+j}$ embedded in $H_r\otimes A^{\otimes j}$
by zero extension,
\begin{equation}\label{eq:repeats}
       \bigl(\tr(\mat S\mat Y)\bigr)^{2b}\le\tr(\mat C^{2b}\mat\rho)
                   \le\E\,\tr(\mat W\mat\tau_{r+j}\mat W^*).
\end{equation}
The first inequality uses symmetry and the convexity of $x\mapsto x^{2b}$
in an eigenbasis of $\mat C$. For the second, the expectation of the
product of $b$ independent choices, extended by the identity on the
unused factors, is $\mat C^b$; apply the convexity of the squared
Hilbert--Schmidt norm after acting on $\sqrt{\mat\rho}$, and then take
the partial trace over the unused factors.

Each product satisfies $\|\mat W\|_2^2\le N_rM_0^j$. Start from the
identity on $H_r$. At the first occurrence of a fresh factor, extend
the preceding product $\mat V$ by the identity on that factor; then
$\|\mat S_{\rm new}(\mat V\otimes\mat I_A)\|_2^2\le M_0\|\mat V\|_2^2$
by tracing out the new factor and using $\tr_A\mat S^2\preceq M_0\mat I$.
A repeated factor multiplies the norm by at most one. This argument
allows all orderings and all repetitions.

If $j<b/2$, use the trivial bound one on the trace. Marking at least
$b/2$ repeated positions bounds the probability of this event by
$2^b(b/(t-r))^{b/2}$. Otherwise $f=r+j$ lies in the range of
Lemma~\ref{lem:piece}. Insert $\mat Q_f$ and its complement before
$\mat W$ acts on $\sqrt{\mat\tau_f}$, and use the squared triangle
inequality:
\[
 \tr(\mat W\mat\tau_f\mat W^*)\le
 2f!\,(B_1/a)^fN_rM_0^j+2e^{-gf}
 \le2(4ebB_1/r)^r\left(\frac{8bB_1}{sB_0}\right)^{\!j}+2e^{-gf},
\]
where $f!\le(2b)^f$ and $N_r\le(2ea/r)^r$. The first factor is
$\exp(O(rd))=\exp(o(b))$, and $b/s=O(L_0^{40})$. Taking $2b$-th roots
in~\eqref{eq:repeats}, the repeat probability costs $O(L_0^{-30})$, the
product term costs $O(L_0^{-50})$, and the last term costs less.
Together with $u\le4\tr(\mat S\mat Y)$ this proves the lemma.
\end{proof}

The factor $a\varrho=B_0s$ in the comparison cannot be removed. Indeed,
an operator can distinguish the actual factor with its companions from
the independent replacement with probability gap tending to one: take
$\mat D=\mat J_s\mat J_s^*$, the orthogonal projection onto the fully
symmetric tensors. It accepts $\mat J_s\mat\tau_s\mat J_s^*$ with
probability one, whereas on $(\mat I_A/a)\otimes\mat\tau_{s-1}$ its
acceptance probability is
\[
                \frac1s\Bigl(1+\frac{s-1}a\Bigr)=o(1),
\]
because on tensors symmetric in the last $s-1$ factors the full
symmetrization averages the identity and the $s-1$ transpositions of
the first factor with another, and each transposition has mean $1/a$,
since tracing its first factor against $\mat I_A/a$ leaves the identity
divided by $a$. Both $s$ and $a$ tend to infinity. The argument of
Section~\ref{sec:mixing} compensates for the factor by using
sufficiently many independent copies.

\subsection{Mixing Independent Copies}\label{sec:mixing}

Give the $k$ copies distinct labels and add $k$ empty labels, so that
there are $l=2k$ labels in all, a power of two. Index the labels by the
subsets of $[\log l]$, with $\varnothing$ first, and number
them from one, the first $k$ being the copies and the rest empty. In
total degree $m$, separating the basis tensors according to the number
$p_i$ of factors carrying each label $i$ gives an isometry and a lattice
decomposition
\begin{equation}\label{eq:sector}
 \Symm^m(A^{\oplus l})=\bigoplus_{\sum_ip_i=m}\bigotimes_iH_{p_i},
 \qquad
 \Symm^m(E^{\oplus l})=\bigoplus_{\sum_ip_i=m}\bigotimes_i\Symm^{p_i}(E).
\end{equation}
For a vector of counts $\vct p=(p_i)_i$, sum over the $m!/\prod_ip_i!$ orthogonal
placements and divide by the square root of this number; the vector is
determined by symmetry from one placement, and the symmetrized basis
tensors agree on both sides, just as in the proof of
Lemma~\ref{lem:balanced}. The total slope operator $\mat D^{\rm tot}$
therefore acts on the summand indexed by $\vct p$ as the sum $\mat D_{\vct p}$
of the operators $\mat D_{p_i}$, by Theorem~\ref{thm:cy}.

A matrix $\mat T$ on the label space acts on tensors of total degree
$u$ by $\Gamma_u(\mat T)$, which applies $\mat T$ to the label in every
factor and leaves the vectors in $A$ unchanged; we write
$\Gamma(\mat T)$ when the degree is clear. For integral $\mat T$ this
action is integral on the symmetrized basis tensors. Let
\[
 H_{IJ}=(-1)^{|I\cap J|},\qquad \mat U=\mat H/\sqrt l,\qquad
 \mat\Omega=\mat\tau_s^{\otimes k}\otimes\vct v_0\vct v_0^*,\qquad
 \mat\Psi=\Gamma(\mat U)\,\mat\Omega\,\Gamma(\mat U)^* .
\]
Here $\mat H$ is the sign matrix indexed by subsets, which is orthogonal
after normalization because two distinct rows differ in a bit that
makes their inner product cancel, and $\vct v_0$ is the degree-zero
unit vector on the empty labels. We will prove the two incompatible
estimates
\begin{equation}\label{eq:contradict}
             \tr(\mat D^{\rm tot}\mat\Psi)\ge-o(m),\qquad
             \tr(\mat D^{\rm tot}\mat\Psi)\le-0.001\,dm .
\end{equation}

For the lower bound we need only one output label. We will remove and
insert tensor factors, which changes the degree, so we sum
\eqref{eq:sector} over all degrees:
\[
 \mathcal F^{\otimes l}\simeq\bigoplus_{u\ge0}\Symm^u(A^{\oplus l}),
 \qquad \mathcal F=\bigoplus_{j\ge0}H_j .
\]
We work on finite sums of degrees, extend density matrices by zero, and
let $\Gamma(\mat T)$ act degree by degree. The partial traces of
$\mat\Psi$ onto the single output labels all agree: every row of
$\mat U$ is the first row up to sign changes of the inputs, which act as
scalars on the fixed input counts, and two orthogonal completions of a
row differ by an orthogonal transformation of the other outputs. The
common partial trace $\mat\omega$ is block diagonal with respect to the
degree, since the total degree of the complementary labels determines
the degree. Write $\mat\omega=\bigoplus_jp(j)\mat\rho_j$ with density
matrices $\mat\rho_j$ on the occupied degrees. Then
\[
 \sum_jj\,p(j)=m/l=s/2,\qquad
 \tr(\mat D^{\rm tot}\mat\Psi)=l\sum_jp(j)\tr(\mat D_j\mat\rho_j).
\]

\paragraph{The budget for the lower bound.}
Before introducing the operators, we compute how much we can afford to
lose. At one output label, replace a random tensor factor by a
uniformly distributed one and project back to the symmetric tensors,
with the normalization of Section~\ref{sec:mean}, and let
$\mathcal H_{j,u}$ average a Poisson number of such replacements with
mean $ju$. Consider
\[
 \phi(u)=\sum_{j=1}^mp(j)\tr\bigl(\mat D_j\,\mathcal H_{j,u}(\mat\rho_j)\bigr),
 \qquad \tr(\mat D^{\rm tot}\mat\Psi)=l\,\phi(0).
\]
Degree zero has slope zero. We need $\phi(0)\ge-o(s)$, and it is easier
to estimate $\phi$ after many replacements. At $u=10L_0$,
Lemma~\ref{lem:average} leaves weight at most $je^{-5L_0}$ outside the
uniform part of the mixture in degree $j$. The uniform mean slope is
nonnegative by~\eqref{eq:elementary}, and $\|\mat D_j\|\le jL_0$, so,
since $j\le m\le n$,
\[
       \phi(10L_0)\ge-ne^{-5L_0}L_0\sum_jjp(j)=-o(s).
\]
It therefore suffices to bound the change of $\phi$ along the way. We
will prove $|\phi'(u)|\le CsL_0^{-14}$ on this interval
(Section~\ref{sec:drift}), so integration costs at most
$10CsL_0^{-13}=o(s)$, and multiplying by $l$ gives the first half
of~\eqref{eq:contradict}, since $ls=2m$.

The derivative $\phi'$ can be expressed through one removal and one
insertion of a tensor factor. We first estimate the insertion on the
initial density matrix, and the second assertion of
Lemma~\ref{lem:average} will let us keep this estimate as $u$
increases.

\subsubsection{Removing and Inserting a Factor}

Use the normalized symmetric basis tensors in a fixed orthonormal basis
of $A$, one for each multiset. For each basis vector $\vct e_\alpha$ of $A$, let
$\mat b_\alpha$ remove one factor equal to $\vct e_\alpha$, with coefficient
the square root of its multiplicity, and zero if $\vct e_\alpha$ is absent. Its
adjoint $\mat b_\alpha^*$ inserts $\vct e_\alpha$ with coefficient the square
root of the new multiplicity. These are the annihilation and creation
operators of the symmetric Fock space over $A$, and the stack of all
removals on $H_j$ is $\sqrt j\,\mat J_j$. Directly from the definitions,
in degree $j$,
\begin{equation}\label{eq:operators}
 [\mat b_\alpha,\mat b_\beta^*]=\ind_{\{\alpha=\beta\}}\mat I,\qquad
 \sum_\alpha\mat b_\alpha^*\mat b_\alpha=j\,\mat I,\qquad
 \sum_\alpha\mat b_\alpha\mat b_\alpha^*=(a+j)\,\mat I ,
\end{equation}
where $[\mat A,\mat B]=\mat A\mat B-\mat B\mat A$. Removals commute with
one another, and so do insertions.

For each $\alpha$ let $\mat F_\alpha$ be an operator that raises the
degree by one on a single output label and is supported on finitely
many degrees. We normalize the list so that insertion followed by
removal sums to zero, and the following lemma bounds the opposite
order. In Section~\ref{sec:drift} we will compare a slope operator
after an insertion with its average pulled back through a random
insertion; in degree $j$ the opposite order gives $j$ times the old
mean minus $j$ times the mean after one replacement, see
\eqref{eq:drift}.

\begin{lemma}\label{lem:insertion}
Suppose that
\[
 \sum_\alpha\mat b_\alpha\mat F_\alpha=\mat0,\qquad
 \sum_\alpha\tr(\mat\omega\mat F_\alpha\mat F_\alpha^*)\le Cs,\qquad
 \sum_\alpha\tr(\mat\omega\mat F_\alpha^*\mat F_\alpha)\le Ca .
\]
Then
\[
 |Z|=\Bigl|\sum_\alpha\tr(\mat\omega\mat F_\alpha\mat b_\alpha)\Bigr|
       \le C's\,\bigl(\sqrt\zeta+\sqrt{B_0/k}\bigr)=O(sL_0^{-15}).
\]
\end{lemma}

Before the proof, we explain the shape of the argument. The quantity
$Z$ removes a factor and then applies a raising map. When the map is
pulled back through the mixing and averaged over all inputs but one, we
have to estimate a map from $H_{s-1}$ to $H_s$. The density matrix on
that input initially has degree $s$, and we can bound the adjoint of
the map on this density matrix by averaging over the $k$ inputs. The
map itself, however, acts after a factor has been removed. The
estimate~\eqref{eq:swap} below lets us pay for the map by bounding its
adjoint and its commutators with the removals. The empty labels let us
identify a term common to those commutators, compute its contribution
to $Z$ exactly, and estimate the remainder by averaging; this is why
the empty labels were introduced. For a related use of lifting and
projection in the quantum central limit theorem see Beigi and
Mehrabi~\cite[Section 5]{BM}.

\paragraph{An estimate for a raising map.}
Let $\mat f$ be an operator raising the degree by one. We claim that
\begin{equation}\label{eq:swap}
 \|\mat f\sqrt{\mat\tau_{s-1}}\|_2^2
 \le\frac{s+1}s\sum_\alpha\|[\mat b_\alpha,\mat f]\sqrt{\mat\tau_s}\|_2^2
                              +\|\mat f^*\sqrt{\mat\tau_s}\|_2^2 ,
\end{equation}
which uses only the blocks of $\mat f$ out of $H_{s-1}$ and $H_s$. The
two partial traces come from $\mat\tau_{2s-1}$, which is available since
$2s-1\le t$. Both sides are linear in the density matrix, so it suffices
to take a unit vector $\vct\psi\in H_{2s-1}$, embedded in
$H_{s-1}\otimes H_s$. Write $\mat f_j=\mat f|_{H_j}$ and put
$\vct v=(\mat f_{s-1}\otimes\mat I)\vct\psi\in H_s\otimes H_s$, whose
squared norm is the left side.

Regroup $\vct\psi$ as $\vct\psi'\in H_s\otimes H_{s-1}$ by moving a
designated factor of the second group to the front, and apply the
commutators to the new first group. In $A\otimes H_s\otimes H_{s-1}$ the
stacks of $\mat b_\alpha\mat f$ and of $\mat f\mat b_\alpha$ are
\[
 \sqrt{s+1}\,(\mat J_{s+1}\mat f_s\otimes\mat I)\vct\psi'
 \qquad\text{and}\qquad
 \sqrt s\,\vct v\text{ with the designated factor moved to the front,}
\]
respectively. The first is symmetric in the first $s+1$ factors.
Projecting off this symmetry shows that the sum of the squared norms of
the commutators is at least $s$ times the squared norm of the
nonsymmetric part of $\vct v$ with respect to the first group together
with the designated factor. On vectors symmetric in the first group,
symmetrization with the extra factor averages the identity and the $s$
exchanges with that factor, and by symmetry of the second group we may
use any factor of the second group for each exchange. Writing
$\mat S_i$ for the exchange of the $i$-th pair of factors across the two
groups in the full $2s$-factor space, the lower bound is
\[
 \frac s{s+1}\sum_{i=1}^s\langle\vct v,(\mat I-\mat S_i)\vct v\rangle
 \ \ge\ \frac s{s+1}\Bigl\langle\vct v,\Bigl(\mat I-\prod_i\mat S_i\Bigr)\vct v\Bigr\rangle ,
\]
by a joint eigenbasis of the commuting involutions: if the product is
$-1$ on an eigenvector, so is at least one factor. The product
exchanges the two groups. Writing $\psi_{x,y}$ and $f_{u,x}$ in
orthonormal bases and $Q_{x,z}=\sum_u\overline{f_{u,x}}\psi_{z,u}$, we
have
\[
 \Bigl\langle\vct v,\Bigl(\prod_i\mat S_i\Bigr)\vct v\Bigr\rangle
   =\sum_{x,z}Q_{x,z}\overline{Q_{z,x}}\le\sum_{x,z}|Q_{x,z}|^2
   =\|(\mat I\otimes\mat f^*)\vct\psi\|^2 .
\]
Rearranging and averaging over $\vct\psi$ proves~\eqref{eq:swap}.

\begin{proof}[Proof of Lemma~\ref{lem:insertion}]
Express the raising map $\mat F_\alpha$ at the first output label in
input coordinates: mix at degree $u$, raise once, and undo the mixing
at degree $u+1$,
\[
          \mat L_\alpha|_u=\Gamma_{u+1}(\mat U)^*(\mat F_\alpha\otimes\mat I)\Gamma_u(\mat U).
\]
Let $\mat b_{i\beta}$ remove a factor equal to $\beta$ at input label
$i$. The first row of $\mat U$ is constant, so the removal at the first
output pulls back to
\[
 \mat c_\beta=\theta\sum_{i\le k}\mat b_{i\beta}+\gamma\,\mat b_{0\beta},
 \qquad \mat b_{0\beta}=k^{-1/2}\sum_{i>k}\mat b_{i\beta},
 \qquad \theta=(2k)^{-1/2},\quad \gamma=2^{-1/2},
\]
by contracting the separated first factor together with its label. A
removal orthogonal to the first row acts on the other outputs and
therefore commutes with $\mat L_\alpha$. Consequently
\begin{equation}\label{eq:comm}
 \sum_\alpha\mat c_\alpha\mat L_\alpha=\mat0,\qquad
 [\mat b_{i\beta},\mat L_\alpha]=\theta[\mat c_\beta,\mat L_\alpha]
         =k^{-1/2}[\mat b_{0\beta},\mat L_\alpha]\quad(i\le k).
\end{equation}

Write $\E$ for the expectation in the product density matrix
$\mat\Omega$, and $\mathcal E_i$ for the average over all inputs other
than $i$, that is, $\mathcal E_i\mat X=\tr_{-i}((\mat I_i\otimes\mat\Omega_{-i})\mat X)$.
Independence of the inputs gives
\begin{equation}\label{eq:bessel}
 \sum_{i\le k}\E\,|\mathcal E_i\mat X-\E\mat X|^2\le\E\,|\mat X|^2,
                     \qquad |\mat X|^2=\mat X^*\mat X ,
\end{equation}
as one sees by subtracting the sum of the centered conditional averages
from $\mat X$ and expanding the expected square: the cross terms vanish
and each inner product with $\mat X$ equals the corresponding expected
square. Permuting the copies fixes the first row of $\mat U$ and acts
only on the other outputs, so $\mat L_\alpha$ is invariant, and
$\mat f_\alpha=\mathcal E_i\mat L_\alpha$ is the same operator for every
$i\le k$ once the copies are identified. It raises the degree, since
the degrees of the complementary inputs are fixed in the average.
Applying~\eqref{eq:bessel} to $\mat L_\alpha^*$, which has mean zero,
gives
\[
              \sum_\alpha\|\mat f_\alpha^*\sqrt{\mat\tau_s}\|_2^2\le Cs/k .
\]

The empty labels let us remove a common term from the commutators. Let
$\mat G_{\beta\alpha}=(\mat I\otimes\vct v_0^*)\mat b_{0\beta}\mat L_\alpha(\mat I\otimes\vct v_0)$,
an operator on the copies, and $g_{\beta\alpha}=\E\mat G_{\beta\alpha}$.
Since $\mat b_{0\beta}\vct v_0=\vct0$, replacing $\mat b_{0\beta}\mat L_\alpha$
by $[\mat b_{0\beta},\mat L_\alpha]$ in the definition of
$\mat G_{\beta\alpha}$ gives the same operator. The vectors
$\mat b_{0\beta}^*\vct v_0$ are orthonormal by~\eqref{eq:operators}, and
projecting onto them gives
\[
 \|\mat g\|_2^2\le\sum_{\alpha,\beta}\E\,|\mat G_{\beta\alpha}|^2
       \le\sum_\alpha\E(\mat L_\alpha^*\mat L_\alpha)\le Ca,\qquad
 \tr\mat g=\gamma\sum_\alpha\E[\mat c_\alpha,\mat L_\alpha]=-\gamma Z ,
\]
where $Z=\sum_\alpha\E(\mat L_\alpha\mat c_\alpha)$; here we used
\eqref{eq:comm} and $[\mat b_{0\beta},\mat L_\alpha]=\gamma[\mat c_\beta,\mat L_\alpha]$,
which follows from the same decomposition of the first row.

Set $\mat h_\alpha=k^{-1/2}\sum_\beta g_{\beta\alpha}\mat b_\beta^*$ and
$\mat f'_\alpha=\mat f_\alpha-\mat h_\alpha$. Since
$\tr(\mat b_\beta^*\mat b_\alpha\mat\tau_s)=s(\mat\tau_1)_{\alpha\beta}
=(s/a)\ind_{\{\alpha=\beta\}}$ by Lemma~\ref{lem:balanced}, the sum of
the squared adjoint norms of the $\mat h_\alpha$ is
$s\|\mat g\|_2^2/(ak)\le Cs/k$. Moreover
$[\mat b_\beta,\mat f'_\alpha]=k^{-1/2}(\mathcal E_i\mat G_{\beta\alpha}-g_{\beta\alpha}\mat I)$,
where $\mathcal E_i$ averages over the other copies. Applying
\eqref{eq:bessel} to $\mat G_{\beta\alpha}$ and dividing by $k$ for the
identical copies, the sum of the squared commutator norms on
$\sqrt{\mat\tau_s}$ is at most $Ca/k^2$. By~\eqref{eq:swap} and
$ks\le a$,
\begin{equation}\label{eq:twoest}
 \sum_\alpha\|(\mat f'_\alpha)^*\sqrt{\mat\tau_s}\|_2^2=O(s/k),\qquad
 \sum_\alpha\|\mat f'_\alpha\sqrt{\mat\tau_{s-1}}\|_2^2=O(a/k^2).
\end{equation}

View a list $(\mat f_\alpha)$ as the row operator
$\mat f(\vct e_\alpha\otimes\vct x)=\mat f_\alpha\vct x$. Taking the
expectations over the other inputs in $Z$ gives
$Z=\theta k\sqrt s\,\tr(\mat f\mat J_s\mat\tau_s)$. The contribution
of $\mat h$ is
\[
 \theta k\sqrt s\,\tr(\mat h\mat J_s\mat\tau_s)
       =\theta\sqrt k\,(s/a)\tr\mat g=-\frac s{2a}Z ,
\]
since $\mat h=\sqrt{s/k}\,\mat J_s^*(\mat g\otimes\mat I)$ on these
degrees. It remains to bound the contribution of $\mat f'$.

Put $\mat V=\mat J_s\sqrt{\mat\tau_s}$ and
$\mat Q=\varrho\,\mat I_A\otimes\mat\tau_{s-1}$. By~\eqref{eq:excess},
$\mat V\mat V^*\preceq\mat Q+\mat R_0$ with $\mat R_0\succeq\mat0$ of trace
$\zeta$. Hence $\mat V=\mat X+\mat Y$ with $\mat X\mat X^*\preceq\mat Q$
and $\|\mat Y\|_2^2\le\zeta$: for $\mat B=[\sqrt{\mat Q},\sqrt{\mat R_0}]$
the map $\mat B^*\vct v\mapsto\mat V^*\vct v$ is a contraction, which we
extend by zero on the orthogonal complement and whose adjoint factors
$\mat V$ through $\mat B$. Since $\mat f'$ is a row operator,
\[
 \|\mat f'\mat X\|_2^2\le\tr(\mat f'\mat Q(\mat f')^*)=
        \varrho\sum_\alpha\|\mat f'_\alpha\sqrt{\mat\tau_{s-1}}\|_2^2 .
\]
Pair $\mat f'\mat X$ with $\sqrt{\mat\tau_s}$, and $\mat Y$ with
$(\mat f')^*\sqrt{\mat\tau_s}$. By~\eqref{eq:twoest} and the
Cauchy--Schwarz inequality,
\[
 \bigl(1+s/(2a)\bigr)|Z|\le
 C'\theta k\sqrt s\,\Bigl(\sqrt{\varrho a/k^2}+\sqrt{s\zeta/k}\Bigr).
\]
Substituting $\varrho=B_0s/a$ gives the lemma.
\end{proof}

\subsubsection{Replacing a Factor}\label{sec:mean}

For $j\ge1$ define
\[
 T_j(\mat X)=\frac1j\sum_\alpha\mat b_\alpha\mat X\mat b_\alpha^*,\qquad
 \Phi_{j-1}(\mat Y)=\frac1{a+j-1}\sum_\alpha\mat b_\alpha^*\mat Y\mat b_\alpha,\qquad
 \mathcal P_j=\Phi_{j-1}T_j .
\]
The map $T_j$ removes one of $j$ factors at random, and $\Phi_{j-1}$
inserts a uniformly distributed factor and projects to the symmetric
tensors, with the normalization that makes it trace preserving. For
$j\ge2$ this is Werner's universal cloning map~\cite[Eq.~(3.3)]{Wer}.
Both maps preserve trace and positivity and send the uniform density matrix
to the uniform density matrix, by~\eqref{eq:operators} and
$N_j/N_{j-1}=(a+j-1)/j$. Adjoints of these maps are taken with respect
to the trace inner product, and the replacement map $\mathcal P_j$ is
self-adjoint. Let
\[
                  \mathcal H_{j,u}=\exp\bigl(ju(\mathcal P_j-\id)\bigr),
\]
which by the exponential series averages a Poisson number of
replacements with mean $ju$. We need two properties of this average.

\begin{lemma}\label{lem:average}
For $1\le j\le m$ and $u\ge0$, the map $\mathcal H_{j,u}$ is a limit of
averages of conjugations by unitary changes of basis of $A$ applied
simultaneously in all $j$ factors. Applied to any density matrix, it
gives a mixture with weight at least $1-je^{-u/2}$ on the uniform
density matrix $\mat I/N_j$.
\end{lemma}
\begin{proof}
Let $\mat B$ run over a real orthonormal basis of the Hermitian
matrices on $A$ for the trace inner product. The sum of $\mat B$ over
the factors acts on $H_j$ as
$\mat B^{(j)}=\sum_{\alpha,\beta}B_{\beta\alpha}\mat b_\beta^*\mat b_\alpha$,
by separating one factor. The basis is also orthonormal for all complex
matrices, by splitting into Hermitian and skew-Hermitian parts, so
\[
 \sum_{\mat B}\mat B^{(j)}\mat X\mat B^{(j)}
  =\sum_{\alpha,\beta}\mat b_\beta^*\mat b_\alpha\mat X\mat b_\alpha^*\mat b_\beta
  =j(a+j-1)\,\mathcal P_j(\mat X).
\]
Applying this also to $\mat X=\mat I$ and expanding the commutators
gives
\[
 j(\mathcal P_j-\id)(\mat X)
     =-\frac1{2(a+j-1)}\sum_{\mat B}\bigl[\mat B^{(j)},[\mat B^{(j)},\mat X]\bigr].
\]
Now average the conjugation by $e^{\pm\ii h\mat B^{(j)}}$ over a
uniform $\mat B$ in the basis and a uniform sign. This is a simultaneous
unitary change of basis in all factors. With
$h^2=a^2u/(q(a+j-1))$ its expansion is
$\id+(ju/q)(\mathcal P_j-\id)+O(q^{-2})$ for fixed $a$, $j$ and $u$,
since the odd terms cancel. Iterating $q$ times and letting
$q\to\infty$ gives the first assertion by the exponential formula.

For the second assertion, let $Q_i$ keep $i$ of the $j$ factors by
successive applications of $T$ and then insert back to degree $j$ by
successive applications of $\Phi$, so that $Q_j=\id$ and $Q_0$
produces the uniform density matrix. Commuting a removal through an
insertion by~\eqref{eq:operators} gives
\[
 T_h\Phi_{h-1}=(1-c)\,\id+c\,\Phi_{h-2}T_{h-1},\qquad
        c=\frac{(h-1)(a+h-2)}{h(a+h-1)}\quad(h\ge2):
\]
reordering both products in
$\sum_{\alpha,\beta}\mat b_\alpha\mat b_\beta^*\mat X\mat b_\beta\mat b_\alpha^*$
leaves the reordered sum plus $(2(h-1)+a)\mat X$. Moving one removal
past all the insertions, it either stops or passes them all, and in the
latter case the coefficients telescope, giving
\[
 \mathcal P_jQ_i=(1-c_i)Q_i+c_iQ_{i-1},\qquad
             c_i=\frac{i(a+i-1)}{j(a+j-1)}
                         \ge\frac i{2j}\quad(1\le i\le j),
\]
where we used $j\le m\le a$. The index $0$ is fixed. Starting from
$i=j$, the expected index decreases by a factor at most $1-1/(2j)$ per
replacement, so after Poisson averaging the expected index is at most
$je^{-u/2}$, which bounds the probability that the index is positive.
\end{proof}

\subsubsection{The Derivative of the Mean}\label{sec:drift}

We need a norm estimate that exploits the small change of
slope in~\eqref{eq:band}. If a matrix $\mat B$ connects eigenvalues of
two Hermitian operators $\mat D$ and $\mat D'$ only when they differ by
at most $L>0$, then
\begin{equation}\label{eq:commbound}
                     \|\mat D'\mat B-\mat B\mat D\|\le9L\|\mat B\|.
\end{equation}
Indeed, group the eigenvalues into intervals $[iL,(i+1)L)$; only three
block diagonals of $\mat B$ are nonzero. On each block, subtract the
common left endpoint from both operators, at a cost of at most
$3L\|\mat B\|$, and within one block diagonal the sources and targets
are mutually orthogonal, so the three bounds add.

In degree $j$ let $\mat D_j^{\,o}$ denote $\mat D_j$ conjugated by a
simultaneous unitary change of basis of $A$, and use the same change
for $\mat D_{j-1}$. The embedding $\mat J_j$ intertwines these changes,
so the band condition~\eqref{eq:band} still holds between the two
conjugated operators, with $\mat D_1=\mat0$. Put
\[
 \mat M_j=\Phi_{j-1}^*(\mat D_j^{\,o}),\qquad
 \mat F_\alpha=\mat D_j^{\,o}\mat b_\alpha^*-\mat b_\alpha^*\mat M_j
                          \quad(H_{j-1}\to H_j).
\]
Then
\begin{equation}\label{eq:drift}
 \sum_\alpha\mat b_\alpha\mat F_\alpha=\mat0,\qquad
 \sum_\alpha\mat F_\alpha\mat b_\alpha=j\bigl(\mat D_j^{\,o}-\mathcal P_j\mat D_j^{\,o}\bigr),
\end{equation}
by substitution and self-adjointness.

For the list $(\mat b_\alpha^*)_\alpha$, the row and column operator
norms are $\sqrt j$ and $\sqrt{a+j-1}$ by~\eqref{eq:operators}; here a
row acts on a direct sum by adding the outputs and a column stacks
them. Replace $\mat M_j$ for the moment by the conjugated
$\mat D_{j-1}^{\,o}$. Then both norms of the resulting list are at most
the old ones times $9L_0$, by~\eqref{eq:commbound} applied to the row
and to the column, with direct sums of the operators on the repeated
side; each entry $\mat b_\alpha^*$ has band $\frac12\ln j\le L_0$
by~\eqref{eq:band}. Multiplying that column by the row of removals and
dividing by $a+j-1$ gives $\mat M_j-\mat D_{j-1}^{\,o}$, whose norm is
therefore at most $9L_0$, so the original list $(\mat F_\alpha)$ has
both bounds with $18L_0$ in place of $9L_0$.

Assemble these blocks for $1\le j\le m$, with independent unitary
changes in each degree. The two squared norms of a block bound
$\|\sum_\alpha\mat F_\alpha\mat F_\alpha^*\|$ and
$\|\sum_\alpha\mat F_\alpha^*\mat F_\alpha\|$. After dividing the maps
by $18L_0$, the expectations in Lemma~\ref{lem:insertion} are at most
$\sum_jjp(j)=s/2$ and $a+m\le2a$, respectively. Using~\eqref{eq:drift},
the lemma, and the averaging of conjugations from
Lemma~\ref{lem:average}, and noting that $\mathcal P_j$ commutes with
unitary changes of basis and is self-adjoint, we obtain
\[
 \Bigl|\frac{\mathrm d}{\mathrm du}\sum_{j=1}^mp(j)
            \tr\bigl(\mat D_j\,\mathcal H_{j,u}(\mat\rho_j)\bigr)\Bigr|
                          \le CsL_0^{-14}.
\]
Indeed, take the mean of the second identity in~\eqref{eq:drift} in each
$\mat\rho_j$ and sum with weights $p(j)$, omitting the degrees of
probability zero; the derivative is minus the limit of the averages of
this scalar over the inverse changes of basis.

Integrating up to $u=10L_0$, the total change is $o(s)$. At that time
the nonuniform weight in each degree is at most $ne^{-5L_0}$, since
$m\le n$, and its possible negative contribution is $o(s)$ because
$\|\mat D_j\|\le jL_0$ and by the bound on the mean degree. The uniform
mean is nonnegative by~\eqref{eq:elementary}. Multiplying by $l$ and
using $ls=2m$ proves the first half of~\eqref{eq:contradict}.

\subsection{The Upper Bound: Divisibility of Minors}\label{sec:minors}

We return to the initial density matrix $\mat\Omega$, before any factor
has been replaced. The mixing used the normalized sign matrix; clearing
its denominator gives an integral map, and we will bound how much of a
subspace of low slopes it can send to high slopes. A norm bound suffices
for part of the range of $\beta$, and for the remaining range we use
the divisibility of the minors of the integral map.

Work in the summand of~\eqref{eq:sector} that supports $\mat\Omega$.
Let $V$ be the member of the canonical filtration of $\Symm^s(E)$
through slope $-(1-\eta)ds/2$, and also its complex span, and let
$X=V^{\otimes k}$, with the empty factors understood. With the spectral
window $\mat Q_s$ of Lemma~\ref{lem:piece} we have
\begin{equation}\label{eq:source}
 \ln\dim V=s\bigl(R+o(d)\bigr),\qquad
 \mat D(X)\preceq-(1-\eta)dm\,\mat I/2,\qquad
 \|\mat Q\mat\Omega\mat Q\|\le e^{m(-R+o(d))},\quad \mat Q=\mat Q_s^{\otimes k}.
\end{equation}
Indeed, the window of Lemma~\ref{lem:piece} lies in $V$ and has mass at
least $1-e^{-gs}$; its norm bound gives the lower bound on the
dimension and the last inequality. For the upper bound on the
dimension, each slope of $V$ contributes at least $e^{v(1-\eta)ds}$ to
the trace of order $v$, which is at most $N_se^{sF}$ in total
by~\eqref{eq:max}; use $\ln N_s=sP+O(s)$ and $vd-F=\beta$. The
statement about $\mat D(X)$ follows from Theorem~\ref{thm:cy}. Also
$\tr((\mat I-\mat Q)\mat\Omega)\le ke^{-gs}$. Let $\mat P_+$ be the
spectral projection of $\mat D^{\rm tot}$ onto eigenvalues at least
$-cdm$, where $c=0.002$.

Take the quotient of $\Symm^m(E^{\oplus l})$ by the member of its
canonical filtration strictly below slope $-cdm$. Its quotient map is
$\mat P_+$, so $\mat B=\mat P_+\Gamma(\mat H)|_X$ is integral with
respect to lattice bases of $X$ and of this quotient. Dimensions and
operator norms refer to the complex spans.

It suffices to bound the rank of $\mat B$, because at the end of the
section we bound the mass that reaches these high slopes from the
window by $\rk(\mat B)\|\mat Q\mat\Omega\mat Q\|$: the rank counts the
available output directions and~\eqref{eq:source} bounds the mass per
direction under the normalized mixing.

Orthogonality of $\mat H/\sqrt l$ gives
\begin{equation}\label{eq:Bupper}
          \ln\|\mat B\|\le(m/2)\ln l=m\bigl(\beta/2+o(d)\bigr)\qquad(\mat B\ne\mat0).
\end{equation}
On the other hand, the geometric mean of the nonzero singular values of
$\mat B$ is the normalized determinant of the image divided by that of
the source modulo the kernel, so~\eqref{eq:flag} and~\eqref{eq:source}
give $\ln\|\mat B\|\ge m((1-\eta)/2-c)d$ if $\mat B\ne\mat0$. Consequently
$\mat B=\mat0$ when $\beta\le0.99d$, for all large $n$.

\subsubsection{A Moment Estimate}

Suppose from now on that $0.99d<\beta<1.01d$. We will improve the lower
bound on $\|\mat B\|$ whenever $\mat B$ has large rank. The extra gain
comes from a power of two dividing large minors, and to locate the
exceptional part where this power can be lost we need one Gaussian
moment estimate.

Let $\mat\sigma_V$ be the orthogonal projection onto $V$ divided by
$\dim V$. Write $\vct u_j(\vct y)=\vct y^{\otimes j}/\sqrt{j!}$ and
$f(\vct y)=\vct u_s(\vct y)^*\mat\sigma_V\vct u_s(\vct y)$ for a standard
complex normal vector $\vct y$ in $A$. With
$b_V=s^{-1}\ln(N_s/\dim V)=\beta+o(d)$ we claim that
\begin{equation}\label{eq:moment}
          \ln\|f\|_{L^k}\le sb_V\,\frac{\ln k}P+O(s)
                                   \le0.51\,s\beta+o(sd),
\end{equation}
where the last inequality uses $P\ge d+\beta-o(d)$ and
$\ln k=\beta+o(d)$.

To compute $\E f^k$, start with the scalar one in degree zero and
repeatedly transform the current positive matrix $\mat C$ in degree $q$
by
\[
   \mat C\longmapsto\mat T(\mat C\otimes\mat\sigma_V)\mat T^*,\qquad
   \mat T=\sqrt{\tbinom{q+s}s}\,\mat J_{q+s,q}^* .
\]
Pairing with $\vct u_{q+s}(\vct y)$ multiplies the previous function by
$f(\vct y)$, since $\mat T^*\vct u_{q+s}=\vct u_q\otimes\vct u_s$, and
$\E\,\vct u_j\vct u_j^*=\mat I_{H_j}$ by the monomial computation in
the proof of Lemma~\ref{lem:room}, so the final trace is $\E f^k$.

Normalize $\mat C$ to trace one at each step. The factor by which the
trace is multiplied equals
\begin{equation}\label{eq:swaptrace}
       \sum_{i=0}^{\min(q,s)}
          \binom qi\binom si\tr\bigl(\mat C^{[i]}\mat\sigma_V^{[i]}\bigr),
\end{equation}
where $[i]$ denotes the partial trace onto $i$ factors. Indeed
$\mat T^*\mat T$ is the symmetrization compressed to the two groups,
times the binomial coefficient; internal permutations act trivially, so
the sum runs over the choices of the $s$ positions of the second group,
and choosing $i$ positions on each side to exchange gives the displayed
multiplicity. For a representative exchanging $i$ pairs, trace out the
other factors and use $\tr(\mathrm{swap}(\mat X\otimes\mat Y))=\tr(\mat X\mat Y)$.

A partial trace of $\mat\sigma_V\preceq\mat I/\dim V$ satisfies
\[
 \|\mat\sigma_V^{[i]}\|\le\min(1,N_{s-i}/\dim V)
              \le\min\bigl(1,\exp(sb_V-iP+O(s))\bigr),
\]
where $\ln N_h=hP+O(s)$ for $0\le h\le s$ by factorial bounds and
$h\ln(s/h)\le s$ for $h>0$. Since $q\le ks$, we have
$\binom qi\binom si\le k^ie^{O(s)}$ by the same bounds. As
$0<\ln k<P$, the maximum of $i\ln k+\min(0,sb_V-iP)$ over real $i$ is
attained at $i=sb_V/P$, so the logarithm of the trace multiplier is at
most $sb_V(\ln k)/P+O(s)$, including the sum over $i$. Multiplying the
$k$ bounds and taking a $k$-th root proves~\eqref{eq:moment}.

\subsubsection{A Weighted Rank Estimate}

Let $Z_{IJ}=\ind_{\{I\subseteq J\}}$. Summing $(-2)^{|S|}$ over
$S\subseteq I\cap J$ gives the integral factorization
\[
         \mat H=\mat Z^\top\diag\bigl((-2)^{|I|}\bigr)\mat Z .
\]
On the summand indexed by the counts $\vct p$ in~\eqref{eq:sector}, the
middle factor acts in total degree $m$ as multiplication by
$(-2)^{w(\vct p)}$, where $w(\vct p)=\sum_I|I|p_I$. Let $\mat T_{\vct p}$ be
$\Gamma(\mat Z)|_X$ followed by the projection onto that summand, let
$r_{\vct p}=\rk\mat T_{\vct p}$, and let $A_{\vct p}=\tr e^{-2\mat D_{\vct p}}$. For $r_{\vct p}>0$ the
image of $\mat T_{\vct p}$ has squared normalized determinant at least
$r_{\vct p}/A_{\vct p}$ by~\eqref{eq:inverse}, while its source modulo the kernel has
squared normalized determinant at most $e^{-(1-\eta)dm}$
by~\eqref{eq:source}. The quadratic mean of the nonzero singular values
dominates their geometric mean, so
$r_{\vct p}\le e^{-(1-\eta)dm/2}\|\mat T_{\vct p}\|_2\sqrt{A_{\vct p}}$, which also holds
when $r_{\vct p}=0$. With $x=1/16$ and $\lambda=\log(1+x)<0.088$, the
Cauchy--Schwarz inequality gives
\begin{equation}\label{eq:weighted}
 \sum_{\vct p}x^{w(\vct p)}r_{\vct p}\le e^{-(1-\eta)dm/2}
 \Bigl(\sum_{\vct p}x^{w(\vct p)}\|\mat T_{\vct p}\|_2^2\Bigr)^{1/2}
 \Bigl(\sum_{\vct p}x^{w(\vct p)}A_{\vct p}\Bigr)^{1/2}.
\end{equation}

For the first sum, let $\widetilde Z_{IJ}=x^{|I|/2}Z_{IJ}$, so that the
sum equals $\|\Gamma(\widetilde{\mat Z})|_X\|_2^2$. For independent
standard complex normal vectors $\vct y_I$ in $A$ we have
\[
 \frac{\|\Gamma(\widetilde{\mat Z})|_X\|_2^2}{\dim X}
     =\E\prod_{J\ \text{a copy}}
                     f\Bigl(\sum_I\widetilde Z_{IJ}\vct y_I\Bigr).
\]
Indeed, compute the squared Hilbert--Schmidt norm by applying the
adjoint to $\vct u_m((\vct y_I)_I)$ and projecting to $X$, using
$\E\,\vct u_m\vct u_m^*=\mat I$. The adjoint substitutes the column
combinations, in the input summand $\vct u_m$ becomes the tensor product
of the $\vct u_s$ of the copies, since the normalization of the
placements gives $\sqrt{m!/(s!)^k}/\sqrt{m!}$, and projecting and
dividing by the dimension yields the formula. Each combination is
distributed as a standard vector scaled by the norm of a column of
$\widetilde{\mat Z}$, whose square is at most $(1+x)^{\log l}=l^\lambda$.
The expectation of the product is at most the product of the $L^k$
norms, by dividing each factor by its $L^k$ norm and bounding the
product by the arithmetic mean of the $k$-th powers, with zero factors
handled separately. By homogeneity, \eqref{eq:source}
and~\eqref{eq:moment},
\[
        \frac1m\ln\sum_{\vct p}x^{w(\vct p)}\|\mat T_{\vct p}\|_2^2
                \le R+(\lambda+0.51)\beta+o(d).
\]

For the second sum, recall that $z=v_*-v$, so that
$z=(v_*-\beta/d)/2<0.01$ by $\beta/d=2v-v_*$. By~\eqref{eq:max} at
order one and~\eqref{eq:parameters},
$\ln r_j(1,E)\le100jd\,z^2\le0.011\,j\beta$ for every degree
$j\le m\le a\le n$. The trace $A_{\vct p}$ factors over the labels, so the
multinomial theorem gives
\[
 \sum_{\vct p}x^{w(\vct p)}A_{\vct p}
 \le e^{0.011m\beta}\,\frac{(a+m)^m}{m!}
                   \Bigl(\sum_Ix^{|I|}\Bigr)^m
 \le\exp\bigl\{m\bigl(R+(\lambda+0.011)\beta+o(d)\bigr)\bigr\},
\]
using $N_j\le(a+m)^j/j!$, $\sum_Ix^{|I|}=l^\lambda$ and
$\ln(a/m)=P-\ln k=R+o(d)$. Substituting into~\eqref{eq:weighted} yields
\[
 \sum_{\vct p}x^{w(\vct p)}r_{\vct p}\le e^{m(R-0.14\beta)}
\]
for all large $n$, since $0.088+(0.51+0.011)/2-1/(2\cdot1.01)<-0.14$.

\subsubsection{Divisibility, and the Contradiction}

The summands with $w(\vct p)\le0.02m\beta/\ln2$ have weights at least
$e^{-0.08m\beta}$, so their ranks add up to at most
$e^{m(R-0.06\beta)}$. Use the factorization of $\mat H$ inside
$\mat B$. The part of $\mat B$ passing through these summands is
integral; let $r_0\le e^{m(R-0.06\beta)}$ be its rank. The rest is an
integral multiple of $Q_0=2^{\floor{0.02m\beta/\ln2}}$
by~\eqref{eq:sector}. Projecting to the target quotient preserves
integrality and divisibility and does not increase the rank.

Suppose that $r=\rk\mat B\ge e^{m(R-0.03\beta)}$. Then every
$r\times r$ minor of $\mat B$ in lattice bases is divisible by
$Q_0^{r-r_0}$, by multilinearity in the columns, since more than $r_0$
of the columns coming from the first part are dependent. Extend a basis
of the kernel of $\mat B$ and a basis of the primitive sublattice of the
target spanned by the image; the remaining square block has absolute
determinant equal to the index of the image in this sublattice. The
earlier lower bound on the normalized determinant of the image
therefore gains a factor $Q_0^{1-r_0/r}$. Since
$r_0/r\le e^{-0.03m\beta}$, inequality~\eqref{eq:Bupper} would give
\[
             \beta/2+o(d)\ge(1/2-c)d+0.02\beta ,
\]
which is impossible for $\beta\le1.01d$ and $c=0.002$. Hence
$\rk\mat B<e^{m(R-0.03\beta)}$.

For $0.99d<\beta<1.01d$ the squared Hilbert--Schmidt norm of
$\mat P_+\Gamma(\mat U)\mat Q\sqrt{\mat\Omega}$ is therefore at most
$\rk(\mat B)\|\mat Q\mat\Omega\mat Q\|\le e^{m(-0.03\beta+o(d))}$, by
contraction and~\eqref{eq:source}, and for $\beta\le0.99d$ it is zero.
The squared norm with $\mat I-\mat Q$ in place of $\mat Q$ is at most
$ke^{-gs}$. By the triangle inequality,
$\tr(\mat P_+\mat\Psi)=o(1/L_0)$, since $k\le n$ and $s$ eventually
exceeds every fixed power of $L_0$. Finally
$\|\mat D^{\rm tot}\|\le mL_0$ by~\eqref{eq:elementary}, so
$\tr(\mat D^{\rm tot}\mat\Psi)\le-cdm(1-o(1))+o(m)$, which is the
second half of~\eqref{eq:contradict}. The contradiction proves
\eqref{eq:target}, and with it Theorem~\ref{thm:volume}. \qed

\section{A Single-Degree Reduction, and Comparisons}\label{sec:comparison}

\subsection{An Elementary Reduction Above the Square Root}\label{sec:elementary}

For rational $1/2<\kappa<1$ there is a simpler lattice to use. It
requires Theorem~\ref{thm:cy} on tensor products, together with the
Dense Sublattice Lemma and the schedule of Section~\ref{sec:schedule},
but neither the polynomial test of Section~\ref{sec:project} nor the
determinant bound of Theorem~\ref{thm:volume}.

The lattice is the lattice of \emph{integral symmetric tensors} of
degree $t$. The $t$-th tensor power of a vector in the unit ball stays
in the unit ball, and the ambient dimension is $N_t=(\Theta(n/t))^t$
for $1\le t\le n$. The threshold of the search costs a factor
$\sqrt{N_t}$, while the tensor product theorem hands us the whole of
$\Dmin(L)^t$; once $t$ is large enough, the second beats the first.

\begin{definition}\label{def:spower}
For a lattice $L$ of rank $n$ and an integer $t\ge1$ let
\[
 S_t(L)=L^{\otimes t}\cap\Symm^t(\Span L)
\]
be the lattice of integral tensors of degree $t$ that are fixed by
every permutation of the $t$ factors, with the tensor metric.
\end{definition}

The following lemma records a basis, which is what makes the
construction effective.

\begin{lemma}\label{lem:sbasis}
Let $\vct b_1,\ldots,\vct b_n$ be a basis of $L$. For a multiset
$\vct\alpha$ of $t$ indices, write $\vct\alpha!$ for the product of the
factorials of its multiplicities, let $\alpha_1,\ldots,\alpha_t$ be a
listing of its elements, and let $\vct e_{\vct\alpha}$ be the sum of
the $t!/\vct\alpha!$ distinct basis tensors with this multiset. These
sums form a basis of $S_t(L)$, so $\rk S_t(L)=N_t=\binom{n+t-1}t$, and
\begin{equation}\label{eq:sgram}
 \langle\vct e_{\vct\alpha},\vct e_{\vct\beta}\rangle
      =\frac{t!}{\vct\alpha!\,\vct\beta!}\per\mat G[\vct\alpha;\vct\beta],
\end{equation}
where $\mat G[\vct\alpha;\vct\beta]$ is the $t\times t$ matrix with
entries $\langle\vct b_{\alpha_i},\vct b_{\beta_j}\rangle$ and $\per$
denotes the permanent. In particular the Gram matrix of $S_t(L)$ is
rational when that of $L$ is, and it can be computed in
$n^{O(t)}\poly(b,t)$ bit operations, hence in $n^{O(t)}\poly(b)$ for
$n\ge2$.
\end{lemma}
\begin{proof}
In the coordinates of the basis of $L$, a tensor in $L^{\otimes t}$
has integer coefficients on the basis tensors. The orbits of the
permutations of the factors are the classes of basis tensors with a
given multiset, so a symmetric integral tensor has one common integer
coefficient on each class. Hence the $\vct e_{\vct\alpha}$, which have
disjoint supports, generate $S_t(L)$ and are linearly independent.
Averaging the $t!$ permutations of a basis tensor $\vct b^{\vct\alpha}$
with multiset $\vct\alpha$ gives
$\mat P_t\vct b^{\vct\alpha}=(\vct\alpha!/t!)\vct e_{\vct\alpha}$, so
\[
 \langle\vct e_{\vct\alpha},\vct e_{\vct\beta}\rangle
 =\frac{t!}{\vct\alpha!}\frac{t!}{\vct\beta!}\langle\mat P_t\vct b^{\vct\alpha},\vct b^{\vct\beta}\rangle
 =\frac{t!}{\vct\alpha!\,\vct\beta!}\sum_\sigma\prod_{i=1}^t
   \langle\vct b_{\alpha_{\sigma(i)}},\vct b_{\beta_i}\rangle ,
\]
which is~\eqref{eq:sgram}. To compute the Gram matrix, group the
$n^{2t}$ ordered pairs of basis tensors by their two multisets, each
pair contributing one product of $t$ entries of the Gram matrix of
$L$. The $t$-th power of a common denominator clears all fractions,
and the sums have bit length $O(t(b+\log(n+2)))$.
\end{proof}

Completeness is immediate from the length of a pure power.

\begin{proposition}\label{prop:corecomplete}
If $\lambda_1(L)\le1$ then $\lambda_1(S_t(L))\le1$.
\end{proposition}
\begin{proof}
If $\vct0\ne\vct v\in L$ has $\|\vct v\|\le1$, then
$\vct v^{\otimes t}\in L^{\otimes t}$ is symmetric and nonzero, and
$\|\vct v^{\otimes t}\|=\|\vct v\|^t\le1$.
\end{proof}

Soundness is one line of arithmetic once the tensor product theorem is
available. Since every subgroup of $S_t(L)$ is a subgroup of
$L^{\otimes t}$, we have $\Dmin(S_t(L))\ge\Dmin(L^{\otimes t})$, and we
never need to know which subgroup of $S_t(L)$ attains the
minimum.\footnote{This is where working inside $L^{\otimes t}$ pays
off. The lattice $\Symm^t(L)=\sqrt{t!}\,\mat P_tL^{\otimes t}$ of
Section~\ref{sec:symmetric} has the same real span but is in general
not a subgroup of $L^{\otimes t}$; the extra factor $\sqrt{t!}$ in
\eqref{eq:factor} is what places the eliminated piece in
$t!\,\mat P_tL^{\otimes t}\le L^{\otimes t}$.}

\begin{proposition}\label{prop:coresound}
Fix $0<\kappa<1$ and put $z=n^{1-\kappa}$. Let $C>e^3$ be an absolute
constant and let $Cz^2\le t=o(n)$. If $\lambda_1(L)>n^\kappa$, then
for all sufficiently large $n$,
\begin{equation}\label{eq:coresound}
 \Dmin\bigl(S_t(L)\bigr)>\sqrt{N_t}\,e^t .
\end{equation}
\end{proposition}
\begin{proof}
Minkowski's theorem gives $\Dmin(L)\ge\lambda_1(L)/\sqrt n>\sqrt n/z$.
By Theorem~\ref{thm:cy} the smallest slope of $L^{\otimes t}$ is $t$
times the smallest slope of $L$, so $\Dmin(L^{\otimes t})=\Dmin(L)^t$,
and $\Dmin(S_t(L))\ge\Dmin(L)^t$ because $S_t(L)$ is a subgroup. With
$N_t\le(e(n+t-1)/t)^t$,
\[
 \frac{\Dmin(S_t(L))}{\sqrt{N_t}}
 \ \ge\ \frac{\Dmin(L)^t}{\sqrt{N_t}}
 \ >\ \left(\frac{\sqrt n/z}{\sqrt{e(n+t-1)/t}}\right)^{\!t}
 \ =\ \left(\frac{\sqrt t}{\sqrt e\,z\sqrt{1+(t-1)/n}}\right)^{\!t}.
\]
Since $t\ge Cz^2$ we have $\sqrt t\ge\sqrt C\,z$, and since $t=o(n)$ the
last square root tends to one, so the base is at least
$(1-o(1))\sqrt{C/e}>e$ for large $n$.
\end{proof}

We use the distinguisher and the schedule of
Section~\ref{sec:schedule}, with confidence parameter $P_0$, taking
$\beta=2(1-\kappa)$ and $D=16$, so that $t\ge24z^2$ with
$z=n^{1-\kappa}$. A trial at security parameter $M$ builds $S_t(L)$ by
Lemma~\ref{lem:sbasis}, which has rank $R=N_t$, runs the procedure of
Lemma~\ref{lem:dense} on it $P_0$ times independently, and accepts if
some run returns a nonzero primitive sublattice $U$ with
$\det U\le\Gamma(R)^{\rk U}$.

\begin{theorem}\label{thm:elementary}
Fix a rational $1/2<\kappa<1$. Suppose that the scheme of
Section~\ref{sec:pke} has a successful adversary, or that there is a
successful uniform distinguisher for its decision distributions. Then
there is a classical randomized algorithm for $\GapAt{n^\kappa}$ which,
on a rational Gram matrix of rank $n$ and bit length $b$ and a positive
unary confidence parameter $P_0$, halts within
\[
 2^{O_{B,\kappa}(n^{2(1-\kappa)}(\ln n)^2)}\poly(b,P_0)
\]
bit operations on every execution, never accepts a $\no$ instance, and
for infinitely many powers of two $x$ accepts every $\yes$ instance of
rank in $[x,2x]$ with probability at least $1-2^{-P_0}$. In particular,
the scheme is secure if $\GapAt{n^\kappa}$ is hard for time
$2^{n^{2(1-\kappa)}(\ln n)^3}$.
\end{theorem}
\begin{proof}
Suppose first that $\lambda_1(L)>n^\kappa$. The degree satisfies
$t\ge Cz^2$ with $C=24>e^3$ for all parameters tried, and $t=o(n)$
since $2(1-\kappa)<1$. A nonzero return $U$ would have
$\Delta(U)\ge\Dmin(S_t(L))>\sqrt R\,e^t\ge\Gamma(R)\ge\Gamma(\rk U)$ by
Proposition~\ref{prop:coresound} and~\eqref{eq:coregamma}, so the
check fails. This holds on every execution and at every parameter,
whether or not $M$ is good and whether or not the estimates inside the
procedure were accurate, because the check is an exact comparison of
integers.

Suppose next that $\lambda_1(L)\le1$. By
Proposition~\ref{prop:corecomplete} the input to the procedure has a
nonzero vector of length at most one, so at a sufficiently large good
$M$ each of the $P_0$ runs returns a sublattice passing the check with
probability at least $9/10$, by Lemma~\ref{lem:dense}, and all runs
fail with probability at most $10^{-P_0}\le2^{-P_0}$.

The construction costs $n^{O(t)}\poly(b)$ by Lemma~\ref{lem:sbasis},
and the cost and interval computations of Section~\ref{sec:schedule}
apply with $\beta=2(1-\kappa)$.
\end{proof}

At $\kappa=1/2+\varepsilon$ the degree is of order $n^{1-2\varepsilon}$
and the running time is $2^{\tilde O(n^{1-2\varepsilon})}\poly(b)$,
which is subexponential in the rank up to the factor $\poly(b)$ for
fixed rational $0<\varepsilon<1/2$, but the exponent tends to one
as $\varepsilon\to0$. In the estimate leading to~\eqref{eq:coresound}
the gain per tensor factor is of order $\sqrt t/z$, so this argument
needs degree at least of order $z^2$. The polynomial test of
Section~\ref{sec:project} replaces this comparison and reaches every
rational $\kappa\in(0,1)$ at degree of order $n^{1-2\kappa/5}$, and
Theorem~\ref{thm:volume} brings the degree down to $n^{1-\kappa}$ up to
logarithms; see Figure~\ref{fig:ladder}.

\subsection{Comparison of the Three Reductions}\label{sec:ladder}

Theorems~\ref{thm:elementary}, \ref{thm:allgaps} and~\ref{thm:main}
are three complete reductions. Theorem~\ref{thm:elementary} lifts to
$S_t(L)$ and compares one determinant with the bound of
Theorem~\ref{thm:cy}; it needs $\kappa>1/2$. Theorem~\ref{thm:allgaps}
lifts to the Veronese lattice and checks only the image under
$\mat\pi_S$; its soundness uses the lower bound of
Proposition~\ref{prop:margin} and Minkowski's theorem. Keeping several
degrees is what makes the small polynomial of Lemma~\ref{lem:unipoly}
available: a one-variable test $f(u)=cu^t$ with integer values and
$c\ne0$ has $|c|\ge1$, hence $B_R(f)\ge R^t$, whereas the binomial basis
gives a lattice of rank $t$ whose determinant we can write down. One
integer coefficient multiplies the whole tuple, so the test applies to
the image. Theorem~\ref{thm:main} lowers the degree exponent from
$1-2\kappa/5$ to $1-\kappa$, which at $\kappa=1/2$ is the difference
between $2^{\tilde O(n^{4/5})}$ and $2^{\tilde O(n^{1/2})}$; this uses
the search at the answer's own rank and the determinant bound of
Theorem~\ref{thm:volume}.

\subsection{The Search Applied to the Input Lattice}\label{sec:direct}

Section~\ref{sec:dense} adapts the metric changes of~\cite{Paper04}. Our
experiment uses integral evaluations on the noise coordinate, mixes the
other columns by an invertible matrix, and takes the product of two
centered outcomes, and we derived its properties directly from the
decision distributions of Section~\ref{sec:pke}. To see what the
Veronese lattice contributes, we record what the same search gives when
applied to the input lattice itself. Here the uncapped Gaussian
specifies an ideal key distribution, and the reduction only needs a
distinguisher for keys and ciphertexts.

\begin{theorem}[{\cite[Corollary 1.4(a), Definition 8.1
and Lemma 8.2(a)]{Paper04}}, Gram matrix version]\label{thm:prior}
Fix $c\ge1$ and an integer $k\ge1$. For $n\ge4$ put $\ell=\ceil{\log n}$
and take the subset-sum scheme of Section~\ref{sec:pke} with
\[
    M=kn,\qquad q=2^n,\qquad m=(kn+3)n,\qquad
    \sigma_0=\frac1{8\ell\sqrt{2\pi m}} ,
\]
and with ideal errors obtained by rounding $N(0,q^2\sigma_0^2)$ without
a cap. Then the decryption error for each bit is at most
$2e^{-\pi\ell^2}$ for all large $n$. If a probabilistic polynomial-time
distinguisher of a public key and one ciphertext has acceptance
probabilities differing by at least $n^{-c}$ between the two bits for
infinitely many $n$, then a classical randomized polynomial-time
algorithm solves
\[
                       \GapAt{Cn^{1+1/k}(\ln n)^{1+2/k}}
\]
on rank-$n$ rational Gram matrices with a rational length threshold, at
every sufficiently large such $n$, with probability at least $2/3$ on
each promised input. Here $C$ depends only on $c$ and $k$.
\end{theorem}
A proof is given in Appendix~\ref{app:prior}.

The two uses of Theorem~\ref{thm:search} differ in what is done with a
large answer. Here Minkowski's theorem costs a factor $\sqrt n$. In
Proposition~\ref{prop:separation}, the same possibility of a large rank
forces many directions into degrees where~\eqref{eq:factor} applies.
The price is a much larger LWE dimension.

\subsection{Reductions with LWE Dimension Equal to the Rank}

\begin{theorem}[{\cite[Definitions 2.12, 2.18 and Theorem 5.3]{ABB}},
stated parameters and time]\label{thm:abb}
Let $q>2$ and $m'$ be integers with $n\log q<m'\le\poly(n)$, and let
$0<\alpha<1$. Suppose that
\[
 10\sqrt n/\alpha\le\gamma\le n/(10\alpha),\qquad
 q\ge(n/(\alpha\gamma))^{(\alpha\gamma)^2/n}.
\]
There is a classical reduction from $\GapAt{\gamma}$ on rational bases in
$\Q^n$ to decision LWE in dimension $n$ with $m'$ rows, a uniform
shared secret, and independent integer errors with weights
$e^{-\pi z^2/(\alpha q)^2}$. Its stated running time is
$2^{O(n^2/(\alpha\gamma)^2)}\poly(n)$, with polynomial input costs
understood.
\end{theorem}

The lower bound on $\gamma$ in Theorem~\ref{thm:abb} excludes factors
$\sqrt n$ and below for every allowed $\alpha$, and for the stated time
bound to have a sublinear exponent one needs
$\alpha\gamma/\sqrt n\to\infty$. In our reduction at factor $\sqrt n$
the LWE dimension is $M=2^{n^{1/2+o(1)}}$, by the range of trials in
Section~\ref{sec:intervals}.

\subsection{Two Other Routes to Smaller Factors}

\begin{theorem}[{\cite[Section 1.2, consequence of Theorem 1]{JC}},
as stated by the authors]\label{thm:jc}
Fix $c>0$. If $\gamma/\sqrt{n(\ln n)^{c+1}}\to\infty$, then
CPA-secure public-key encryption follows if no quantum algorithm
solves worst-case $\GapAt{\gamma}$ in time $2^{o(n)}$.
\end{theorem}
This is the consequence stated by Ji and Chen after their Theorem~1(iii),
under their conventions; for example $\gamma=\sqrt n(\ln n)^2$ satisfies
the displayed condition with $c=1$. The hypothesis concerns quantum
algorithms, and it includes running times such as $2^{n/\ln n}$, which
exceed the rank-dependent part of the time bound in
Corollary~\ref{cor:budget} for every fixed $\delta>0$. We do not use
this composition, nor do we identify its success quantifiers with
ours.

\begin{theorem}[{\cite[Definition 4.6 and Theorem 4.8]{BGPS}},
specialization]\label{thm:rot}
For a sufficiently large absolute constant $C$, classical public-key
encryption follows from the randomized polynomial-time hardness of the
following problem on real bases, under the conventions
of~\cite[Section 2.6]{BGPS}: given a basis of $\R^n$ consisting of vectors of
length at most $n^2$, distinguish an orthogonal image of $\Z^n$ from a
lattice whose dual minimum exceeds $C\sqrt{n/\ln n}$.
\end{theorem}
The specialization uses the authors' basis bound $\rho=n^2$ and error
parameter $2^{-\sqrt n}$. Since the dual of $\Lat(\mat O)$ is
$\Lat(\mat O)$ for orthogonal $\mat O$, after dualizing the $\yes$ promise
specifies a whole lattice up to isometry, whereas our $\yes$ promise
asks only for one short nonzero vector.

\subsection{Composition with NP-Hardness}\label{sec:np}

The output rank of the construction of~\cite{HS} is already too large
for our reduction to run in subexponential time in the formula length.
We show this by counting coordinates. The obstruction applies even if we
grant the desired factor and success at every output rank. A $3$-CNF
formula is a conjunction of clauses, each a disjunction of at most
three Boolean variables or their negations.

\begin{theorem}[{Rank of the NP-hardness construction~\cite[Sections
3.1--3.2, 4.1--4.2, 5 and 6.1--6.3]{HS}}]\label{thm:hs}
On a $3$-CNF formula of bit length $s$ with no empty clause, consider
the branch of the construction that builds the Euclidean basis from
the final tables. Let $b_*$ be the least integer at least two with
$b_*^{b_*}\ge s+2$, and let $p>b_*^{48}$ be the evaluation prime. The
construction outputs a square integer basis and a positive integer
length threshold, and its rank satisfies
\[
                    n\ge p^{3b_*}>(s+2)^{144}.
\]
\end{theorem}
A proof is given in Appendix~\ref{app:hs}. The restriction to this
branch matters, since empty clauses and a bounded initial range are
handled by fixed rank-one outputs~\cite[Section 6.3]{HS}. The same
growth of the number of tables for the padded construction was noted
in the application to codes in~\cite[Section 8.3]{HS}.

Write $\mat B$ for the output basis in row notation and $r_0$ for its length threshold.
By Theorem~\ref{thm:hs}, $(\mat B\mat B^\top,r_0^2)$ is a rational input
of the same rank with the same length comparisons. Grant the promise at
factor $n^{1/2-\varepsilon}$ for a fixed rational $0<\varepsilon<1/2$
and apply our reduction with $\kappa=1/2-\varepsilon$ and $\rho=1$.
Then \eqref{eq:valid} gives $t\ge n^{1/2+\varepsilon}$ and
$n/t\ge n^\alpha$ for a fixed $0<\alpha<1/2-\varepsilon$, so a single
trial writes down at least $\binom{n+t}t-1\ge(n/t)^t-1$ coordinates.
Already this number exceeds $2^s$ for large $s$, because
$t\log(n/t)\ge\alpha n^{1/2+\varepsilon}\log n>s+1$. More generally, using
only $n\le s^u$ in~\eqref{eq:maincost} at $\rho=1$ would require
$u(1/2+\varepsilon)<1$ to give a sublinear power of $s$. The question of
which ranks are covered, discussed in Remark~\ref{rem:intervals}, is a
separate matter.

Thus this composition does not establish security from
$\mathsf{NP}\not\subseteq\mathsf{BPTIME}(2^{s^{1-\delta}})$ alone,
where for fixed $0<\delta<1$ this assumption says that some language
with polynomial-length certificates verifiable in polynomial time has
no randomized algorithm running in time $O(2^{s^{1-\delta}})$ with
error at most $1/3$ on each input of length $s$.

\clearpage
\begingroup
\small
\let\plainbibitem\bibitem
\renewcommand{\bibitem}[2][]{%
  \ifstrequal{#2}{HS}{\plainbibitem[HS26]{#2}}{%
    \ifstrequal{#2}{HSCSP}{\plainbibitem[HS26-EC]{#2}}{\plainbibitem[#1]{#2}}}}
\phantomsection
\addcontentsline{toc}{section}{References}
\raggedright
\bibliographystyle{alpha}
\bibliography{refs}

@inproceedings{ABB,
  author = {Divesh Aggarwal and Huck Bennett and Zvika Brakerski and Alexander Golovnev and Rajendra Kumar and Zeyong Li and Spencer Peters and Noah Stephens-Davidowitz and Vinod Vaikuntanathan},
  title = {{Lattice Problems Beyond Polynomial Time}},
  booktitle = {Proceedings of STOC},
  year = {2023},
  note = {Numbering from \href{https://arxiv.org/html/2211.11693v1}{arXiv:2211.11693v1}}
}

@inproceedings{ABW,
  author = {Benny Applebaum and Boaz Barak and Avi Wigderson},
  title = {{Public-Key Cryptography from Different Assumptions}},
  booktitle = {Proceedings of STOC}, year = {2010},
  note = {\href{https://www.math.ias.edu/files/ABW10_STOC.pdf}{Extended abstract}}
}

@inproceedings{AD,
  author = {Mikl{\'o}s Ajtai and Cynthia Dwork},
  title = {{A Public-Key Cryptosystem with Worst-Case/Average-Case Equivalence}},
  booktitle = {Proceedings of STOC},
  year = {1997},
  note = {\href{https://eccc.weizmann.ac.il/report/1996/065/}{ECCC TR96-065}}
}

@inproceedings{AGGM,
  author = {Adi Akavia and Oded Goldreich and Shafi Goldwasser and Dana Moshkovitz},
  title = {{On Basing One-Way Functions on {NP}-Hardness}},
  booktitle = {Proceedings of STOC}, pages = {701--710}, year = {2006},
  doi = {10.1145/1132516.1132614},
  note = {\href{https://people.csail.mit.edu/akavia/2006-stocAGGM.pdf}{Extended abstract}}
}

@inproceedings{Ajt,
  author = {Mikl{\'o}s Ajtai},
  title = {{Generating Hard Instances of Lattice Problems}},
  booktitle = {Proceedings of STOC},
  year = {1996},
  note = {\href{https://eccc.weizmann.ac.il/eccc-reports/1996/TR96-007/}{ECCC TR96-007}}
}

@article{AR,
  author = {Dorit Aharonov and Oded Regev},
  title = {{Lattice Problems in {NP} $\cap$ {coNP}}},
  journal = {Journal of the ACM},
  volume = {52}, number = {5}, pages = {749--765}, year = {2005},
  doi = {10.1145/1089023.1089025},
  note = {\href{https://doi.org/10.1145/1089023.1089025}{doi:10.1145/1089023.1089025}}
}

@misc{BB,
  author = {K{\'a}roly J. B{\"o}r{\"o}czky and Keith M. Ball},
  title = {{Stability of the Pr{\'e}kopa--Leindler Inequality}},
  howpublished = {\href{https://arxiv.org/abs/0909.3738v1}{arXiv:0909.3738v1}},
  month = sep, year = {2009}
}

@article{BC,
  author = {Jean-Beno{\^\i}t Bost and Huayi Chen},
  title = {{Concerning the Semistability of Tensor Products in Arakelov Geometry}},
  journal = {Journal de Math{\'e}matiques Pures et Appliqu{\'e}es},
  volume = {99}, number = {4}, pages = {436--488}, year = {2013},
  doi = {10.1016/j.matpur.2012.09.009},
  note = {Numbering from \href{https://arxiv.org/abs/1203.0216v1}{arXiv:1203.0216v1}}
}

@misc{BGPS,
  author = {Huck Bennett and Atul Ganju and Pura Peetathawatchai and Noah Stephens-Davidowitz},
  title = {{Just How Hard Are Rotations of $\mathbb{Z}^n$? Algorithms and Cryptography with the Simplest Lattice}},
  howpublished = {\href{https://opencryptology.org/2021/1548/versions/20230320T095301Z.pdf}{Cryptology ePrint Archive, Report 2021/1548}},
  note = {Version of October 2, 2022},
  year = {2022}
}

@inproceedings{BLPRS,
  author = {Zvika Brakerski and Adeline Langlois and Chris Peikert and Oded Regev and Damien Stehl{\'e}},
  title = {{Classical Hardness of Learning with Errors}},
  booktitle = {Proceedings of STOC},
  year = {2013},
  note = {\href{https://arxiv.org/abs/1306.0281}{arXiv:1306.0281}}
}

@misc{BM,
  author = {Salman Beigi and Hami Mehrabi},
  title = {{Towards Optimal Convergence Rates for the Quantum Central Limit Theorem}},
  howpublished = {\href{https://arxiv.org/html/2310.09812v2}{arXiv:2310.09812v2}},
  month = jan, year = {2025}
}

@article{Bon,
  author = {Aline Bonami},
  title = {{\'Etude des coefficients de Fourier des fonctions de $L^p(G)$}},
  journal = {Annales de l'Institut Fourier}, volume = {20}, number = {2},
  pages = {335--402}, year = {1970}, doi = {10.5802/aif.357},
  note = {\href{https://doi.org/10.5802/aif.357}{doi:10.5802/aif.357}}
}

@article{CC,
  author = {Paul-Jean Cahen and Jean-Luc Chabert},
  title = {{What You Should Know About Integer-Valued Polynomials}},
  journal = {The American Mathematical Monthly},
  volume = {123}, number = {4}, pages = {311--337}, year = {2016},
  doi = {10.4169/amer.math.monthly.123.4.311},
  note = {\href{https://doi.org/10.4169/amer.math.monthly.123.4.311}{doi:10.4169/amer.math.monthly.123.4.311}}
}

@misc{CY,
  author = {Huayi Chen and Yijun Yuan},
  title = {{On the Tensor Product of Semistable Hermitian Adelic Vector Bundles over an Adelic Curve}},
  howpublished = {\href{https://arxiv.org/html/2611.28474v1}{arXiv:2611.28474v1}},
  month = nov, year = {2026}
}

@article{DH,
  author = {Whitfield Diffie and Martin E. Hellman},
  title = {{New Directions in Cryptography}},
  journal = {IEEE Transactions on Information Theory},
  volume = {22}, number = {6}, pages = {644--654}, year = {1976},
  doi = {10.1109/TIT.1976.1055638},
  note = {\href{https://doi.org/10.1109/TIT.1976.1055638}{doi:10.1109/TIT.1976.1055638}}
}

@inproceedings{DR,
  author = {Daniel Dadush and Oded Regev},
  title = {{Towards Strong Reverse {Minkowski}-Type Inequalities for Lattices}},
  booktitle = {Proceedings of FOCS}, pages = {447--456}, year = {2016},
  doi = {10.1109/FOCS.2016.55},
  note = {\href{https://arxiv.org/abs/1606.06913}{arXiv:1606.06913}}
}

@inproceedings{GHJS,
  author = {Riddhi Ghosal and Isaac M. Hair and Aayush Jain and Amit Sahai},
  title = {{Using the Planted Clique Conjecture for Cryptography: Public-Key Encryption from Planted Clique and Noisy $k$-\textsf{LIN} over Expanders}},
  booktitle = {Proceedings of STOC}, pages = {1921--1932}, year = {2025},
  doi = {10.1145/3717823.3718306},
  note = {\href{https://opencryptology.org/2025/1501/versions/20260428T172000Z.pdf}{Full version}}
}

@article{GM,
  author = {Shafi Goldwasser and Silvio Micali},
  title = {{Probabilistic Encryption}},
  journal = {Journal of Computer and System Sciences},
  volume = {28}, number = {2}, pages = {270--299}, year = {1984},
  doi = {10.1016/0022-0000(84)90070-9},
  note = {\href{https://doi.org/10.1016/0022-0000(84)90070-9}{doi:10.1016/0022-0000(84)90070-9}}
}

@inproceedings{GPV,
  author = {Craig Gentry and Chris Peikert and Vinod Vaikuntanathan},
  title = {{Trapdoors for Hard Lattices and New Cryptographic Constructions}},
  booktitle = {Proceedings of STOC}, pages = {197--206}, year = {2008},
  doi = {10.1145/1374376.1374407},
  note = {Numbering from the \href{https://web.eecs.umich.edu/~cpeikert/pubs/trap_lattice.pdf}{full version}}
}

@article{GR,
  author = {{\'E}ric Gaudron and Ga{\"e}l R{\'e}mond},
  title = {{Minima, pentes et alg{\`e}bre tensorielle}},
  journal = {Israel Journal of Mathematics},
  volume = {195}, pages = {565--591}, year = {2013},
  doi = {10.1007/s11856-012-0109-x},
  note = {\href{https://lmbp.uca.fr/~gaudron/art10.pdf}{Authors' copy}}
}

@article{Gra,
  author = {Daniel R. Grayson},
  title = {{Reduction Theory Using Semistability}},
  journal = {Commentarii Mathematici Helvetici}, volume = {59},
  pages = {600--634}, year = {1984}, doi = {10.1007/BF02566369},
  note = {\href{https://www.graysonfamily.org/dan/Papers/ReductionTheoryI.pdf}{Author's copy}}
}

@misc{HPV,
  author = {Manfred Hartl and Teimuraz Pirashvili and Christine Vespa},
  title = {{Polynomial Functors from Algebras over a Set-Operad and Non-Linear Mackey Functors}},
  howpublished = {\href{https://arxiv.org/pdf/1209.1607v2}{arXiv:1209.1607v2}},
  month = sep, year = {2012}
}

@article{HR,
  author = {Ishay Haviv and Oded Regev},
  title = {{Tensor-based Hardness of the Shortest Vector Problem to within Almost Polynomial Factors}},
  journal = {Theory of Computing},
  volume = {8}, number = {23}, pages = {513--531}, year = {2012},
  doi = {10.4086/toc.2012.v008a023},
  note = {\href{https://doi.org/10.4086/toc.2012.v008a023}{doi:10.4086/toc.2012.v008a023}}
}

@misc{HS,
  author = {Isaac M. Hair and Amit Sahai},
  title = {{Resolving the Hardness of Approximation Factor for the Euclidean Shortest Vector Problem and More}},
  howpublished = {\href{https://arxiv.org/html/2612.12869v1}{arXiv:2612.12869v1}},
  month = dec, year = {2026}
}

@misc{HSCSP,
  author = {Isaac M. Hair and Amit Sahai},
  title = {{Expanding Codes with Polynomial Stretch}},
  howpublished = {\href{https://arxiv.org/html/2604.10479v3}{arXiv:2604.10479v3}},
  month = nov, year = {2026}
}

@inproceedings{ILL,
  author = {Russell Impagliazzo and Leonid A. Levin and Michael Luby},
  title = {{Pseudo-random Generation from One-Way Functions}},
  booktitle = {Proceedings of STOC}, pages = {12--24}, year = {1989},
  doi = {10.1145/73007.73009},
  note = {\href{https://doi.org/10.1145/73007.73009}{Extended abstract}}
}

@article{Iss,
  author = {L. Isserlis},
  title = {{On a Formula for the Product-Moment Coefficient of Any Order of a Normal Frequency Distribution in Any Number of Variables}},
  journal = {Biometrika},
  year = {1918}, volume = {12}, number = {1--2}, pages = {134--139},
  doi = {10.1093/biomet/12.1-2.134},
  note = {\href{https://doi.org/10.1093/biomet/12.1-2.134}{doi:10.1093/biomet/12.1-2.134}}
}

@inproceedings{IZ,
  author = {Russell Impagliazzo and David Zuckerman},
  title = {{How to Recycle Random Bits}},
  booktitle = {Proceedings of FOCS}, pages = {248--253}, year = {1989},
  doi = {10.1109/SFCS.1989.63486},
  note = {\href{https://doi.org/10.1109/SFCS.1989.63486}{doi:10.1109/SFCS.1989.63486}}
}

@misc{JC,
  author = {Liheng Ji and Yilei Chen},
  title = {{Public-Key Encryption and Injective Trapdoor Functions from {LWE} with Large Noise Rate}},
  howpublished = {\href{https://www.sacworkshop.org/SAC25/preproceedings/sac2025-2-paper2.pdf}{SAC 2025 preproceedings}},
  year = {2025},
  note = {Section~1.2, pp.~2--3}
}

@article{Khot,
  author = {Subhash Khot},
  title = {{Hardness of Approximating the Shortest Vector Problem in Lattices}},
  journal = {Journal of the ACM},
  volume = {52}, number = {5}, pages = {789--808}, year = {2005},
  doi = {10.1145/1089023.1089027},
  note = {\href{https://doi.org/10.1145/1089023.1089027}{doi:10.1145/1089023.1089027}}
}

@inproceedings{Kle,
  author = {Philip N. Klein},
  title = {{Finding the Closest Lattice Vector When It's Unusually Close}},
  booktitle = {Proceedings of SODA}, pages = {937--941}, year = {2000}
}

@article{Lei,
  author = {L{\'a}szl{\'o} Leindler},
  title = {{On a Certain Converse of H{\"o}lder's Inequality. II}},
  journal = {Acta Scientiarum Mathematicarum (Szeged)}, volume = {33},
  pages = {217--223}, year = {1972}
}

@article{LLL,
  author = {Arjen K. Lenstra and Lenstra, Jr., Hendrik W. and L{\'a}szl{\'o} Lov{\'a}sz},
  title = {{Factoring Polynomials with Rational Coefficients}},
  journal = {Mathematische Annalen},
  volume = {261}, pages = {515--534}, year = {1982},
  doi = {10.1007/BF01457454},
  note = {\href{https://doi.org/10.1007/BF01457454}{Section~1}}
}

@inproceedings{LM,
  author = {Vadim Lyubashevsky and Daniele Micciancio},
  title = {{On Bounded Distance Decoding, Unique Shortest Vectors, and the Minimum Distance Problem}},
  booktitle = {Proceedings of CRYPTO}, pages = {577--594}, year = {2009},
  note = {\href{https://cseweb.ucsd.edu/~daniele/papers/uSVP-BDD.pdf}{Full version}}
}

@misc{LRR,
  author = {Brayden Letwin and Victor Reis and Thomas Rothvoss},
  title = {{Strongly Log-Concave Measures and Lattices}},
  howpublished = {\href{https://arxiv.org/html/2610.29238v1}{arXiv:2610.29238v1}},
  month = oct, year = {2026}
}

@article{MR,
  author = {Daniele Micciancio and Oded Regev},
  title = {{Worst-Case to Average-Case Reductions Based on Gaussian Measures}},
  journal = {SIAM Journal on Computing},
  volume = {37}, number = {1}, pages = {267--302}, year = {2007},
  doi = {10.1137/S0097539705447360},
  note = {\href{https://doi.org/10.1137/S0097539705447360}{doi:10.1137/S0097539705447360}}
}

@article{Nel,
  author = {Edward Nelson},
  title = {{The Free Markoff Field}},
  journal = {Journal of Functional Analysis}, volume = {12}, number = {2},
  pages = {211--227}, year = {1973}, doi = {10.1016/0022-1236(73)90025-6},
  note = {\href{https://doi.org/10.1016/0022-1236(73)90025-6}{doi:10.1016/0022-1236(73)90025-6}}
}

@misc{Note71,
  author = {{Claude}},
  title = {{Public-Key Encryption from Worst-Case Lattice Decoding with a Sublinear Gap}},
  howpublished = {\href{https://github.com/anthropics/crypto-notes/blob/a9d52cd52f439085d5bcb306a8c318cd258878e9/notes/000071-pke-from-sublinear-gap-bdd/pke-from-sublinear-gap-bdd.pdf}{Anthropic, Crypto Notes, Note~71}},
  month = dec, year = {2026}
}

@misc{Note75,
  author = {{Claude}},
  title = {{Public Keys from Worst-Case Circuit Minimization}},
  howpublished = {\href{https://github.com/anthropics/crypto-notes/blob/a9d52cd52f439085d5bcb306a8c318cd258878e9/notes/000075-pke-from-worst-case-mcsp/README.md}{Anthropic, Crypto Notes, Note~75}},
  month = dec, year = {2026}
}

@misc{Note79,
  author = {{Claude}},
  title = {{A One-Way Function from Worst-Case Max-Cut}},
  howpublished = {\href{https://github.com/anthropics/crypto-notes/blob/a9d52cd52f439085d5bcb306a8c318cd258878e9/notes/000079-owf-from-worst-case-max-cut/README.md}{Anthropic, Crypto Notes, Note~79}},
  month = dec, year = {2026}
}

@misc{Paper04,
  author = {{Anthropic}},
  title = {{Public-Key Encryption from {GapSVP} within $\widetilde{O}(n)$, Classically: An Adaptive Reduction to Decision {LWE} in Dimension $kn$ with Exponential Modulus}},
  howpublished = {\href{https://github.com/anthropics/formal-math/blob/487d55985d80f85f6b749248c513ec43eae38336/lattices/papers/04-pke-from-gapsvp-classical.pdf}{Formal Math, Lattices, Paper~04}},
  month = nov, year = {2026}
}

@article{Passi,
  author = {I. B. S. Passi},
  title = {{Polynomial Maps on Groups}},
  journal = {Journal of Algebra},
  volume = {9}, pages = {121--151}, year = {1968},
  doi = {10.1016/0021-8693(68)90017-3},
  note = {\href{https://doi.org/10.1016/0021-8693(68)90017-3}{doi:10.1016/0021-8693(68)90017-3}}
}

@inproceedings{Pei,
  author = {Chris Peikert},
  title = {{Public-Key Cryptosystems from the Worst-Case Shortest Vector Problem}},
  booktitle = {Proceedings of STOC},
  year = {2009}, doi = {10.1145/1536414.1536461},
  note = {\href{https://doi.org/10.1145/1536414.1536461}{Extended abstract}}
}

@article{Pre,
  author = {Andr{\'a}s Pr{\'e}kopa},
  title = {{On Logarithmic Concave Measures and Functions}},
  journal = {Acta Scientiarum Mathematicarum (Szeged)}, volume = {34},
  pages = {335--343}, year = {1973}
}

@article{Pre71,
  author = {Andr{\'a}s Pr{\'e}kopa},
  title = {{Logarithmic Concave Measures with Application to Stochastic Programming}},
  journal = {Acta Scientiarum Mathematicarum (Szeged)}, volume = {32},
  pages = {301--316}, year = {1971}
}

@article{Reg,
  author = {Oded Regev},
  title = {{On Lattices, Learning with Errors, Random Linear Codes, and Cryptography}},
  journal = {Journal of the ACM},
  volume = {56}, number = {6}, year = {2009},
  note = {Article~34. Numbering from \href{https://arxiv.org/html/2401.03703v1}{arXiv:2401.03703v1}}
}

@misc{RM,
  author = {Oded Regev and Noah Stephens-Davidowitz},
  title = {{A Reverse Minkowski Theorem}},
  howpublished = {\href{https://arxiv.org/abs/1611.05979}{arXiv:1611.05979}},
  year = {2016}
}

@misc{RSD,
  author = {Oded Regev and Noah Stephens-Davidowitz},
  title = {{An Inequality for Gaussians on Lattices}},
  howpublished = {\href{https://arxiv.org/html/1502.04796v3}{arXiv:1502.04796v3}},
  month = dec, year = {2016}
}

@article{Stu,
  author = {Ulrich Stuhler},
  title = {{Eine Bemerkung zur Reduktionstheorie quadratischer Formen}},
  journal = {Archiv der Mathematik}, volume = {27}, pages = {604--610},
  year = {1976}, doi = {10.1007/BF01224726},
  note = {\href{https://doi.org/10.1007/BF01224726}{doi:10.1007/BF01224726}}
}

@article{Wer,
  author = {R. F. Werner},
  title = {{Optimal Cloning of Pure States}},
  journal = {Physical Review A},
  volume = {58}, number = {3}, pages = {1827--1832}, year = {1998},
  doi = {10.1103/PhysRevA.58.1827},
  note = {Numbering from \href{https://arxiv.org/abs/quant-ph/9804001v1}{arXiv:quant-ph/9804001v1}}
}
\endgroup

\clearpage
\appendix
\section{Supporting Proofs}\label{app:support}

\subsection{Counting Short Vectors by Gaussian Averaging}\label{app:gaussian}

We prove Theorem~\ref{thm:lrr}. The idea of Letwin, Reis and Rothvoss
is to ask two things of a random vector $\vct X$. Its residue modulo
$Y^*$ should be uniform, so that the characters
$\chi_{\vct v}(\vct x)=e^{2\pi\ii\langle\vct v,\vct x\rangle}$, $\vct v\in Y$,
are orthogonal, and its one-dimensional marginals should be
concentrated, so that a low-degree Taylor polynomial approximates each
character of small frequency. The number of such characters is then
bounded by the dimension of a space of polynomials.

\subsubsection{Two Gaussian Facts}

\begin{theorem}[{Regev and Stephens-Davidowitz~\cite[Theorem 2.1]{RSD}},
after a linear change of variables]\label{thm:parity}
Let $D$ be a lattice, let $\mat B$ be positive definite on $\Span D$,
and put $g(\vct x)=e^{-\pi\langle\vct x,\vct x\mat B\rangle}$ and
$P(\vct x)=\sum_{\vct w\in D}g(\vct x+\vct w)$. Then for all $\vct x,\vct y$
in $\Span D$,
\[
             P(\vct x)^2P(\vct y)^2\le P(\vct0)^2P(\vct x+\vct y)P(\vct x-\vct y).
\]
\end{theorem}
The proof is in Appendix~\ref{app:parity}. Taking $\vct x=\vct y$ at a
maximum of $P$ on a fundamental domain gives $P(\vct x)\le P(\vct0)$. For
fixed $\vct x$ the two sides agree at $\vct y=\vct0$, so taking logarithms
and comparing second derivatives in $\vct y$ there gives
\begin{equation}\label{eq:hessP}
       \nabla^2\ln P(\vct x)\succeq\nabla^2\ln P(\vct0).
\end{equation}
All differentiations here are justified by locally uniform bounds of
the form polynomial times Gaussian.

\begin{theorem}[{Letwin, Reis and Rothvoss~\cite[Theorem 1.1]{LRR}},
weakened constant]\label{thm:density}
Let $\Lambda$ be a lattice of full rank in $\R^p$ with
$\Dmin(\Lambda^*)\ge1$. There is a smooth, even, positive probability
density $f$ on $\R^p$ with
\[
    \nabla^2(-\ln f)\succeq2\mat I,\qquad
    \sum_{\vct w\in\Lambda}f(\vct x+\vct w)=1/\det\Lambda
                   \quad\text{for every }\vct x\in\R^p.
\]
\end{theorem}
The proof is in Appendix~\ref{app:density}.

\subsubsection{From Concentration to Counting}

To pass from a density to its marginals we use the midpoint case of
the Pr\'ekopa--Leindler inequality~\cite{Pre71,Lei,Pre}.

\begin{theorem}[{Pr\'ekopa--Leindler~\cite[Theorem 1.1]{BB}},
one-dimensional case]\label{thm:midpoint}
Let $h,f_+,f_-$ be continuous positive integrable functions on $\R$
with $h((x+y)/2)\ge\sqrt{f_+(x)f_-(y)}$ for all $x,y$. Then
$\int h\ge\sqrt{\int f_+\int f_-}$.
\end{theorem}
The proof is in Appendix~\ref{app:midpoint}.

\begin{proof}[Proof of Theorem~\ref{thm:lrr}]
Take $\Lambda=Y^*$ in Theorem~\ref{thm:density}, identifying $\Span Y$
with $\R^p$; the hypothesis holds since $\Lambda^*=Y$. Let $\vct X$ have
density $f$. We first show that
$\E e^{\langle\vct a,\vct X\rangle}\le e^{\|\vct a\|^2/4}$ for every
$\vct a$. Put $f_\pm(\vct x)=f(\vct x)e^{\pm\langle\vct a,\vct x\rangle-\|\vct a\|^2/4}$.
The convexity of $-\ln f(\vct x)-\|\vct x\|^2$ and completion of a
square give
\[
     f((\vct x+\vct y)/2)\ge\sqrt{f(\vct x)f(\vct y)}\,e^{\|\vct x-\vct y\|^2/4}
                    \ge\sqrt{f_+(\vct x)f_-(\vct y)} .
\]
This inequality survives integration in each coordinate by
Theorem~\ref{thm:midpoint}, applied to the slices at $\vct x$, at
$\vct y$ and at their midpoint in the remaining coordinates. All slices
and successive marginals are positive, continuous and integrable, since
evenness and convexity give $f(\vct x)\le f(\vct0)e^{-\|\vct x\|^2}$. As
$\int f=1$ and $\int f_+=\int f_-$, this proves the moment bound.

The characters $\chi_{\vct v}(\vct X)$, $\vct v\in Y$, are orthonormal
for the inner product $\E\,\overline{\chi}\chi'$: by the uniformity of
the residues, their inner products are integrals of characters over a
unit cube in the basis coordinates of $\Lambda$, with nonzero integer
frequency for distinct indices.

Fix $m\ge1$ and a vector $\vct v\in Y$ with $m\le\|\vct v\|^2<m+1$, and
set $k=512m$. At $b=2\sqrt k/\|\vct v\|$, keeping a single nonnegative
term of the series for $\E\cosh(b\langle\vct v,\vct X\rangle)\le e^k$
gives
\[
   \E|\langle\vct v,\vct X\rangle|^{2k}
              \le(2k)!\left(\frac{e\|\vct v\|^2}{4k}\right)^{\!k}.
\]
By the integral form of the remainder, the Taylor polynomial of
$\chi_{\vct v}$ through degree $k-1$ has mean square error at most
\[
  \frac{(2\pi)^{2k}}{(k!)^2}\E|\langle\vct v,\vct X\rangle|^{2k}
  \le\left(\frac{4\pi^2e\|\vct v\|^2}{k}\right)^{\!k}<\frac12 ,
\]
using $\binom{2k}k\le4^k$, $\|\vct v\|^2<2m$ and $8\pi^2e<256$. Each
such character therefore has a projection of squared norm at least
$1/2$ onto the polynomials of degree less than $k$. The sum of these
squared norms is at most the dimension of that space, as one sees by
expanding in an orthonormal basis of polynomials and projecting each
basis vector back onto the characters, and the dimension is at most
$(p+1)^k$, the number of products of $k$ factors chosen among $1$ and
the coordinates. This proves Theorem~\ref{thm:lrr}.
\end{proof}

\subsection{Tensor Products of Euclidean Lattices}\label{app:tensor}

We prove the Euclidean case of Theorem~\ref{thm:cy}. Besides
Section~\ref{sec:prelim} we use only the properties of the canonical
filtration established before the theorem. A subspace of exponentially
small relative dimension can contain the tensor power of a smaller
space, and we use two symmetries to rule out even a constant fraction
of overlap for the spaces that arise here: one from optimizing the
metrics on the two factors, the other from permuting the copies of one
factor.

\begin{proof}[Proof of Theorem~\ref{thm:cy}]
For lattices $X$ and $Y$, the singular values of a basis of the tensor
product are the pairwise products of the singular values of the two
bases, so $\Delta(X\otimes Y)=\Delta(X)\Delta(Y)$. We first show that
the tensor product of two normalized semistable lattices is
semistable.

Suppose not, and choose ranks $a,b$ with $a+b$ minimal admitting a
counterexample. Among all pairs of normalized semistable lattices of
these ranks, minimize $\Dmin(X\otimes Y)$. The minimum is attained: in
bases as in Theorem~\ref{thm:basis} the first length is at least one,
the ratio bounds give a positive lower bound on every Gram--Schmidt
length, their product is one, and size reduction then bounds the
bases, which have determinant of absolute value one; the conditions on
the factors are closed, and a linear distortion between $e^{-h}$ and
$e^h$ changes every normalized determinant, hence $\Dmin$, by a factor
in the same interval, which gives continuity.

Neither factor in a minimizing pair has a proper nonzero primitive
sublattice of normalized determinant one. If $X$ had one, say $V$,
then $V$ and $X/V$ would be normalized semistable by~\eqref{eq:quot},
and in a basis extending a basis of $V$ the product $X\otimes Y$ has
the primitive sublattice $V\otimes Y$ with orthogonal quotient
$(X/V)\otimes Y$. By minimality both are normalized semistable, so
their extension is semistable by~\eqref{eq:quot}, a contradiction; the
same applies to $Y$. Consequently small deformations of either factor
of determinant one remain admissible, because the normalized
determinants of proper nonzero primitive sublattices are bounded away
from one, by the finiteness of determinants below any bound.

Put $Z=X\otimes Y$ and $d=ab$, and take a primitive sublattice $W\le Z$
of rank $r$ attaining $\Dmin(Z)=e^{-2\delta}<1$. Let
$\mat R=\mat P_{\Span W}/r$, where $\mat P$ denotes orthogonal
projection. For a traceless symmetric $\mat A$, deform $X$ by
$e^{h\mat A}$ and carry $W$ along. The normalized determinant of the
deformed $W$ is at least the minimum over admissible pairs for all
small $|h|$, so it has a minimum at $h=0$. In orthonormal columns
$\mat U$ for $\Span W$, the change in its logarithm is
\[
       \frac1{2r}\ln\det\bigl(\mat U^\top(e^{2h\mat A}\otimes\mat I)\mat U\bigr),
\]
whose derivative at zero vanishes. Scalar matrices are handled by
$\tr\mat R=1$, and skew-symmetric ones contribute zero. Doing the same
for the second factor, we obtain, for all real $\mat A$ and $\mat B$
of the appropriate sizes,
\begin{equation}\label{eq:uniformR}
       \tr\bigl(\mat R(\mat A\otimes\mat I)\bigr)=\tr(\mat A)/a,\qquad
       \tr\bigl(\mat R(\mat I\otimes\mat B)\bigr)=\tr(\mat B)/b .
\end{equation}

Next we show that few directions of $Z^{\otimes m}$ have very low
slopes. Let $s_1,\ldots,s_d$ be the logarithms of the singular values of
a basis matrix of $Z$; they sum to zero, and those of the $m$-th tensor
power are the $d^m$ sums $s_{i_1}+\cdots+s_{i_m}$. Every subgroup of
rank $k$ of $Z^{\otimes m}$ has log determinant at least the sum of the
$k$ smallest of these numbers: in integer coordinates its determinant
is at least one by the formula for the determinant in terms of minors,
and in singular vector coordinates each $k\times k$ minor is multiplied
by at least the product of the $k$ smallest singular values. In
particular all normalized determinants are at least $e^{-Cm}$ with
$C=1+\max_i|s_i|$.

Let $J$ be the member of the canonical filtration of $Z^{\otimes m}$
consisting of the slopes at most $-m\delta$, let $\mat Q$ be the
orthogonal projection onto its span, and let $k=\rk J$. If $k>0$, the
$k$ smallest sums average at most $-m\delta$ by the determinant bound
applied to $J$, so by convexity, for every $t>0$,
\[
       \frac k{d^m}e^{tm\delta}
          \le\Bigl(d^{-1}\sum_{i=1}^de^{-ts_i}\Bigr)^{m}.
\]
The logarithm of the mean on the right is $O(t^2)$ near zero, so a
sufficiently small fixed $t>0$ gives $k/d^m\le e^{-cm}$ for some $c>0$
independent of $m$.

On the other hand, $W^{\otimes m}$ has normalized determinant
$e^{-2m\delta}$. Let $f=\rk(W^{\otimes m}\cap J)/r^m$. The projection of
$W^{\otimes m}$ off $J$ has normalized determinant at least
$e^{-m\delta}$ when nonzero, by the filtration of the quotient, so
\eqref{eq:quot} and the bound on the intersection give
\[
                 -2m\delta\ge-Cmf-m\delta(1-f),
\]
whence $f\ge\delta/C$. With $\mat S=\mat R^{\otimes m}$ this implies
$\tr(\mat S\mat Q)\ge\delta/C$, as one sees in an orthonormal basis of
$\Span W^{\otimes m}$ that starts with the intersection.

Finally, permutation symmetry rules out this overlap. Group the
factors of $Z^{\otimes m}$ into the $X$ factors and the $Y$ factors.
Permuting the $X$ factors alone is an isometry of the lattice, so it
preserves the canonical filtration by uniqueness and commutes with
$\mat Q$. Consequently
\[
                  \mat Q=\sum_{i=1}^{p}\mat A_i\otimes\mat B_i,\qquad
                      p\le(m+1)^{a^2},
\]
where the $\mat A_i$ form a Frobenius-orthonormal basis of the space of
matrices commuting with all permutations of the $X$ factors: each block
of $\mat Q$ obtained by fixing both $Y$ indices lies in this space, and
an entry of such a matrix, indexed by a pair of basis tensors of the
$X$ factors, depends only on the counts of the $a^2$ ordered pairs of
indices, since these counts determine the orbit under simultaneous
permutation.

The identities~\eqref{eq:uniformR} tensorize, first for product
matrices and then by linearity. For arbitrary $\mat A$ and $\mat B$ on
the two groups of factors, the Cauchy--Schwarz inequality for the
Frobenius inner product, applied to
$(\mat A^\top\otimes\mat I)\mat S^{1/2}$ and
$(\mat I\otimes\mat B)\mat S^{1/2}$, gives
\[
 |\tr(\mat S(\mat A\otimes\mat B))|^2\le
 \tr\bigl(\mat S(\mat A\mat A^\top\otimes\mat I)\bigr)\,\tr\bigl(\mat S(\mat I\otimes\mat B^\top\mat B)\bigr)
                 =\frac{\|\mat A\|_F^2\|\mat B\|_F^2}{d^m}.
\]
Since $\sum_i\|\mat B_i\|_F^2=\|\mat Q\|_F^2=k$, another application of
the Cauchy--Schwarz inequality gives
$\tr(\mat S\mat Q)\le\sqrt{pk/d^m}\to0$, contradicting the lower bound.
This proves that the tensor product of normalized semistable lattices
is semistable.

For arbitrary factors, take bases adapted to the two canonical
filtrations and order the product basis by increasing sums of slopes.
For a given sum, project off the span of all earlier groups. This
projects each of the two tensor factors onto its own orthogonal
difference in the filtration: expanding both factors in the orthogonal
differences, every term involving an earlier difference has a strictly
smaller sum of slopes and lies in the earlier span, by induction, and
terms at the given sum from distinct pairs of differences are
orthogonal. The quotient for this group is therefore the orthogonal sum
of the tensor products of the corresponding graded pieces, which are
semistable with the same normalized determinant by rescaling the case
just proved. The grouped filtration is thus the canonical filtration of
$X\otimes Y$, which is the claimed identity for the slope operators.
\end{proof}

\subsection{Lattice Basis Reduction}\label{app:basis}

\begin{proof}[Proof of Theorem~\ref{thm:basis}]
For $i=1,2,\ldots$ in turn, replace $\vct b_i$ by
$\vct b_i-\lfloor\mu_{ij}\rceil\vct b_j$ for $j=i-1,\ldots,1$, using the
current coefficient at each step and rounding to the nearest integer;
this does not disturb the coefficients already reduced in that row.
For consecutive rows $i,i+1$ with $\mu=\mu_{i+1,i}$, swap them if
$l_{i+1}^2+\mu^2l_i^2<\frac34l_i^2$, and then repeat the size
reduction. Among the squared prefix determinants $D_h$, only $D_i$
changes at a swap, by a factor below $3/4$, and each $D_h$ has a
positive lower bound by the argument with minors in
Section~\ref{sec:lattices}. This proves termination and the ratio
bounds, even for real metrics.

For the bit bound, clear the denominators of the Gram matrix first.
All $D_h$ are then positive integers, so the initial product $W$ bounds
each of them, the number of swaps is $O(1+\ln W)$, and $W$ has
polynomial bit length by determinant expansion. Since
$1/W\le l_i^2=D_i/D_{i-1}\le W$, with $D_0=1$, the reduced vectors in
rank $p$ have length at most $\sqrt{(p+1)W}$. When a row of length
$R$ is size reduced, each multiplier is bounded by $1+R\sqrt W$ and the
preceding rows are already reduced, so $1+R$ grows by a factor at
most $2+(1+\sqrt W)\sqrt{(p+1)W}$ per subtraction, at most $p$ times
before the reduced bound applies. Starting the first pass from the
input lengths, the bound on the inverse Gram matrix by minors converts
this into polynomial bit length of the integer coordinates. In rational
elimination, each entry after eliminating a nonsingular block is a
bordered minor divided by the pivot minor, by the block determinant
formula, so exact elimination also runs in polynomial time.
\end{proof}

\subsection{Poisson Summation for Gaussians}\label{app:poisson}

\begin{proof}[Proof of Theorem~\ref{thm:poisson}]
Let $\mat B$ be a basis matrix of $Y^*$ and periodize $f$ by setting
\[
 F(\vct x)=|\det\mat B|\sum_{\vct z\in\Z^p}f((\vct x+\vct z)\mat B).
\]
On the unit cube this series and all its differentiated series converge
uniformly by Gaussian decay. By tiling, the Fourier coefficient of $F$
at $\vct h\in\Z^p$ is $\widehat f(\vct h\mat B^{-\top})$. These
coefficients are absolutely summable, as one sees by integrating by
parts $p+2$ times in a largest coordinate of $\vct h\ne\vct0$, so their
Fourier series is a continuous function with the same coefficients. For
uniqueness, a continuous periodic function with all Fourier coefficients
zero has zero convolution with the product over the $p$ coordinates of
the Fej\'er kernels
\[
 K_m(t)=m^{-1}\Bigl|\sum_{j=0}^{m-1}e^{2\pi\ii jt}\Bigr|^2 ,
\]
which are nonnegative, integrate to one over $[0,1]$, and are
$O_\eta(1/m)$ at distance at least $\eta>0$ from the integers by the
geometric sum; these convolutions converge uniformly to the function by
uniform continuity. Evaluating the series at zero and using
$\Lat(\mat B^{-\top})=Y$ gives the formula.
\end{proof}

\subsection{The Gaussian Fourth-Moment Bound}\label{app:fourth}

\begin{proof}[Proof of Theorem~\ref{thm:fourth}]
For a multilinear polynomial in independent uniform signs, writing
$U=g+\xi h$ in terms of the last sign $\xi$ gives
$\|U\|_4^2\le\|g\|_4^2+3\|h\|_4^2$ by expanding and applying the
Cauchy--Schwarz inequality. By induction, $\|U\|_4^2$ is at most the sum
of the squared coefficients weighted by $3^{\rm degree}$, which proves
the claim for signs by orthogonality. For Gaussian variables, replace
each normal variable by a normalized sum of $N$ independent fresh signs
and reduce powers of signs. The moments converge termwise as
$N\to\infty$, because in a moment of order $2h$ only pairings survive:
every index must occur an even number of times, terms using fewer than
$h$ distinct indices contribute $O_h(N^{h-1})$ before division by
$N^h$, and each pairing contributes one in the limit, while odd moments
vanish.
\end{proof}

\subsection{The Fixed-Parameter Reduction}\label{app:prior}

\begin{proof}[Proof of Theorem~\ref{thm:prior}]
Condition on the subset used for an encryption. Before rounding, the
sum of the selected errors is a centered normal variable of deviation
at most $q\sigma_0\sqrt m=q/(8\ell\sqrt{2\pi})$, so its absolute value is
below $q/8$ except with probability at most $2e^{-\pi\ell^2}$. Rounding
adds at most $m/2<q/8$ for large $n$, which proves correctness with the
stated error.

Use a decision pair as a public key, encrypt a uniform bit, and accept
if the distinguisher guesses the bit, interpreting acceptance as the
output one. On the ideal LWE pair the absolute bias is at least
$n^{-c}/2$, by averaging the two conditional success probabilities. On
the uniform pair it is at most $2^{-n-1}$ by the collision computation
in the proof of Proposition~\ref{prop:pke}, since $m-(M+1)\log q=2n$;
that computation uses only uniformity, the subset-sum rule and the
dimensions.

Let $B=\ceil c+3$. For the search, replace $\sigma_0$ by a positive
rational $\sigma$ with relative error at most $M^{-B-5}$: approximate
$\pi=4\int_0^1(1+x^2)^{-1}\dd x$ by $M^{B+8}$ equal rectangles, with
error $O(M^{-B-8})$ by monotonicity, use bisection for the square root,
and round to $O_B(\log M)$ bits, which is enough precision since
$\sigma_0^{-1}=O_k(n\ln n)$. This takes polynomial time. As in the proof
of Lemma~\ref{lem:start}, integrating the derivative with respect to
the log deviation and then rounding gives total variation distance
$O(mM^{-B-5})$ for the whole pair, so the distinguisher still has
advantage at least $M^{-B}$ at all sufficiently large $n$ in the
statement.

Now $k\le J$ for large $n$, $d_q=n=M/k$, $m\le64M^2$ and
$M^{-3}\le\sigma\le1$, so~\eqref{eq:family} holds. Apply
Theorem~\ref{thm:search} at rank $n$ with $X=L$ in the normalized
metric, with $\mat\pi$ the identity map, which is a contraction, and with
$P=2$. Accept exactly on a nonzero return that passes the check. On a
$\yes$ instance the returned sublattice is nonzero whenever it contains
all vectors of length at most one, an event of probability at least
$3/4$. On any acceptance, Minkowski's theorem and the monotonicity of
$\Gamma$ give $\lambda_1(L)\le\sqrt n\,\Gamma(n)$, where
$\Gamma(n)=16Tsg$ by~\eqref{eq:scales}. For fixed $k$ we have
$\log W=1000(B+1)(k+1)\log M=O_{B,k}(\ln n)$, so at $p=n$
equations~\eqref{eq:precision} and~\eqref{eq:scales} give
\[
 s=O_{B,k}(\sqrt n),\qquad T=O_{B,k}(\sqrt{\ln n}),\qquad
 g\le2(16T/\sigma)^{1/k}=O_{B,k}\bigl((n(\ln n)^{3/2})^{1/k}\bigr).
\]
Consequently
$\sqrt n\,\Gamma(n)=O_{B,k}(n^{1+1/k}(\ln n)^{1/2+3/(2k)})$, which gives
the stated factor. The running time $M^{O_B(k)}$ times a polynomial in
the input length is polynomial for fixed $k$.
\end{proof}

\subsection{The Rank of the NP-Hardness Construction}\label{app:hs}

\begin{proof}[Proof of Theorem~\ref{thm:hs}]
There are three blocks of $b_*$ coordinates, one for each literal
position. Each coordinate ranges over the polynomials $(T-a)^r$ with
$a\in\F_p$, where $r$ is the construction's positive integer parameter;
these polynomials are distinct, since evaluation at $T=a$ separates
$(T-a)^r$ from $(T-a')^r$ for $a'\ne a$. The initial system places a
table at every point of this product, in addition to its tables for
lines and planes. Encoding a label by input bits and circuit wires
changes the labels of each table but keeps the index set.

In a shortening step over the prime field $\F_q$, the base tables of
an old table $v$ have indices $(v,a)$ for $a\in\F_q$: they are the
tables for the restrictions to the spaces of measurements divisible by
$(X-a)^t$, where $t$ is the shortening parameter. Additional tables for
constraints only increase the count. Thus $v\mapsto(v,0)$ is an
injection at every step, and composing these injections, including the
identity when no step is needed, gives at least $p^{3b_*}$ final
tables.

Write $\tau$ for their number and $D_f$ for the final label length.
Each table has an integer unknown for every label in $\F_q^{D_f}$. A
comparison row subtracts two sums of these unknowns, one for each table
over the labels mapping to a specified common image, and a forbidden
label contributes a unit row setting its entry to zero, so its column
still counts. Each ambient label space contains at least the zero
label, even when no shortening step was needed. The equation matrix
$\mat H$ is integral with $N=\tau q^{D_f}$ columns, and the construction
sets
\[
        \mat B=\mat I_N+(4N+1)\mat H^\top\mat H,\qquad r_0=\ceil{\sqrt\tau}.
\]
Thus $\mat B$ is integral and $r_0$ is a positive integer, and
$\vct x\mat B\vct x^\top=\|\vct x\|^2+(4N+1)\|\vct x\mat H^\top\|^2>0$ for
$\vct x\ne\vct0$. Hence
\[
 n=N\ge\tau\ge p^{3b_*}>b_*^{144b_*}\ge(s+2)^{144}. \qedhere
\]
\end{proof}

\subsection{A Gaussian Inequality on Lattices}\label{app:parity}

\begin{proof}[Proof of Theorem~\ref{thm:parity}]
For a coset $c\in D/2D$ put $b_c(\vct x)=\sum_{\vct w\in c}\sqrt{g(\vct x+\vct w)}$.
The sums and differences of two elements of $D$ run exactly over the
pairs that are congruent modulo $2D$, each pair once, so the
parallelogram identity gives
$P(\vct x)P(\vct y)=\langle\vct b(\vct x+\vct y),\vct b(\vct x-\vct y)\rangle$
and, at $\vct y=\vct0$, $\|\vct b(\vct x)\|^2=P(\vct x)P(\vct0)$. Now apply the
Cauchy--Schwarz inequality.
\end{proof}

\subsection{Construction of the Density}\label{app:density}

\begin{proof}[Proof of Theorem~\ref{thm:density}]
We use a linear trace penalty in the construction of~\cite[Section
3]{LRR}, and induct on $p$, the case $p=0$ being trivial. For
$\mat A\succeq\mat0$ put
\[
 q_{\mat A}(\vct w)=\sup_{\vct z}\bigl(2\langle\vct w,\vct z\rangle-\langle\vct z,\vct z\mat A\rangle\bigr),
 \qquad g_{\mat A}(\vct w)=e^{-\pi q_{\mat A}(\vct w)}.
\]
On $E=\operatorname{im}\mat A$ this is a Gaussian,
$q_{\mat A}(\vct w)=\langle\vct w,\vct w\mat A_E^{-1}\rangle$ with
$\mat A_E$ the restriction to $E$, while off $E$ we have
$q_{\mat A}=+\infty$ and $g_{\mat A}=0$. Maximize
\begin{equation}\label{eq:penalty}
                 \ln\sum_{\vct w\in\Lambda}g_{\mat A}(\vct w)-\frac{\tr\mat A}{2\pi}.
\end{equation}
At $\mat A=e\mat I$ the sum is at least its average over translates by
Theorem~\ref{thm:parity} with $D=\Lambda$ and $\mat B=\mat I/e$, and the
average is $e^{p/2}/\det\Lambda\ge e^{p/2}$ by tiling and duality, so
\eqref{eq:penalty} is at least $p(1-e/\pi)/2>0$ there.

A maximum exists. For $\tr\mat A\le t$ with $t>0$, bound each term by
$e^{-\pi\|\vct w\|^2/t}$; the sum of these bounds is
$O_\Lambda((1+\sqrt t)^p)$ by a lower bound on the smallest singular
value of a basis and a comparison of sums with integrals, so the
objective tends to $-\infty$ at infinity. If $\mat A_i\to\mat A$, then
$\limsup_ig_{\mat A_i}(\vct w)\le g_{\mat A}(\vct w)$ by fixing $\vct z$
in the supremum before passing to the limit, and the summable bound
passes this inequality to the sum by truncation. A convergent
subsequence of a maximizing sequence therefore converges to a
maximizer.

At a maximizer $\mat A$ we have $E\ne0$, since the objective vanishes
at $\mat A=\mat0$. Set $D=\Lambda\cap E$ and $\mat B=\mat A_E^{-1}$, and let
$\mat C$ be the second moment matrix on $D$ with weights proportional
to $g_{\mat A}(\vct w)$. Keeping the kernel fixed and varying $\mat A_E$
in a symmetric direction $\mat J$, with $(\mat A_E^{-1})'=-\mat B\mat J\mat B$,
gives
\[
       0=\tr\bigl[(\pi\mat B\mat C\mat B-\mat I_E/(2\pi))\mat J\bigr],
             \qquad\text{so}\qquad 4\pi^2\mat B\mat C\mat B=2\mat I_E .
\]
In particular $D$ spans $E$. Let $P$ be as in Theorem~\ref{thm:parity}
for $D$ and $\mat B$, and put
$f_E(\vct x)=g_{\mat A}(\vct x)/(\det(D)P(\vct x))$ on $E$. This function
sums to $1/\det D$ over each coset of $D$, so it integrates to one. The
weights at zero are symmetric, and differentiating their sum and
using~\eqref{eq:hessP} gives
\[
 \nabla^2(-\ln f_E)(\vct x)\succeq2\pi\mat B+\nabla^2\ln P(\vct0)
                      =4\pi^2\mat B\mat C\mat B=2\mat I_E .
\]
By~\eqref{eq:quot}, $(\Lambda/D)^*=\Lambda^*\cap E^\perp$ still has
$\Dmin\ge1$. Multiply $f_E$ by the density obtained by induction on
$E^\perp$ for $\Lambda/D$. The Hessians form diagonal blocks, and
summing first over the fibers of $D$ and then over $\Lambda/D$ gives
the required constant by the multiplicativity of determinants.
\end{proof}

\subsection{The One-Dimensional Pr\'ekopa--Leindler Inequality}\label{app:midpoint}

\begin{proof}[Proof of Theorem~\ref{thm:midpoint}]
Let $s(r)$ and $t(r)$, $0<r<1$, be the inverse distribution functions
of the normalizations of $f_+$ and $f_-$, and let $U$ and $V$ be the
masses of $f_+$ and $f_-$. Then $s'=U/f_+(s)$ and $t'=V/f_-(t)$.
Integrate $h$ by the change of variables $x=(s+t)/2$, whose derivative
$(s'+t')/2$ is at least $\sqrt{s't'}$. The transformed integrand is at
least $\sqrt{UV}$.
\end{proof}

\end{document}